\documentclass[a4paper]{IEEEaccess}

\usepackage{cite}

\usepackage{amsmath,amssymb,amsfonts}
\usepackage{algpseudocode}
\usepackage{algorithm}
\usepackage{graphicx}
\usepackage{textcomp} 
\usepackage{url}
\usepackage{pdflscape}
\usepackage{float}
\usepackage{dblfloatfix}
\usepackage{graphicx}
\newcommand{\headerlogo}{}  
\newcommand{\headerlogoall}{}

\usepackage[table,xcdraw]{xcolor}

\usepackage{enumitem}
\usepackage{array}
\usepackage{nccmath}
\usepackage{color, colortbl}
\usepackage{multirow}
\usepackage{subfigure}
\usepackage[compatibility=false]{caption}

\usepackage{float}        
\usepackage{placeins}     
\usepackage{dblfloatfix}  

\usepackage{subcaption}
\usepackage{longtable}
\usepackage{tabularx}
\usepackage[%
]{pdfcomment}

\usepackage{soul} 

\usepackage{booktabs}
\usepackage{makecell}
\usepackage{hyperref}
\usepackage[numbers,sort&compress]{natbib}

\usepackage{diagbox}

\usepackage{pifont}
\usepackage{afterpage}
\usepackage{bm}

\usepackage{booktabs,tabularx,makecell,siunitx,pifont,url}
\newcolumntype{Y}{>{\raggedright\arraybackslash}X}
\usepackage[numbers,sort&compress]{natbib}

\newcommand{\thickhline}{%
    \noalign {\ifnum 0=`}\fi \hrule height 1pt
    \futurelet \reserved@a \@xhline
}

\definecolor{mark}{rgb}{0.5,0,0}

\def\BibTeX{{\rm B\kern-.05em{\sc i\kern-.025em b}\kern-.08em
    T\kern-.1667em\lower.7ex\hbox{E}\kern-.125emX}}

\begin{document}
\renewcommand{\arraystretch}{1.2} 


\title{\textbf{HikmaProf: Design and Evaluation of an Integrated Generative AI Framework for Automated Multimodal Educational Content Generation} }

\author{\uppercase{AHMED SHEIKH}\authorrefmark{1}, 
\uppercase{HIMA UMAYYA}\authorrefmark{1},
\uppercase{AHMED EL-NAGGAR}\authorrefmark{1},
\uppercase{ZAIN UL ABIDEEN TARIQ}\authorrefmark{1},
\uppercase{FARHAN CHAK}\authorrefmark{2},
\uppercase{MOWAFA HOUSEH}\authorrefmark{1}}


\address[1]{College of Science and Engineering, Hamad Bin Khalifa University, Qatar}
\address[2]{Sessional, Department of Political Science, University of Alberta, Canada}

\corresp{Corresponding author: Mowafa Househ (e-mail: mhouseh@hbku.edu.qa).}

\markboth
{Ahmed Sheikh \headeretal: HikmaProf: Design and Evaluation of an Integrated Generative AI Framework for Automated Multimodal Educational Content Generation}
{Ahmed Sheikh \headeretal: HikmaProf: Design and Evaluation of an Integrated Generative AI Framework for Automated Multimodal Educational Content Generation}

\begin{abstract}
Transforming academic documents into classroom-ready materials remains a
labor-intensive process that limits the scalability of personalized education.
Existing AI-powered tools address isolated stages of this pipeline, slide
design, narration, or assessment generation, but none integrate these
capabilities into a single cohesive workflow. This paper presents
HikmaProf, an end-to-end AI platform that automatically converts
uploaded documents into structured slide presentations, narrated video
lectures, multi-speaker educational podcasts, interactive assessments, and
an on-demand document-intelligence suite comprising a grounded AI tutor,
structured summarization, and certified-assessment generation.
The system integrates document parsing, large language model--driven content
structuring, programmatic PowerPoint rendering, multilingual text-to-speech
synthesis with voice cloning, AI presenter-avatar compositing, and quiz,
true/false, and flashcard generation within one unified pipeline. HikmaProf leverages
DeepSeek language models for content generation, XTTS~v2 for personalized
voice synthesis, and FFmpeg for video compositing. A structured feature-based
evaluation against six competing platforms, Beautiful.ai, Gamma,
Presentations.AI, Canva~AI, Kimi Slides, and NotebookLM, demonstrates that
while each competitor excels in narrow capabilities, none offers full-pipeline
integration within the evaluated configurations. HikmaProf achieves complete coverage across all ten evaluated
feature dimensions, establishing a practical foundation for scalable,
personalized AI-driven educational content production.
\end{abstract}

\begin{keywords}
Artificial intelligence; presentation generation; text-to-speech synthesis;
voice cloning; presenter-avatar compositing; video lecture production;
multi-speaker podcast generation; large language models;
document processing; educational technology.
\end{keywords}

\titlepgskip=-21pt

\maketitle


\section{Introduction}
\label{sec:introduction}

\subsection{Background and Motivation}
The integration of artificial intelligence (AI) into educational content development has advanced considerably in recent years, reflecting an increasing demand for personalized, accessible, and scalable learning resources. AI-driven document-to-presentation systems have emerged as promising tools, enabling educators and professionals to transform source materials into structured presentations while reducing the time and effort associated with manual content preparation
\cite{fu_doc2ppt_2022}. Alongside that, AI-powered educational agents have demonstrated considerable potential to support instructional activities, including content summarization, curriculum development, and assessment generation
\cite{cordova-esparza_ai-powered_2025}. However, despite these technological advances, the effective integration of AI-driven tools into everyday teaching practices remains uneven, particularly in multilingual educational environments constrained by limited technological, financial, and instructional resources \cite{almuhanna_teachers_2025}.

\subsection{Problem Statement}
Existing AI-powered presentation tools primarily address individual components of the educational content-production process rather than providing a comprehensive, integrated workflow. Systems such as D2S
\cite{sun_d2s_2021} and SlideSpawn \cite{kumar_slidespawn_2024}
emphasize automated document-to-slide conversion but do not incorporate narrated video generation. PASS \cite{aggarwal_pass_2025} advances these capabilities through automated oral presentation delivery; however, it does not integrate personalized voice cloning, customizable presenter avatars, or automated assessment generation. Consequently, educators seeking to develop comprehensive multimedia lectures must rely on multiple independent applications. This creates fragmented production workflows that increase technical complexity, require additional coordination, and extend content-development time. Beyond these operational inefficiencies, such fragmentation may undermine pedagogical coherence by complicating the alignment of instructional presentations, narrated explanations, and assessment activities with common learning objectives.

\subsection{Research Gap}
Despite significant advances in AI-driven educational content generation, a substantial gap remains in the integration of document processing, multimedia production, and personalized instructional delivery within a unified platform. Existing approaches have made important contributions to individual stages of this process.
Recent multimodal approaches such as SlideGen
\cite{liang_slidegen_2025} and Paper2Video
\cite{zhu_paper2video_2025} have advanced automated slide generation and video-based content presentation, but do not integrate personalized voice synthesis and custom presenter-avatar generation within a comprehensive educational workflow. Similarly, although persona-aware content generation has received scholarly attention \cite{mondal_presentations_nodate}, the integration of presenter identity with cloned-voice narration, customizable avatars, and automated slide production and assessment generation remains underexplored. This fragmentation highlights the need for an integrated framework that combines document ingestion, editable slide generation, personalized narration, synchronized video production, and interactive assessment development. Addressing this gap would not only improve the efficiency of educational content production but also create opportunities for more personalized and adaptable instructional experiences.

\subsection{Proposed System}
This paper introduces HikmaProf, an end-to-end AI-powered educational content generation platform developed under the HikmaTech initiative at Hamad Bin Khalifa University~\cite{hikmatech_2026}. The platform builds upon the broader objectives of HikmaTech, which seeks to apply advanced artificial intelligence to knowledge-intensive academic processes. Related initiatives, including a multi-agent framework for semi-autonomous scientific conferences~\cite{tariq2025hikmahumaninspiredknowledgemachine},
similarly explore the potential of agentic AI to streamline complex academic workflows traditionally dependent on substantial human expertise and intervention.
Essentially, HikmaProf integrates document processing, instructional content structuring, multimedia production, and assessment generation within a unified architecture. The system employs a DeepSeek-based large language model (LLM) for content generation, a TypeScript-based rendering engine for producing editable PowerPoint presentations, XTTS v2 for multilingual speech synthesis and personalized voice cloning, and FFmpeg and MoviePy for synchronized video compositing. An LLM-driven assessment module further facilitates the automated development of quizzes and associated instructional activities. Importantly, the platform incorporates human-in-the-loop review mechanisms throughout the production process, enabling educators to evaluate, modify, and approve presentation outlines, slide content, and presenter positioning before final export. This approach seeks to balance the efficiency of automated content generation with the need for human oversight, instructional accuracy, and pedagogical coherence.

\subsection{Research Contributions}
The principal contributions of this study are as follows:
\begin{enumerate}
    \item \textbf{Integrated educational content-generation architecture:}
    The design and implementation of an end-to-end AI framework that
    transforms source documents into structured presentations, narrated
    video lectures, and interactive assessment materials through a unified
    production workflow.

    \item \textbf{Multimodal generation and presenter personalization:} The
    integration of LLM-driven content structuring, editable PowerPoint
    generation, multilingual voice synthesis, personalized voice cloning,
    customizable presenter avatars, and synchronized video compositing
    within a single educational platform.

    \item \textbf{Comparative evaluation framework:} The development of a
    feature-based framework for assessing AI-powered presentation and
    educational multimedia platforms across functional capabilities,
    personalization options, workflow integration, and output formats.

    \item \textbf{Cross-platform comparative analysis:} A structured
    comparison of HikmaProf with six established AI
    platforms---Beautiful.ai, Gamma, Presentations.AI, Canva AI, Kimi Slides,
    and NotebookLM---to identify differences in functionality, multimodal
    integration, and educational content-production capabilities.

    \item \textbf{Educational and ethical implications:} An examination of
    the potential instructional benefits, technical limitations, and ethical
    considerations associated with AI-generated educational materials, with
    particular attention to human oversight, accessibility, content
    accuracy, and the responsible use of personalized voice and avatar
    technologies.
\end{enumerate}

\section{Related Work}
\label{sec:related-work}

\subsection{AI-Based Presentation Generation}
AI-based presentation generation has advanced from rule-based systems that
populate predefined templates with extracted content~\cite{sefid_automatic_2019}
to LLM-driven approaches capable of transforming complex documents into
coherent, visually structured presentations. Fu et al. (2022) introduced DOC2PPT,
a hierarchical sequence-to-sequence framework integrating summarization, image
retrieval, and slide-layout prediction~\cite{fu_doc2ppt_2022}. Bandyopadhyay
et al. extended this approach through a multistage pipeline combining large
language models and vision-language models, demonstrating improvements in
narrative coherence and presentation quality over direct
prompting~\cite{bandyopadhyay_enhancing_nodate}. More recent multi-agent
systems have expanded these capabilities. SlideBot~\cite{xie_slidebot_nodate}
integrates retrieval-augmented generation, structured planning, and automated
slide formatting. Furthermore, Auto-Slides~\cite{yang_auto-slides_2026}
converts research papers into pedagogically organized multimodal
presentations with iterative user refinement.
AutoPresent~\cite{ge_autopresent_nodate} enables presentation design without
predefined templates, and PPTAgent~\cite{zheng_pptagent_nodate} introduces
evaluation criteria encompassing visual quality, content organization, and
narrative flow. Despite these advances, much of the literature remains
focused on presentation generation, with limited attention to integrating
personalized narration, multimedia production, automated assessments, and
interactive learning support within a single educational platform.

\subsection{AI-Generated Educational Videos}
Research on AI-generated educational videos has expanded alongside advances
in speech synthesis, multimodal generation, and automated presentation
systems. Paper2Video~\cite{zhu_paper2video_2025} represents an important
development in this field, introducing a benchmark and the PaperTalker
framework, which integrates slide generation, speech synthesis, subtitle
embedding, and talking-head rendering into an automated academic
presentation-video pipeline. However, Paper2Video differs substantially from
HikmaProf in both its scope and intended educational functionality. Whereas
Paper2Video primarily addresses the transformation of academic papers into
presentation videos, HikmaProf provides a broader instructional
content-generation environment that integrates editable presentation
development, multilingual narration, configurable presenter-video
composition, personalized voice cloning, multi-speaker podcast production,
automated quizzes and flashcards, document-grounded AI tutoring,
summarization, and structured lecture notes. HikmaProf also supports
independent workflows for converting existing presentations into narrated
videos and generating podcasts directly from documents. These capabilities
extend its application beyond academic video generation to course-material
development, assessment, and interactive learning. Thus, although Paper2Video
establishes an important technical foundation for automated
presentation-video production, it does not demonstrate the same breadth of
integrated instructional functionality as HikmaProf.

PASS~\cite{aggarwal_pass_2025} similarly extends document-to-slide generation
through automated spoken narration, although its reported functionality does
not include personalized avatars or voice cloning. Beyond technical
development, empirical studies have examined the educational effectiveness
of AI-generated video content. Xu et al.~\cite{xu_recorded_2025} reported
comparable knowledge retention between AI-generated and traditionally
recorded instructional videos, although human-recorded presentations produced
a stronger perceived social presence. Netland et
al.~\cite{netland_comparing_2025}, in a study involving 447 participants,
similarly found comparable learning outcomes between AI-generated and
human-produced teaching videos. Pellas~\cite{pellas_impact_2025} examined the
contribution of AI-generated instructional videos to self-efficacy, task
performance, and knowledge retention in science teacher education.
Complementing these findings, Huang et al.~\cite{huang_evaluating_2025}
developed a quality evaluation framework for AI-generated educational
resources, identifying content authenticity, accuracy, and relevance as
central quality dimensions. Collectively, these studies demonstrate the
growing potential of AI-generated instructional videos while highlighting the
importance of pedagogical quality, presenter naturalism, and learner
engagement. Against this background, HikmaProf contributes an integrated
framework that connects multimedia content production with assessment,
personalized educational resources, and document-grounded learning support,
extending the functionality of existing document-to-video systems.

\subsection{Text-to-Speech and Voice Cloning}
Neural text-to-speech (TTS) technology has advanced considerably, enabling
natural speech synthesis and multilingual voice cloning from limited audio
samples. Azzuni and Saddik review voice cloning techniques, including speaker
adaptation, zero-shot synthesis, and evaluation
metrics~\cite{azzuni_voice_2025}. FireRedTTS~\cite{guo_fireredtts_2025}
combines language-model-based synthesis, semantic-aware tokenization, and
waveform decoding to support expressive speech and voice cloning.
Fish-Speech~\cite{liao_fish-speech_2024} employs a Dual Autoregressive
architecture and Grouped Finite Scalar Vector Quantization to improve
multilingual synthesis efficiency. MiniMax-Speech introduces a speaker
encoder that extracts vocal characteristics from reference audio, enabling
zero-shot cloning across 32 languages~\cite{zhang_minimax-speech_2025}.

For educational applications, XTTS~v2 enables multilingual voice cloning from
approximately 6--30 seconds of reference audio. Although these technologies
are increasingly sophisticated, their integration with automated presentation
generation, instructional videos, and assessment remains comparatively
underexplored. HikmaProf addresses this challenge by incorporating
personalized voice synthesis into a unified educational content-production
workflow.

\subsection{Avatar-Based Presentation Systems}
Avatar-based presentation systems integrate visual presenters with narrated
instructional content. Paper2Video~\cite{zhu_paper2video_2025} combines
talking-head rendering, synthesized narration, subtitles, and automated slide
generation. Xu et al. examined AI-generated videos using lip synthesis and
instructor imagery, finding knowledge retention comparable to traditional
recorded lectures~\cite{xu_recorded_2025}. However, concerns regarding
presenter authenticity persist. Cooke et al.~\cite{cooke_human_nodate}
identified detectable artifacts in AI-generated audiovisual content, while
Netland et al. reported stronger learner preferences for human-produced videos
despite similar learning outcomes~\cite{netland_comparing_2025}.

HikmaProf differs by integrating predefined presenter videos and
user-uploaded personal avatar footage with multilingual narration and voice
cloning. Rather than relying exclusively on synthesized talking-head
animation, it allows educators to incorporate their own visual presence into
automated lecture production. Its contribution lies in combining these
personalization options with broader instructional content-generation
capabilities.

\subsection{Automated Assessment Generation}
LLM-based assessment generation offers opportunities to reduce the workload
associated with educational evaluation. Bulathwela
et al.~\cite{bulathwela2023scalable} introduced EduQG for automated question
generation, while Ling and Afzaal highlighted challenges concerning
educational relevance and reliability~\cite{ling2024automatic}. Elkins et al.
examined Bloom's Taxonomy-guided quiz generation, reporting positive teacher
perceptions and comparable assessment quality~\cite{elkins2024bloom}.
Biancini et al. demonstrated the capacity of GPT-3.5 to generate meaningful
multiple-choice questions from supplied source material~\cite{biancini2025mcq}.

These studies establish the potential of automated assessment while
emphasizing source grounding and pedagogical alignment. However, existing
research largely examines individual assessment formats rather than their
integration with instructional content production. HikmaProf generates
multiple-choice questions, true/false assessments, and flashcards from
uploaded documents or presentation content. It also automatically issues
personalized completion certificates to learners achieving quiz scores of at
least 70\%. This integration connects instructional development, formative
assessment, and learner recognition within a single platform.

\subsection{Comparative Research Gap}
Existing research demonstrates substantial progress in AI-assisted
presentation generation and automated academic video
production~\cite{fu_doc2ppt_2022, sun_d2s_2021, kumar_slidespawn_2024}.
Nevertheless, these capabilities remain fragmented across systems, with
comparatively limited integration of editable presentations, personalized
narration, presenter avatars, interactive assessment, podcasts, and
document-grounded tutoring.

\begin{table*}[!t]
\caption{Comparative Feature Coverage of AI Presentation
and Video Lecture Generation Systems.
\checkmark~=~fully supported;
$\sim$~=~partially supported;
--~=~not supported.}
\label{tab:litreview}
\centering
\resizebox{\textwidth}{!}{%
\begin{tabular}{lcccccccccc}
\hline
\textbf{System} &
\textbf{Doc.\ Ingestion} &
\textbf{Editable PPTX} &
\textbf{Narration} &
\textbf{Voice Cloning} &
\textbf{Avatar Support} &
\textbf{Video Gen.} &
\textbf{Quiz Gen.} &
\textbf{Tutor/Q\&A} &
\textbf{Multilingual} &
\textbf{Podcast Gen.} \\
\hline
DOC2PPT \cite{fu_doc2ppt_2022}
  & \checkmark & \checkmark & -- & -- & -- & -- & -- & -- & -- & -- \\
D2S \cite{sun_d2s_2021}
  & \checkmark & \checkmark & -- & -- & -- & -- & -- & -- & -- & -- \\
SlideGen \cite{sefid_slidegen_2021}
  & \checkmark & \checkmark & -- & -- & -- & -- & -- & -- & -- & -- \\
SlideSpawn \cite{kumar_slidespawn_2024}
  & \checkmark & \checkmark & -- & -- & -- & -- & -- & -- & -- & -- \\
Slide4N \cite{wang_slide4n_2023}
  & \checkmark & \checkmark & -- & -- & -- & -- & -- & -- & -- & -- \\
SlideTailor \cite{zeng_slidetailor_nodate}
  & \checkmark & \checkmark & $\sim$ & -- & -- & -- & -- & -- & -- & -- \\
PPTAgent \cite{zheng_pptagent_nodate}
  & \checkmark & \checkmark & -- & -- & -- & -- & -- & -- & $\sim$ & -- \\
SlideGen-MA \cite{liang_slidegen_2025}
  & \checkmark & \checkmark & -- & -- & -- & -- & -- & -- & -- & -- \\
Auto-Slides \cite{yang_auto-slides_2026}
  & \checkmark & \checkmark & -- & -- & -- & -- & -- & -- & -- & -- \\
PASS \cite{aggarwal_pass_2025}
  & \checkmark & $\sim$ & \checkmark & -- & -- & $\sim$ & -- & -- & $\sim$ & -- \\
Paper2Video \cite{zhu_paper2video_2025}
  & \checkmark & \checkmark & \checkmark & -- & $\sim$ & \checkmark & -- & -- & $\sim$ & -- \\
\hline
\textbf{HikmaProf (Proposed)}
  & \checkmark & \checkmark & \checkmark & \checkmark
  & \checkmark & \checkmark & \checkmark & \checkmark & \checkmark & \checkmark \\
\hline
\end{tabular}%
}
\end{table*}

Table~\ref{tab:litreview} compares representative systems and identifies
differences in their functional coverage.
Paper2Video~\cite{zhu_paper2video_2025} represents an important advance by
integrating slide generation, speech synthesis, and talking-head rendering.
However, its primary focus remains academic presentation-video production,
rather than the broader development of educational materials, assessments,
podcasts, and interactive learning support. Similarly,
PASS~\cite{aggarwal_pass_2025} introduces automated oral delivery but lacks
the wider instructional functionality incorporated into HikmaProf.

HikmaProf addresses this research gap through a unified architecture
combining document ingestion, LLM-driven content generation, editable
PowerPoint presentations, XTTS~v2 voice cloning, customizable presenter-video
integration, FFmpeg-based compositing, automated assessments, multi-speaker
podcasts, and document-grounded AI tutoring. The platform also supports human
review and refinement of generated materials.

HikmaProf's principal contribution therefore lies not in developing these
technologies independently, but in integrating them into a comprehensive
educational production environment. This approach seeks to reduce workflow
fragmentation, strengthen educator control, and streamline multimedia
instructional development. Its practical advantages require evaluation
through functional coverage, output quality, processing efficiency, and
educational applicability.


\section{System Requirements and Design Objectives}
\label{sec:requirements}

\subsection{Functional Requirements}
HikmaProf is designed around eleven functional requirements addressing
document processing, presentation generation, multimedia production,
assessment, and interactive learning. These requirements establish an
integrated educational authoring environment that extends beyond conventional
AI-assisted presentation tools.

The first requirement, multi-format document ingestion, enables the processing
of PDF, Word, and text-based documents into structured content suitable for
AI analysis. Automated presentation generation uses large language models to
extract key concepts, organize instructional material, and produce coherent
slide outlines, content, and speaker notes~\cite{fu_doc2ppt_2022}. Editable
PowerPoint generation ensures that presentations can be exported in PPTX
format, allowing educators to modify layouts, text, and visual elements.

Slide-aligned narration generation creates scripts synchronized with
individual slides, maintaining logical sequencing and instructional
continuity. Multilingual voice synthesis converts these scripts into spoken
narration, while XTTS~v2-based voice cloning enables authorized users to
personalize narration using short reference recordings. Presenter-avatar
integration allows users to select predefined presenters or upload personal
presenter videos. These elements are combined through automated audiovisual
compositing, producing narrated instructional videos with synchronized slides
and presenter footage.

Beyond multimedia production, automated assessment generation produces
source-grounded multiple-choice questions, true/false items, and other
supported assessment formats, together with answer
keys~\cite{bulathwela2023scalable}. Document-grounded AI tutoring enables
learners to ask contextual questions about uploaded materials through an
interactive conversational interface. Finally, standalone document-intelligence
services provide automated summarization, lecture-note generation, and
independent assessment creation without requiring presentation generation.
Eligible learners may also receive personalized completion certificates upon
achieving a predefined assessment threshold of 70\%.

Together, these eleven requirements integrate document analysis, instructional
content generation, personalized multimedia production, assessment, and
conversational learning support within a coordinated platform. The system is
designed to reduce production complexity while preserving instructor control
over generated educational materials.

\subsection{Non-Functional Requirements}
HikmaProf's non-functional requirements address usability, scalability,
maintainability, reliability, multilingual quality, security, reproducibility,
performance, and responsible AI governance. These requirements establish the
operational standards necessary for deploying an integrated AI-assisted
educational platform~\cite{iso_iec_25010_2023}.

Usability and accessibility require an intuitive
interface, guided workflows, clear progress indicators, and opportunities for
content review~\cite{10.1145/3290605.3300233}. Moreover, scalability concerns the
system's ability to manage concurrent users and generation requests while
maintaining acceptable processing times and resource utilization.
Consequently, HikmaProf aims to address these concerns while also supporting
modularity and maintainability. This further ensures that document processing, LLM
inference, slide rendering, speech synthesis, video production, and
assessment components can be updated or replaced independently.

Admittedly, reliability and fault tolerance require appropriate handling of
processing failures, GPU memory limitations, external API interruptions, and
multimedia-rendering errors. Ulrich discusses that recovery and retry
mechanisms should minimize unnecessary processing and preserve completed
outputs~\cite{ulrich2016cascading}. This is especially important for
multilingual capability, which requires accurate instructional content and
intelligible narration across supported languages, particularly Arabic and
English, as HikmaProf offers.

Maintaining output consistency and source fidelity is essential to ensuring
that generated slides, narration, videos, and assessments accurately reflect
the original instructional documents. Because errors introduced during content
generation can propagate across subsequent stages, human verification is
necessary to identify factual inaccuracies, hallucinations, and pedagogical
inconsistencies. This requirement aligns with the National Institute of
Standards and Technology's emphasis on evaluating AI-generated outputs against
reliable source information and maintaining traceability throughout
content-processing workflows~\cite{autio2024nistai6001}.

Closely related to content integrity is data privacy and security,
particularly because HikmaProf processes academic documents, voice recordings,
and personal presenter videos. Protecting these materials requires informed
consent, appropriate access controls, and clearly defined retention and
deletion policies. Such safeguards also contribute to reproducibility and
accountability, which depend on documenting model versions, configuration
settings, and processing parameters. Together, these measures enable educators
and system administrators to trace how instructional materials were generated
and identify potential sources of error.

These requirements must also be balanced against performance and resource
efficiency. Although detailed processing records and human review improve
accountability, the system must maintain reasonable generation times,
computational costs, and hardware demands without compromising instructional
quality. This balance is particularly important for institutions with limited
technical infrastructure, where operational efficiency directly influences the
feasibility of deployment.

Finally, these technical and operational considerations converge in
responsible AI governance and human oversight. Educators must retain
opportunities to evaluate generated content, verify assessment accuracy, and
authorize the use of personalized voices and presenter identities. Transparent
disclosure of synthetic audiovisual materials is equally important for
preventing misleading representations and maintaining trust. As Chandra et al.
(2024) emphasize, content provenance and synthetic-media transparency are
important mechanisms for addressing risks associated with AI-generated
materials~\cite{chandra2024nistai1004}.

Collectively, these requirements establish an interconnected framework for
evaluating HikmaProf's reliability, security, reproducibility, efficiency, and
educational suitability. They demonstrate that effective deployment depends not
simply on integrating advanced AI capabilities, but on maintaining
instructional accuracy, protecting user data, supporting operational
accountability, and preserving meaningful educator oversight.

\subsection{Design Objectives}
HikmaProf is guided by seven interrelated design objectives that translate its
functional and non-functional requirements into architectural priorities.
Together, these objectives balance automation, personalization, instructor
control, pedagogical coherence, institutional adaptability, and responsible AI
deployment.

The first objective, comprehensive workflow automation, involves transforming
uploaded documents into structured presentations, narrated video lectures, and
assessments through a unified production pipeline. By integrating document
processing, content generation, speech synthesis, video compositing, and
assessment development, HikmaProf seeks to reduce manual effort and reliance
on multiple external applications.

Building on this integrated workflow, the second objective, content and
presenter personalization, enables educators to customize instructional
materials, narration, and presenter identity. Advances in multilingual,
zero-shot voice cloning allow synthetic speech to reproduce speaker
characteristics using limited reference audio (Casanova et al. 2022,
2709--2710)~\cite{casanova2022yourtts}. Building on these developments,
HikmaProf combines multilingual voice cloning with configurable presenter-video
integration, enabling authorized educators to incorporate their own voices and
visual representations into generated lectures.

Personalization must also preserve instructional flexibility. Accordingly, the
third objective, editable presentation generation, ensures that automatically
produced PowerPoint slides remain modifiable, allowing educators to refine
content, formatting, and visual elements before video production.

Closely related is the fourth objective, human-in-the-loop oversight, which
emphasizes instructor review and intervention throughout content generation.
Users should be able to inspect, modify, approve, or regenerate instructional
materials at appropriate stages. Such mechanisms reflect established
human--AI interaction principles emphasizing user control, correction, and
system transparency~\cite{10.1145/3290605.3300233}.

The fifth objective, pedagogical alignment, seeks to maintain coherence among
learning objectives, slide content, narrated explanations, and assessments.
Effective multimedia instruction requires more than automated content
conversion; it depends on the organization and presentation of information in
ways that support learning. Mayer (2020) emphasizes the importance of
evidence-based multimedia design principles for improving instructional
effectiveness~\cite{mayer2020multimedia}.

The sixth objective, institutional branding and consistency, supports
customizable templates, colour schemes, logos, and standardized layouts. These
features aim to help educational institutions maintain consistent visual
identities while adapting generated materials to different instructional
contexts.

Finally, the seventh objective, responsible synthetic-media generation,
emphasizes informed consent, identity protection, and transparent disclosure.
Voice cloning and personalized presenter-video integration require appropriate
authorization and safeguards against impersonation or unauthorized identity
reproduction. These priorities align with UNESCO's guidance on human-centred,
ethical, and accountable applications of generative AI in
education~\cite{miao2023unesco}.

Collectively, these objectives guide HikmaProf's development as an integrated
educational content-generation platform that combines automation and
personalization with educator oversight, pedagogical quality, institutional
flexibility, and ethical accountability.


\section{HikmaProf System Architecture}

\subsection{Architecture Overview}
\begin{figure*}[!t]
    \centering
    \includegraphics[width=\textwidth]{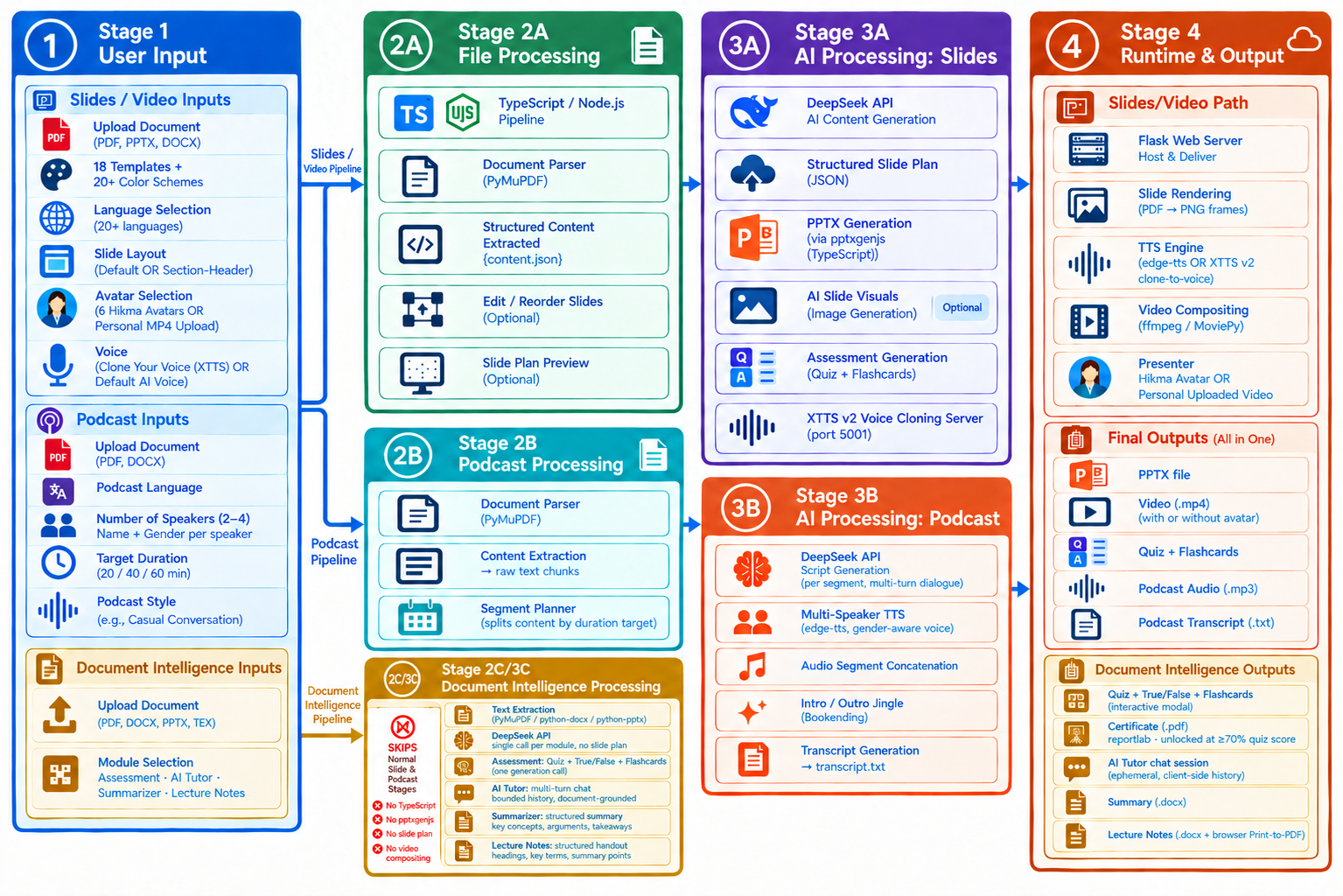}
    \caption{Architecture of the HikmaProf system.}
    \label{fig:arch}
\end{figure*}

HikmaProf employs a modular, multi-branch architecture integrating document
processing, AI-driven content generation, multimedia production, and
instructional support within a unified platform. As illustrated in
Figure~\ref{fig:arch}, the system comprises four principal workflow stages, with
separate branches for presentation and video generation, podcast production, and
standalone document-intelligence services. These pathways share
document-ingestion and application-management infrastructure while maintaining
independent processing operations.

Stage~1 manages document ingestion, user configuration, and job initialization.
The architecture then divides into three pathways. The first, comprising
Stages~2A and 3A, transforms source documents into structured slide plans,
editable PowerPoint presentations, narration scripts, synthesized audio, and
synchronized video lectures. The second, Stages~2B and 3B, generates
multi-speaker educational podcasts directly from documents without requiring
slide creation. The third provides standalone services, including automated
assessments, document-grounded AI tutoring, summarization, and lecture-note
generation.

The system operates through a Python-based Flask web server responsible for
request handling, job initialization, and workflow management. Computationally
intensive presentation, video, and podcast tasks execute in background threads,
with unique job identifiers linking requests to processing status and generated
files. This separation reflects established web-application design principles
for managing long-running operations independently of HTTP request--response
cycles~\cite{pallets_celery_nd}. By contrast, standalone document-intelligence
services use synchronous request--response processing, combining document-text
extraction with task-specific DeepSeek language-model
inference~\cite{deepseek_chat_api_nd}.

Communication between components relies on structured intermediate
representations. The presentation pipeline uses JSON-formatted slide plans
containing instructional content and layout information, while the podcast
pipeline employs chunk-based text processing for dialogue generation. These
representations support component independence and facilitate future system
modifications.

Stage~4 consolidates and delivers the outputs generated by HikmaProf's
multimedia pipelines, including editable PPTX presentations, narrated MP4
videos, and podcast recordings. Meanwhile, standalone document-intelligence
services return their results independently through the application interface.
This separation allows the platform to accommodate different instructional tasks
without requiring every request to execute the complete multimedia-production
workflow.

By integrating these specialized pathways within a common application
environment, HikmaProf combines functional breadth with modular design. Such an
approach reflects established software-engineering principles emphasizing
component independence, system flexibility, and
maintainability~\cite{parnas1972decomposing}. Although this architecture is
intended to improve workflow efficiency and facilitate future development, its
scalability, reliability, and processing performance must be validated through
empirical testing under realistic operating conditions.

\subsection{Stage 1: User Input and Job Initialisation}
Stage~1 establishes the inputs and configuration parameters required for
HikmaProf's presentation, video, and podcast workflows. It encompasses document
submission, instructional customization, presenter personalization, and job
initialization.

For presentation and video generation, users upload documents in supported
formats, including PDF, DOCX, and LaTeX (TEX), while the standalone Video
Presenter accepts existing PPTX or PDF presentations. The platform provides 18
presentation templates and more than 20 colour schemes, enabling visual
customization and institutional branding. Eleven output languages are supported,
alongside
two slide structures: Default Layout, which combines titles and content, and
Section-Header Layout, which introduces dedicated section-title slides. This
approach reflects established presentation-design principles emphasizing
consistent layouts and the separation of content from visual
formatting~\cite{scanny_pptx_slides_nd}.

Building on these configuration options, presenter personalization allows users
to select from six predefined avatars---Khalid, Zayed, Sophie, Ji-Yeon, James,
and Ryan---or upload a personal presenter video in MP4 format. Narration can be
generated through standard synthetic voices using Edge
TTS~\cite{rany2_edge_tts_nd} or personalized through XTTS~v2, which supports
multilingual voice cloning from short reference recordings~\cite{coqui_xtts_nd}.
Voice and avatar settings are configured independently, enabling different
combinations of narration and visual presentation, subject to appropriate
authorization.

For podcast generation, users upload PDF or DOCX documents and configure the
language, number of speakers, duration, and conversational style. The system
supports two to four speakers; each assigned a name and gender-based voice
setting. Target durations are 20, 40, or 60 minutes, while conversational styles
include casual discussion, academic dialogue, and debate. These parameters guide
script generation and multi-speaker audio production.

Following submission, the Flask backend validates user inputs, assigns a unique
Job~ID, and routes requests to the appropriate background-processing pipeline.
Presentation and video requests enter the slides/video pathway, while podcast
requests are directed to a dedicated audio-production pathway. The frontend
periodically polls the backend using the assigned Job~ID to retrieve progress
updates and completed outputs. This architecture follows established
asynchronous request--reply principles, which separate long-running backend
operations from frontend requests while enabling users to monitor processing
status~\cite{microsoft_async_reply_nd}.

By separating computationally intensive tasks from the initial HTTP request,
this approach helps maintain interface responsiveness. However, its capacity to
handle concurrent workloads and recover from interrupted operations depends on
the underlying thread-based execution and state-management mechanisms. As
established software-architecture guidance emphasizes, effective background
processing also requires appropriate failure handling, resource management, and
mechanisms for communicating task completion~\cite{microsoft_background_jobs_nd}.

Stage~1 therefore provides a unified but configurable entry point for multimedia
generation, combining document validation, visual customization, multilingual
settings, presenter personalization, podcast configuration, and independent
workflow routing.

\subsection{Stage 2A: File Processing (Slides and Video Path)}
Stage~2A establishes the document-processing foundation of HikmaProf's
presentation and video-generation pipeline by transforming uploaded materials
into structured representations suitable for AI-driven content generation. The
system employs PyMuPDF to extract text and available layout information,
including paragraphs, headings, and document structure. PyMuPDF supports text
extraction at multiple levels, including blocks, words, and their positional
coordinates, providing a technical basis for identifying document organization
(Artifex Software n.d.)~\cite{artifex_pymupdf_extraction_nd}. The extracted
content is subsequently organized into a hierarchical representation that
preserves relationships between sections and supports coherent instructional
development.

To facilitate downstream processing, the extracted information is serialized
into an intermediate JSON file, designated \texttt{content.json}. JSON provides
a lightweight, language-independent format for exchanging structured data
between software components (Bray 2017, 3)~\cite{bray2017json}. This
representation is transferred to HikmaProf's TypeScript- and Node.js-based
processing pipeline, where section-boundary detection and content segmentation
organize the material into units suitable for individual slides. The approach is
consistent with research emphasizing the importance of preserving document
hierarchy when transforming academic texts into structured presentations (Fu et
al. 2022, 634--636)~\cite{fu_doc2ppt_2022}. Together, these operations seek to
maintain the source document's conceptual organization while converting
extensive material into manageable instructional components.

To support educator control and instructional accuracy, Stage~2A incorporates
two optional human-in-the-loop review checkpoints. The first provides an
interface through which users may inspect, edit, and reorder extracted content
blocks before AI processing. The second presents a preliminary slide plan for
review and approval before presentation generation proceeds. Together, these
mechanisms allow instructors to intervene in the organization and sequencing of
instructional material, reducing the likelihood that errors introduced during
document processing will propagate into subsequent generation stages.

Overall, Stage~2A establishes a structured and reviewable transition between
uploaded academic documents and AI-generated instructional presentations. By
combining document extraction, hierarchical content organization, segmentation,
and optional human oversight, the stage seeks to maintain source fidelity while
preparing instructional content for automated presentation development.

\subsection{Stage 2B: Podcast Processing}
Stage~2B provides a dedicated document-processing pathway for the generation of
multi-speaker educational podcasts, operating independently of the presentation
and video-generation branch. Following document submission, source materials in
PDF or DOCX format undergo text extraction and preprocessing to produce a
structured textual representation suitable for conversational script
development. The extracted material is subsequently divided into content chunks,
enabling the system to process longer documents while preserving the
informational context required for coherent educational dialogue.

A segment-planning component organizes the extracted material according to the
user's selected podcast duration of 20, 40, or 60 minutes. This determines the
number and approximate scope of dialogue segments generated during Stage~3B,
establishing a relationship between document coverage, conversational structure,
and intended episode length. Such planning reflects research emphasizing the
importance of structured content organization in maintaining thematic coherence
across extended AI-generated narratives (Hu et al. 2022,
2288--2290)~\cite{hu2022planet}. HikmaProf applies this principle to distribute
instructional content across podcast segments while supporting logical
transitions and minimizing repetition.

By separating podcast preprocessing from slide generation, Stage~2B accommodates
the distinct requirements of conversational audio production. Whereas
presentation generation organizes content into visually structured instructional
units, podcast production requires sequential dialogue, speaker coordination,
and conversational continuity. These challenges are highlighted by Ju et al.
(2025), whose research examines long-form, multi-speaker podcast generation and
the importance of dialogue structure for natural audio
production~\cite{ju2025mooncast}. This separation enables HikmaProf to support
different educational delivery formats through independent but coordinated
processing pipelines.

Collectively, these operations provide the content-processing foundation for
automated educational podcast production, transforming uploaded documents into
segmented source material suitable for subsequent dialogue generation and audio
synthesis.

\subsection{Stage 3A: AI Processing -- Slides}
Stage~3A constitutes the principal AI-driven generation component of HikmaProf's
presentation and video-production pathway. Building upon the structured document
representation produced during Stage~2A, this stage coordinates instructional
content development, editable presentation rendering, visual enhancement,
assessment generation, and personalized speech synthesis. These functions are
implemented through specialized processing modules that collectively transform
extracted source material into presentation-ready instructional outputs.

The process begins by transmitting the structured \texttt{content.json} file to
the DeepSeek API, which analyzes the extracted material and generates a
presentation plan in JSON format. DeepSeek's structured-output capabilities
facilitate the exchange of machine-readable content between successive
processing components (DeepSeek 2024)~\cite{deepseek_api_upgrade_2024}. The
generated plan specifies slide titles, body text, and corresponding narration
scripts, establishing a common representation for presentation rendering and
speech synthesis. This organization seeks to maintain coherence between visual
instructional content and spoken explanations.

The slide plan is subsequently transferred to a TypeScript-based rendering
module implemented using PptxGenJS, which supports programmatic creation of
PowerPoint presentations containing editable text, shapes, and images (PptxGenJS
Contributors n.d.)~\cite{pptxgenjs_nd}. The module applies the selected
template, layout, and colour scheme to generate an editable PPTX file, allowing
educators to revise instructional content before multimedia production. An
optional AI Slide Visuals component incorporates contextually relevant images
into designated slides, reflecting established multimedia learning principles
that emphasize the instructional value of combining verbal explanations with
meaningful visual representations (Mayer
2021)~\cite{mayer2021multimediaprinciple}.

Stage~3A also incorporates an LLM-driven assessment-generation module that uses
DeepSeek to produce multiple-choice questions and flashcards derived from the
generated slide content. By connecting assessment generation to the presentation
materials, the system seeks to support consistency between instructional
explanations and accompanying learning activities. Nevertheless, the accuracy,
difficulty, and pedagogical appropriateness of generated assessments remain
subject to instructor review and validation.

For personalized narration, voice-cloning requests are directed to a dedicated
XTTS~v2 synthesis server operating on port 5001. The server receives
slide-specific narration scripts together with the user's reference audio
recording and produces corresponding synthesized WAV files. These audio outputs
are subsequently available for synchronization with the generated presentation
during video compositing. Separating voice synthesis from the main Flask
application process provides a degree of operational isolation, allowing
GPU-intensive speech-generation tasks to be managed independently of other
content-processing components.

This architectural separation is particularly relevant to the computational
demands and potential failures associated with neural speech synthesis,
including CUDA-related errors and GPU resource limitations. Although operating
XTTS~v2 as a separate service can reduce the direct impact of synthesis failures
on the principal application process, reliable recovery also depends on
appropriate error handling, request management, and retry mechanisms.

Overall, Stage~3A integrates language-model-based instructional planning,
editable presentation rendering, visual enhancement, assessment generation, and
personalized narration within a coordinated production pathway. Its modular
design seeks to support consistency across instructional outputs while retaining
opportunities for subsequent educator review, refinement, and synchronization
during final video generation.

\subsection{Stage 3B: AI Processing -- Podcast}
Stage~3B manages the AI-driven generation of educational podcasts by
transforming the segmented documents produced during Stage~2B into structured,
multi-speaker discussions. Individual content segments are submitted to the
DeepSeek API, which generates multi-turn dialogue scripts based on user-defined
parameters, including speaker identities, gender settings, conversational style,
and intended duration. This approach reflects recent developments in automated
podcast generation, particularly the importance of structured dialogue and
conversational coherence in producing natural, extended audio discussions (Ju et
al. 2025)~\cite{ju2025mooncast}. HikmaProf applies these principles to present
key concepts from source documents through accessible conversational exchanges.

Following dialogue generation, individual speaker turns are converted into
synthesized speech using the Edge TTS engine, which supports multilingual voice
selection and distinct voice characteristics (rany2
n.d.)~\cite{rany2_edge_tts_nd}. Each speaker is assigned an appropriate
synthetic voice, maintaining auditory differentiation throughout the discussion.
The resulting audio segments are assembled sequentially to preserve dialogue
order and continuity, producing a unified educational podcast recording.

During audio assembly, introductory and concluding jingles are incorporated to
provide a consistent episode structure. The individual speech segments are then
concatenated into a continuous audio recording, while a complete textual
transcript is preserved alongside the generated podcast. Providing both audio
and transcript outputs supports accessibility, content review, and subsequent
instructional reuse.

Overall, Stage~3B extends HikmaProf's document-processing capabilities beyond
visual presentations and narrated lectures by supporting automated
conversational audio production. Its separation from the slides/video pipeline
enables educational podcasts to be generated independently while remaining part
of the platform's integrated content-production environment.

\subsection{Stage 2C/3C: Document Intelligence Processing}
Stage~2C/3C provides a dedicated processing pathway for HikmaProf's standalone
document-intelligence capabilities, including automated assessments,
document-grounded AI tutoring, summarization, and lecture-note generation.
Unlike the multimedia pipelines, this branch combines document extraction with
task-specific AI processing, eliminating the need for slide rendering, speech
synthesis, or audiovisual compositing. This separation allows users to access
individual educational services without initiating the complete
multimedia-production workflow.

Document processing begins with text extraction using format-specific libraries:
PyMuPDF for PDF documents, python-docx for Word files, and python-pptx for
PowerPoint presentations. These tools provide programmatic access to document
text and structural elements (Artifex Software n.d.; Scanny
n.d.)~\cite{artifex_pymupdf_basics_nd,scanny_pptx_text_nd}. Unlike Stage~2A,
this pathway processes extracted text directly without creating an intermediate
\texttt{content.json} file. The input is limited to approximately 7,000--8,000
words before submission to the language model. This constraint warrants
attention because research demonstrates that language models may struggle to
retrieve relevant information consistently from lengthy contexts, potentially
affecting the completeness of generated outputs (Liu et al. 2024,
157--159)~\cite{liu2024lostinthemiddle}.

Building on this extracted content, the assessment module submits a
task-specific request to the DeepSeek API, generating eight multiple-choice
questions, eight true/false statements, and eight flashcards. Research on
educational question generation supports the potential of pretrained language
models to produce scalable, source-based assessment materials (Bulathwela, Muse,
and Yilmaz 2023)~\cite{bulathwela2023scalable}. HikmaProf returns these outputs
in JSON format and stores them in a job-specific assessment file, enabling
integration with its existing interactive quiz interface. Certificate generation
occurs separately during Stage~4 and is triggered when learners achieve a quiz
score of at least 70\%.

The `AI Tutor' module follows a different processing model to support
interactive, multi-turn dialogue. Rather than generating an immediate response
during initial document upload, the system stores the extracted document text in
a job-specific file for subsequent retrieval. Each learner question triggers a
separate DeepSeek API request that incorporates the stored source text and a
bounded selection of preceding conversational exchanges. This mechanism enables
the tutor to maintain contextual continuity across successive questions without
requiring a persistent server-side conversation object. By repeatedly supplying
the document content to the language model, the system seeks to ground its
responses in the uploaded instructional material, although source fidelity and
response accuracy remain dependent on the model's performance and the
completeness of the retained text.

The `Summarizer' module processes extracted document content through a
task-specific DeepSeek prompt to generate a structured JSON summary. Similarly,
the `Lecture Notes' module produces organized instructional materials containing
section headings, key terms, and principal takeaways. These functions build upon
advances in neural abstractive summarization, which enable language models to
identify and reformulate important information from source documents (Zhang et
al. 2020, 11328--11330)~\cite{zhang2020pegasus}. DeepSeek's structured-output
capabilities further support the representation of generated content in
machine-readable formats suitable for subsequent formatting and instructional
adaptation (DeepSeek n.d.)~\cite{deepseek_json_output_nd}.

Unlike computationally intensive multimedia production, these
document-intelligence services operate through a synchronous request--response
architecture. Assessment, summarization, and lecture-note generation typically
involve a single task-specific language-model request, while conversational
tutoring initiates a separate request for each learner question. This approach
reflects established application-design principles distinguishing relatively
short operations from longer-running background tasks that require asynchronous
execution~\cite{microsoft_async_reply_nd}. Under the reported
operating conditions, HikmaProf's document-intelligence modules generally return
results within approximately 10--20 seconds, although processing time varies
with document length, server load, network conditions, and API latency.

Overall, Stage~2C/3C extends HikmaProf from a multimedia-generation platform
into a broader document-grounded instructional support environment. By providing
direct access to assessment development, conversational tutoring, summarization,
and lecture-note preparation, this pathway enables educators and learners to
engage with source materials independently of the more resource-intensive
presentation and video-production workflows.

\subsection{Stage 4: Runtime Processing and Output Delivery}
Stage~4 manages the final assembly, encoding, and delivery of educational
materials generated through HikmaProf's distinct processing pathways. For the
presentation/video and podcast branches, this stage consolidates previously
generated content into downloadable instructional artifacts, while the
standalone document-intelligence services employ direct response and export
mechanisms suited to their comparatively lightweight processing requirements.

Within the presentation and video-generation pathway, the editable PowerPoint
file produced during Stage~3A is rendered into high-resolution PNG images, with
each slide represented as an individual visual frame. These frames establish the
visual foundation of the generated lecture. Corresponding narration audio is
supplied through either the default edge-tts synthesis engine or the XTTS~v2
voice-cloning service, depending on the configuration selected during Stage~1.

FFmpeg and MoviePy are subsequently employed to synchronize slide frames with
their corresponding narration segments and assemble the final audiovisual
sequence. Both frameworks support video compositing, audio integration, and
sequential clip processing, providing the technical foundation for automated
lecture production (FFmpeg Developers n.d.; MoviePy Contributors
n.d.)~\cite{ffmpeg_filters_nd,moviepy_compositing_nd}. Where presenter
integration is enabled, HikmaProf incorporates either a predefined presenter
video or a user-uploaded MP4 recording into the slide layout. The resulting
content is encoded as a single MP4 lecture, with slide transitions, narration
timing, and presenter placement coordinated throughout rendering. Upon
completion, the Flask application provides access to the editable PPTX
presentation, narrated MP4 lecture, and associated assessments. Podcast
workflows similarly produce downloadable MP3 recordings and corresponding
transcripts.

In contrast, the document-intelligence pathway delivers generated materials
directly through the application interface, reflecting its primarily synchronous
processing architecture. The Assessment module presents multiple-choice
questions, true/false items, and flashcards through the same interface used for
presentation-derived assessments. Learners achieving a quiz score of at least
70\% become eligible for an automatically generated completion certificate. This
document is produced using ReportLab, a Python library supporting programmatic
PDF creation and graphical formatting (ReportLab Software
n.d.)~\cite{reportlab_pdfgen_nd}. Each certificate incorporates a decorative
border, gold ribbon seal, and unique identifier. These certificates serve as
platform-issued records of assessment completion rather than independently
accredited educational qualifications.

The AI Tutor module returns individual responses as they are generated, with
conversational history maintained within the browser during the active
interaction. For subsequent requests, the relevant conversation context is
transmitted with the stored document content to support contextual continuity.
The Summarizer and Lecture Notes modules display their structured outputs
directly within the interface and provide an additional export endpoint for
generating formatted DOCX documents. The Lecture Notes module also includes a
dedicated print stylesheet, enabling users to produce PDF handouts through the
browser's print functionality.

Taken together, these output mechanisms support different instructional
production and consumption requirements within a shared platform. The multimedia
branches prioritize the assembly and retrieval of downloadable audiovisual
artifacts, whereas the document-intelligence branch emphasizes direct
interaction, rapid content access, and flexible document export. This
differentiation allows HikmaProf to accommodate both computationally intensive
educational media production and immediate document-based learning activities
without requiring all functions to follow an identical processing model.


\section{System Implementation}
\label{sec:implementation}

\subsection{Technology Stack}
HikmaProf is implemented as a modular, full-stack web application integrating a
Python-based backend, a TypeScript and Node.js presentation-generation pipeline,
external large language model services, and a dedicated neural voice-cloning
component. Its technology stack supports document ingestion, instructional
content generation, editable presentation rendering, speech synthesis,
audiovisual production, assessment development, and output delivery. By
distributing these functions across specialized components, the architecture
seeks to preserve component independence while coordinating operations through a
unified application interface.

At the application level, the Flask web framework manages HTTP requests, user
submissions, processing jobs, and access to generated artifacts. Werkzeug's
ProxyFix middleware supports deployment behind trusted reverse proxies by
interpreting forwarded request information when appropriately configured
(Pallets Projects n.d.-a)~\cite{pallets_proxyfix_nd}. Computationally intensive
tasks execute in background threads, while an in-process Python dictionary
maintains job status. Access to this shared state is synchronized using
\texttt{threading.Lock}, consistent with Python's documented mechanisms for
coordinating concurrent threads (Python Software Foundation
n.d.)~\cite{python_threading_nd}. Intermediate files and completed outputs are
stored in job-specific directories following the structure
\texttt{output/jobs/<job\_id>/}, linking each request to its corresponding
artifacts.

Building on this infrastructure, the document-processing layer employs
specialized libraries to extract content from different source formats. PDF
documents are processed using pdfplumber and PyMuPDF, while Word and PowerPoint
files are handled through python-docx and python-pptx, respectively. For scanned
or image-based materials, Tesseract OCR provides optical character recognition,
enabling the extraction of printed text from images (Tesseract OCR Developers
n.d.)~\cite{tesseract_manual_nd}. PyMuPDF additionally supports text extraction
at the block, word, and positional levels, facilitating subsequent document
organization and analysis (Artifex Software
n.d.)~\cite{artifex_pymupdf_extraction_nd}. Together, these components prepare
source materials for AI-driven presentation generation, instructional
assessment, and document-grounded learning services.

The AI content-generation layer uses the DeepSeek API, specifically the
\texttt{deepseek-chat} model, to support presentation planning, narration-script
development, podcast dialogue generation, automated assessments, conversational
tutoring, document summarization, and lecture-note preparation. Generated
content is exchanged between components through structured JSON representations,
consistent with DeepSeek's support for machine-readable outputs (DeepSeek
n.d.)~\cite{deepseek_json_output_nd}. This shared language-model service enables
coordinated content processing while allowing each instructional task to retain
its own prompting and output requirements.

Building on this structured content, editable presentation generation is managed
through a TypeScript and Node.js pipeline invoked by the Python backend as a
subprocess. Using PptxGenJS, the system programmatically constructs PowerPoint
presentations incorporating user-selected templates, layouts, colour schemes,
and generated instructional content (PptxGenJS Contributors
n.d.)~\cite{pptxgenjs_nd}. The resulting PPTX files preserve editable text and
presentation elements, enabling instructor modification. An optional self-hosted
ERNIE-based image-generation service provides contextual illustrations for
selected slides.

The speech-synthesis layer combines standard narration with personalized voice
generation. Microsoft Edge TTS, accessed through the edge-tts Python package,
provides synthetic narration, while Google Text-to-Speech (gTTS) serves as a
fallback. Personalized narration is generated through XTTS~v2, hosted as a
separate service on port 5001. XTTS~v2 supports multilingual voice cloning using
reference audio, enabling speech synthesis that approximates the characteristics
of an authorized speaker (Coqui AI n.d.; rany2
n.d.)~\cite{coqui_xtts_nd,rany2_edge_tts_nd}. Separating this GPU-intensive
component from the main application provides operational isolation and reduces
dependencies between voice synthesis and other backend services.

The multimedia-production layer uses MoviePy and FFmpeg to synchronize
presentation slides, narration, and presenter-video footage. MoviePy supports
programmatic clip composition and audiovisual assembly, while FFmpeg provides
encoding and an alternative rendering pathway when MoviePy processing fails
(MoviePy Contributors n.d.; FFmpeg Developers
n.d.)~\cite{moviepy_compositing_nd,ffmpeg_docs_nd}. These components produce
downloadable MP4 lectures, while the podcast pipeline assembles synthesized
speaker turns into MP3 recordings accompanied by transcripts.

The assessment and document-intelligence layer integrates directly with Flask
and uses DeepSeek-generated outputs to support multiple-choice questions,
true/false assessments, flashcards, document-grounded tutoring, summarization,
and lecture-note preparation. The assessment module also uses ReportLab to
produce personalized PDF certificates through programmatic text and graphics
rendering (ReportLab Software n.d.)~\cite{reportlab_pdfgen_nd}. Summaries and
lecture notes can be exported as formatted DOCX files, with lecture notes
additionally supporting browser-based PDF printing. Together, these components
extend HikmaProf beyond multimedia production into integrated educational
assessment and document-based learning support.

Finally, job management and artifact persistence are implemented through
in-memory state tracking and local filesystem storage. Each
multimedia-generation request is assigned a unique identifier, which associates
its processing status with the corresponding intermediate and final outputs.
Although this approach provides a relatively straightforward mechanism for
coordinating background operations, the persistence of job-state information and
recovery from application restarts depend on additional implementation measures
beyond the in-process dictionary. Consequently, the current architecture should
be understood as providing modular workflow coordination, with broader
scalability and fault-tolerance capabilities requiring further evaluation.

Overall, HikmaProf's technology stack combines established open-source
libraries, external language-model services, and specialized AI components
within a coordinated educational content-generation environment. Its
architectural contribution lies primarily in the integration of these
technologies into a configurable workflow that supports editable presentations,
personalized narrated lectures, educational podcasts, interactive assessments,
and document-grounded learning services. The effectiveness of this integration
must ultimately be demonstrated through empirical assessment of system
reliability, processing efficiency, output quality, and practical usability.

\subsection{DeepSeek-Based Content Generation}
HikmaProf employs the DeepSeek \texttt{deepseek-chat} large language model,
accessed through its REST API, as the principal engine for AI-driven
instructional content generation. Within the presentation pipeline, DeepSeek
performs two complementary functions: transforming extracted documents into
structured instructional presentations and generating prompts for AI-assisted
visual enhancement. Its support for machine-readable JSON outputs facilitates
communication between processing components and the organization of generated
content (DeepSeek n.d.-a)~\cite{deepseek_json_output_nd}.

The first function converts extracted document content into a JSON-formatted
slide plan containing titles, key discussion points, speaker notes, and
slide-specific narration scripts. This shared representation supports coherence
between slide content and spoken explanations. The model is configured with a
temperature of 0.2 to encourage more focused and consistent generation,
reflecting the relationship between sampling parameters and output variability
(DeepSeek n.d.-b)~\cite{deepseek_chat_api_nd}. Nevertheless, a lower temperature
does not guarantee factual accuracy, making source verification and instructor
review essential before final rendering.

The second function generates text-to-image prompts based on the semantic
content of individual slides. These prompts accommodate presentation
themes, including dark technology, light, corporate, neon, and minimalist
styles, and visual formats such as icon-based layouts, architectural diagrams,
flowcharts, comparison panels, and thematic overviews. Research on text-to-image
generation demonstrates the importance of descriptive prompts for improving
alignment between textual instructions and generated imagery (Betker et al.
2023)~\cite{betker2023betterCaptions}. HikmaProf applies this approach to
produce slide-specific visual descriptions intended to reinforce instructional
concepts and maintain presentation consistency.

To maintain contextual relevance, visual-prompt generation incorporates an
excerpt of approximately 5,000 characters from the source document, together
with a detailed system prompt specifying visual-style conventions,
content-extraction rules, and layout requirements. This approach encourages the
model to incorporate terminology and concepts from the uploaded material rather
than relying exclusively on generic visual descriptions. Nevertheless, the use
of a fixed-length excerpt introduces potential limitations when important
concepts fall outside the selected text, making the selection and
representativeness of source excerpts relevant considerations for content
fidelity.

Both content-generation operations are configured with a maximum output length
of 2,000 tokens and a request timeout of 60 seconds. These parameters establish
practical limits on model output and execution duration, although their adequacy
depends on document complexity, requested presentation length, and the structure
of the generated response.

Overall, the DeepSeek-based generation layer provides the semantic foundation of
HikmaProf's presentation workflow by coordinating instructional content
organization and context-sensitive visual planning. Its contribution lies in
producing structured intermediate outputs that can be interpreted by downstream
rendering and synthesis components while supporting consistent integration of
text, narration, and presentation design.

\subsection{Presentation Generation Engine}
Slide rendering is managed by a TypeScript pipeline triggered from the Flask backend as a child process using \texttt{npx ts-node src/pipeline.ts}, with a 2.5-hour timeout to handle longer documents. Configuration parameters such as template style, color scheme, slide layout, target language, slide count, and AI image count are supplied via environment variables, enabling full configurability at the call site without altering the TypeScript code. The pipeline uses PyMuPDF to parse the uploaded document and saves the extracted content to a \texttt{content.json} file, which acts as the interface between the parsing phase and the LLM-based content organization stage. The slide plan structured by DeepSeek is then used by the \texttt{pptxgenjs}-based rendering module, which applies the chosen template, assigns color scheme tokens to slide element colors, arranges titles, bullets, and images based on the active layout rules, and saves a fully editable PPTX file to \texttt{output/final/}. A companion narration transcript file is also created, including narration scripts for each slide separated by \texttt{\#\# Slide N} markers for downstream audio generation. Pipeline progress is reported to the Flask process via a shared \texttt{progress.txt} file that is polled every 500 ms by a dedicated monitor thread. This setup enables real-time job status updates to be delivered to the frontend efficiently, without requiring complex inter-process communication. Overall, the presentation-generation engine establishes a connection between
structured document interpretation, AI-driven instructional planning, editable PowerPoint production, and narration preparation. Its modular implementation enables the system to coordinate Python-based application management with TypeScript-based presentation rendering while preserving intermediate artifacts for subsequent multimedia processing and instructor review.

\subsection{Narration and Voice-Cloning Module}
HikmaProf incorporates a three-layer speech-synthesis architecture combining
multilingual narration, personalized voice cloning, and fallback processing.
Microsoft Edge TTS serves as the primary narration engine, Google Text-to-Speech
(gTTS) provides an alternative synthesis mechanism, and XTTS~v2 supports
personalized voice generation. Together, these components enable flexible speech
production according to user preferences and service availability.

The primary narration pathway uses Edge TTS to synthesize speech from
slide-specific scripts. The engine supports configurable speech rate, pitch, and
volume, allowing HikmaProf to apply language-dependent prosodic adjustments
(rany2 n.d.)~\cite{rany2_edge_tts_nd}. These include speech-rate reductions
ranging from approximately $-$5\% for English to $-$12\% for Arabic, pitch
adjustments, and sentence-boundary pauses of approximately 380--500
milliseconds. Text preprocessing recognizes both Western and Arabic punctuation
to determine pause locations. These settings are intended to improve narration
intelligibility and naturalness, although their effectiveness requires
perceptual evaluation.

Voice selection follows the presenter's configuration, with gender-based
preferences mapped to a curated collection of 29 Microsoft neural voices. The
available configurations support languages including English, Arabic, French,
German, Spanish, Chinese, Turkish, Urdu, Italian, Portuguese, and Russian. This
arrangement enables multilingual instructional delivery, although speech quality
and available voice characteristics may differ across languages.

Following synthesis, FFmpeg applies EBU R128 loudness normalization to reduce
variations in perceived audio volume. The configuration specifies an integrated
loudness target of $-$16 LUFS, a maximum true peak of $-$1.5 dBTP, and a
loudness range target of 11 LU, using parameters supported by FFmpeg's loudnorm
filter (FFmpeg Developers n.d.)~\cite{ffmpeg_loudnorm_nd}. When Edge TTS is
unavailable, HikmaProf invokes gTTS as a fallback, segmenting narration inputs
exceeding 200 characters before synthesizing and assembling the corresponding
audio.

For personalized narration, a separate XTTS~v2 service receives slide-specific
scripts and user-provided reference recordings. XTTS~v2 supports multilingual
and cross-language voice cloning from short audio samples, enabling the
synthesis of speech resembling a reference speaker (Coqui AI
n.d.)~\cite{coqui_xtts_nd}. Before processing, HikmaProf converts uploaded
recordings into mono WAV files at 22,050 Hz, removes leading and trailing
silence using a $-$50 dB threshold, and applies loudness normalization. The
processed reference audio is then submitted to the voice-cloning service, which
returns synthesized WAV output through an HTTP interface.

The XTTS~v2 service operates independently of the main Flask application to
isolate GPU-intensive synthesis. Error-handling procedures sanitize text by
removing incompatible Unicode characters and control sequences. Where
CUDA-related errors occur, the system attempts to reload the synthesis model
before retrying subsequent operations. Although these measures support recovery
from certain failures, their effectiveness depends on the nature of the error
and the availability of computational resources. Collectively, the architecture
integrates standard and personalized narration while providing alternative
processing pathways for multimedia lecture production.

Overall, the narration module combines multilingual neural speech synthesis,
audio-level normalization, fallback processing, and personalized voice cloning
within a unified instructional production workflow. Its design seeks to provide
flexible narration options while maintaining compatibility with downstream
video-compositing operations. The quality of these outputs should ultimately be
evaluated through measures of speech intelligibility, pronunciation accuracy,
speaker similarity, prosodic naturalness, and audiovisual synchronization.

\subsection{Avatar-Generation Module}
HikmaProf incorporates a presenter-avatar module that integrates prerecorded
instructor representations into automatically generated video lectures. The
system supports six predefined presenter videos, collectively designated the
Hikma Avatar set, alongside user-uploaded MP4 recordings. In both
configurations, presenter footage is integrated through video compositing rather
than real-time facial animation or lip synchronization. This approach allows
existing video assets to be positioned and combined with instructional slides
without requiring facial-animation synthesis during rendering. Such processing
is supported by established video-compositing frameworks that combine
independently positioned visual layers within a common output frame (MoviePy
Contributors n.d.)~\cite{moviepy_compositing_nd}.

The module provides two presentation configurations: a side-panel layout and a
corner-overlay layout. The side-panel configuration reserves approximately 22\%
of the frame width for a presenter region positioned beside the instructional
content. Its visual design incorporates a navy-to-indigo gradient, a blurred
purple radial glow, three concentric decorative rings, a lower dot-grid pattern,
and a separator line. The presenter occupies approximately 68\% of the panel
width within a circular crop framed by a white border. These graphical elements
are constructed through frame-level processing using Pillow, which supports
geometric drawing, image masks, and Gaussian-blur effects (Pillow Contributors
n.d.)~\cite{pillow_imagedraw_nd}. The layout is intended to distinguish the
presenter from the instructional material while preserving most of the frame for
slide content.

A presenter-identification card appears beneath the avatar, combining a dark
rounded background, purple accent bar, and white text displaying the presenter's
name. This information is retrieved from either the predefined avatar
configuration or user-provided metadata, enabling consistent identification
across generated lectures.

Alternatively, the corner-overlay configuration places a circular presenter
video in one of the four corners of the slide frame. The presenter occupies
approximately 19\% of the slide height and is accompanied by a blurred
elliptical shadow and a semi-transparent rounded background. This smaller
representation is designed to limit obstruction of instructional materials while
maintaining presenter visibility. Research on instructor presence in educational
videos suggests that visible presenters can support social and attentional
engagement, although their effects on learning performance vary across
instructional contexts (Polat 2023)~\cite{polat2023instructors}. Accordingly,
HikmaProf offers both layouts as configurable design options rather than
assuming that greater presenter visibility necessarily improves learning
outcomes.

In both configurations, presenter-video clips are repeated as necessary to match
the duration of the corresponding narration segments. A 0.5-second fade-in
transition is applied at the beginning of each slide segment to reduce abrupt
visual appearances and improve continuity between successive slides. The
presenter footage is incorporated without its original audio, allowing the
synthesized narration to serve as the primary spoken component of the lecture.

The avatar module therefore emphasizes configurable visual presentation and
efficient multimedia compositing rather than the generation of novel,
speech-synchronized facial animation. Although this approach supports consistent
instructor representation with comparatively limited processing demands, looping
prerecorded footage does not inherently guarantee lip synchronization between
the displayed presenter and the generated narration. Consequently, the
perceptual naturalness and pedagogical suitability of the resulting videos
should be evaluated independently of their technical rendering quality.

Overall, the avatar-generation module extends HikmaProf's personalization
capabilities by providing configurable presenter identities, alternative spatial
layouts, and automated integration with slide-based instructional videos. Its
contribution lies in coordinating user-selected presenter media with generated
educational content while supporting visual consistency, rendering efficiency,
and institutional or individual presentation preferences.

\subsection{Video-Assembly Pipeline}

HikmaProf's video-assembly pipeline transforms generated presentations,
synthesized narration, and selected presenter footage into synchronized
instructional videos through a sequential processing workflow. The pipeline
coordinates slide rendering, transcript segmentation, speech synthesis,
presenter-video integration, audiovisual compositing, and final encoding. These
operations maintain the correspondence between individual slides and their
narrated explanations while supporting different voice-generation and
presenter-display configurations.

The first stage converts the generated PowerPoint presentation into PDF format
through a system subprocess. The resulting PDF is rasterized into
high-resolution PNG images using the \texttt{pdf2image} Python library, which
interfaces with Poppler's PDF-rendering utilities (Belval n.d.; Poppler
Developers n.d.)~\cite{belval_pdf2image_nd,poppler_pdftoppm_nd}. Each slide is
converted into an individual image, providing a standardized visual input for
subsequent video composition. This intermediate representation separates
audiovisual rendering from PowerPoint editing while preserving the original
editable PPTX presentation for instructor modification.

The second step generates slide-specific narration according to the voice
configuration selected during job initialization. Individual scripts are
extracted from the companion transcript using regular expressions that identify
standardized \texttt{\#\# Slide N} markers. These segments are subsequently
processed through Microsoft Edge TTS, XTTS~v2, or the gTTS fallback engine,
depending on user preferences and service availability. XTTS~v2 supports
multilingual speech synthesis and reference-based voice cloning, providing an
alternative to standard synthetic narration (Coqui AI
n.d.)~\cite{coqui_xtts_nd}. When fewer narration segments are extracted than
rendered slides, a secondary word-count-based segmentation procedure
approximates the required alignment. Although this fallback maintains processing
continuity, it does not guarantee that narration boundaries correspond precisely
to their intended slide content.

The third step retrieves presenter footage from either the predefined Hikma
avatar directory or the user-uploaded MP4 repository. The selected video is
prepared for compositing according to the presenter layout specified during job
initialization. This mechanism enables the integration of existing presenter
recordings without requiring real-time facial animation or lip synchronization.

During the fourth step, each slide is processed independently through the
\texttt{compose\_slide\_video} function, which applies either the side-panel or
corner-overlay configuration. The renderer combines the slide image,
corresponding narration, and selected presenter footage into an individual MP4
segment. Video segments are encoded at 25 frames per second using H.264 video
compression and AAC audio encoding. MoviePy's \texttt{CompositeVideoClip}
provides the primary mechanism for combining visual layers, while an FFmpeg
\texttt{filter\_complex} overlay pipeline serves as an alternative when MoviePy
encounters processing errors (MoviePy Contributors n.d.; FFmpeg Developers
n.d.-a)~\cite{moviepy_compositing_nd,ffmpeg_filters_nd}. This dual-path approach
provides additional processing flexibility, although successful fallback
execution depends on the nature of the original error.

The fifth and final step concatenates the individual slide-video segments into a
continuous lecture recording. MoviePy's \texttt{concatenate\_videoclips}
function performs the primary assembly operation, while FFmpeg's concat demuxer
provides an alternative pathway (MoviePy Contributors n.d.; FFmpeg Developers
n.d.-b)~\cite{moviepy_compositing_nd,ffmpeg_concat_nd}. When input segments have
compatible stream parameters, FFmpeg can apply the \texttt{-c copy} option to
concatenate the encoded streams without transcoding, potentially reducing
processing time and avoiding additional compression losses. The completed MP4
lecture is stored in its corresponding job-output directory and made available
through the Flask download endpoint, \texttt{/api/download/<job\_id>/}.

Overall, the video-assembly pipeline provides a modular mechanism for combining
editable presentation outputs with synthesized narration and configurable
presenter representations. The use of independent slide-level segments
facilitates localized processing and provides alternative compositing pathways
when individual media-processing operations fail. Nevertheless, the
effectiveness of the approach depends on accurate transcript segmentation,
consistent audio-video synchronization, compatible encoding parameters, and
reliable recovery from rendering failures.

\subsection{Quiz-Generation Module}

HikmaProf incorporates a dual-path assessment-generation architecture designed
to produce instructional questions and revision materials from either
automatically generated presentations or independently uploaded source
documents. Both pathways employ the DeepSeek API for structured assessment
development and deliver their outputs through a common interactive learning
interface. This design enables assessment generation to function as an
integrated component of the multimedia-production pipeline while remaining
accessible as a standalone document-intelligence service.

Within the presentation-based pathway, HikmaProf submits generated slide content
and accompanying narration scripts to DeepSeek to produce eight multiple-choice
questions and eight flashcards. Each multiple-choice question includes four
answer options, an identified correct response, and a brief explanation derived
from the instructional material. The outputs are returned as structured JSON
objects and stored in the corresponding job directory for retrieval through the
assessment interface. Research on automated educational question generation
demonstrates the potential of pretrained language models to produce scalable,
source-based assessments (Bulathwela, Muse, and Yilmaz
2023)~\cite{bulathwela2023scalable}. HikmaProf similarly instructs the model to
restrict questions and explanations to the supplied material, although
prompt-based constraints cannot independently guarantee factual accuracy,
relevance, or instructional validity.

A standalone assessment pathway enables users to generate learning activities
directly from uploaded documents without initiating presentation or video
production. Extracted text is submitted through a single DeepSeek request,
producing eight multiple-choice questions, eight true/false statements, and
eight flashcards in structured JSON format. The response also includes an
inferred course title for subsequent certificate generation. This pathway
extends assessment functionality beyond multimedia production, providing an
independent mechanism for preparing formative learning activities from source
documents.

Both pathways converge within a common interface offering dedicated Quiz,
True/False, and Flashcards tabs, although available activities depend on the
selected generation pathway. Multiple-choice questions provide structured
response selection and explanatory feedback, while true/false statements
facilitate focused knowledge checks. Flashcards support repeated engagement with
instructional concepts. These functions are informed by research demonstrating
the benefits of retrieval practice and practice testing for knowledge retention
(Roediger and Karpicke 2006; Dunlosky et al.
2013)~\cite{roediger2006test,dunlosky2013improving}. However, their inclusion in
HikmaProf does not itself establish equivalent learning gains, which require
direct learner-based evaluation.

The automated certification component allows learners achieving at least 70\% on
the multiple-choice quiz to generate a personalized completion certificate.
After the learner submits their name, the Flask backend uses ReportLab to
construct a PDF incorporating an ornamental double border, decorative corner
elements, a vector-generated gold ribbon seal, and serif typography. ReportLab
supports programmatic PDF creation through graphical primitives and
text-rendering operations (ReportLab Software n.d.)~\cite{reportlab_pdfgen_nd}.
Each certificate includes a unique identifier derived from job information and a
timestamp, together with a stylized signing line generated without external
image assets.

These certificates constitute platform-issued records of assessment completion
rather than independently accredited educational credentials. The 70\% passing
threshold represents an application-defined criterion and should not be
interpreted as a validated measure of learner competence. The educational
significance of certification depends on question quality, alignment with
instructional objectives, assessment difficulty, and the integrity of the
evaluation process. Accordingly, further validation is necessary before these
certificates can be treated as reliable indicators of learning achievement.

Overall, the assessment-generation module extends HikmaProf's functionality
beyond multimedia content production by connecting source-grounded question
generation, interactive revision activities, and completion documentation within
a unified educational environment. Its pedagogical effectiveness should be
evaluated through independent review of question accuracy, cognitive complexity,
answer-key validity, and alignment with instructional learning objectives.

\subsection{AI Tutor Module}
HikmaProf's AI Tutor provides an interactive, document-grounded
question-answering environment that operates independently of the presentation
and video-generation pipeline. The module is designed to facilitate exploratory
learning, conceptual clarification, and sustained engagement with uploaded
instructional materials through a conversational interface. Unlike the
platform's static summarization and assessment services, the tutor supports
successive learner questions while incorporating a bounded history of earlier
exchanges to preserve conversational continuity.

The process begins when a learner uploads a document through the
\texttt{/api/tutor/start} endpoint. Depending on the source format, textual
content is extracted using PyMuPDF, python-docx, or python-pptx, following the
document-processing procedures employed elsewhere in the platform. The extracted
text is stored in a job-specific file, allowing subsequent tutor requests to
retrieve the source content without repeating the document-ingestion process. An
initial DeepSeek API request then generates an inferred document title and four
suggested starter questions, providing learners with an immediate means of
beginning their interaction with the uploaded material.

Subsequent learner questions are submitted through the
\texttt{/api/tutor/<job\_id>/ask} endpoint. For each request, the backend
retrieves the stored document text and constructs a task-specific system prompt
directing DeepSeek to generate pedagogically structured explanations grounded in
the uploaded material. The prompt requires the model to distinguish
document-supported information from supplementary knowledge introduced beyond
the source. This approach reflects the broader objective of grounding
language-model responses in external evidence, as explored in research on
retrieval-augmented generation (Lewis et al. 2020)~\cite{lewis2020retrieval}.
However, prompt-based grounding alone does not guarantee factual accuracy or
prevent unsupported explanations.

To maintain conversational continuity, HikmaProf incorporates up to eight
preceding conversation turns supplied by the client. These exchanges are
transmitted as structured chat messages, preserving the distinction between
learner questions and model responses. DeepSeek's Chat Completions API supports
role-specific message structures that allow conversational context to be
supplied across successive requests (DeepSeek n.d.)~\cite{deepseek_chat_api_nd}.
This arrangement enables context-dependent follow-up questions without requiring
the server to maintain a persistent conversation object. The extracted source
document remains stored in the associated job directory and is retrieved for
subsequent interactions.

The user interface displays generated responses using a restricted subset of
Markdown formatting, including bold text, inline code, and bulleted lists.
Document content and model-generated text are HTML-escaped before formatting is
applied to reduce the risk of executable markup entering the rendered page. This
design is consistent with established web-security guidance emphasizing
contextual output encoding and careful handling of untrusted content (OWASP
Foundation n.d.)~\cite{owasp_xss_nd}. Nevertheless, HTML escaping alone does not
guarantee protection against cross-site scripting; security depends on the
complete rendering process, including the handling of permitted formatting and
any subsequent HTML transformations.

Overall, the AI Tutor extends HikmaProf's document-intelligence capabilities by
enabling learners to examine instructional materials through a context-aware
conversational interface. Its architecture combines reusable document storage,
source-grounded prompting, bounded conversation history, and restricted output
rendering without requiring the multimedia-generation pipeline. The educational
reliability of this approach remains dependent on the accuracy and completeness
of document-grounded responses, appropriate handling of unsupported questions,
successful interpretation of contextual references, and the pedagogical quality
of generated explanations. These dimensions provide a foundation for subsequent
evaluation of the AI Tutor's instructional effectiveness.

\subsection{Summarization and Lecture-Notes Modules}
HikmaProf incorporates two complementary document-intelligence services, Smart
Summarizer and Lecture Notes, designed to transform uploaded educational
materials into structured resources for instructional preparation, independent
study, and knowledge revision. Both modules operate independently of the
presentation-generation pipeline and employ a lightweight processing
architecture based on direct document extraction followed by a task-specific
DeepSeek API request. This approach eliminates the need for intermediate slide
planning, PowerPoint rendering, and audiovisual production when users require
only textual learning resources.

The Smart Summarizer module processes uploaded documents through format-specific
text-extraction routines before submitting the extracted content to DeepSeek
using a task-specific generation prompt. The model produces a structured JSON
response containing a two- to three-sentence overview, six principal concepts
with brief explanations, five central arguments, and five concluding takeaways.
This approach draws on advances in neural abstractive summarization, which
enable language models to identify and reformulate salient information from
extended source materials (Zhang et al. 2020)~\cite{zhang2020pegasus}. The
predefined output structure is intended to facilitate rapid comprehension and
targeted review while maintaining a consistent organizational format. Summaries
can be generated in eleven supported languages, allowing users to adapt the
resulting materials to different linguistic preferences and instructional
contexts.

The Lecture Notes module follows a similar processing pathway but generates a
more detailed instructional representation. Its prompt specifies four to six
sequential sections, each containing a descriptive heading and a concise
explanatory paragraph. Sections may additionally incorporate up to three key
terms with brief definitions presented in a margin-note format. The notes
conclude with five summary points intended to support revision and examination
preparation. This organization reflects the broader educational use of
summarization and structured study materials, although research indicates that
summarization alone is generally less effective for long-term retention than
practice testing and distributed practice (Dunlosky et al.
2013)~\cite{dunlosky2013improving}. Accordingly, HikmaProf's lecture notes are
designed as complementary instructional resources rather than substitutes for
active learning and assessment.

Both modules return machine-readable JSON objects that are rendered within the
platform's interface. DeepSeek supports structured JSON generation, facilitating
the transfer of model-produced content to downstream application components
(DeepSeek n.d.)~\cite{deepseek_json_output_nd}. The same representations can be
submitted to a dedicated export endpoint, where the python-docx library
generates formatted Microsoft Word documents. The library supports programmatic
control over headings, paragraph styles, character formatting, and bulleted
lists (python-docx Contributors n.d.)~\cite{python_docx_nd}. Exported documents
preserve the principal organizational elements of the displayed summaries and
lecture notes, enabling educators and learners to edit, distribute, and
incorporate these materials into broader instructional resources.

The Lecture Notes module additionally provides a dedicated print stylesheet that
suppresses application-interface elements and optimizes the formatting of the
generated handout for printing. This enables users to save the displayed
material as a PDF through the browser's print dialog without requiring an
additional server-side PDF-generation dependency.

Collectively, the Smart Summarizer and Lecture Notes modules extend HikmaProf's
educational functionality by providing structured, multilingual, and exportable
textual learning resources directly from uploaded documents. Their principal
distinction lies in the level and organization of instructional detail: the
Summarizer emphasizes concise conceptual synthesis, whereas Lecture Notes
provides a more sequential and explanatory representation of the source
material. The quality of both outputs should ultimately be evaluated according
to source fidelity, completeness, conceptual accuracy, readability, and
suitability for their intended educational purposes.

\subsection{Multi-Speaker Educational Podcast Generation Module}

HikmaProf incorporates a multi-speaker podcast-generation module that transforms
uploaded academic and instructional documents into structured, dialogue-driven
educational audio. The module accepts PDF and DOCX files and produces
downloadable MP3 recordings featuring two to four AI-synthesized speakers,
accompanied by complete textual transcripts. By integrating document extraction,
language-model-based dialogue generation, neural speech synthesis, and automated
audio assembly, the module seeks to reduce the scripting, recording, and
post-production effort associated with educational podcast production. Recent
research on automated podcast generation similarly emphasizes the challenges of
maintaining conversational coherence and naturalness across extended,
multi-speaker interactions (Ju et al. 2025)~\cite{ju2025mooncast}.

Script generation begins with text extraction using PyMuPDF for PDF documents
and python-docx for Word files. The extracted content is submitted to the
DeepSeek \texttt{deepseek-chat} model, which constructs dialogue according to
predefined speaker roles and user-selected parameters. Speaker 1 functions as
the host, introducing topics, posing questions, and managing transitions, while
Speakers 2--4 act as guest experts who explain and interpret the source
material. The prompt enforces a consistent \texttt{Name: text} structure,
generally limiting host contributions to one to three sentences and guest
responses to three to five sentences. DeepSeek's conversational API supports
structured message exchanges, providing the underlying mechanism for this
role-based generation process (DeepSeek n.d.)~\cite{deepseek_chat_api_nd}.

Dialogue generation is further conditioned on three conversational styles:
casual, academic, and debate oriented. The casual configuration prioritizes
accessibility and natural conversational expression; the academic configuration
emphasizes conceptual precision and structured explanation; and the debate
configuration encourages respectful disagreement and consideration of
alternative interpretations. These settings provide flexibility in instructional
presentation while seeking to preserve the substantive meaning of the source
material.

For longer episodes, the pipeline divides the requested duration into nominal
20-minute segments, each processed through a separate DeepSeek request. Each
segment receives a distinct source excerpt of approximately 5,000 characters,
together with the final five dialogue turns from the preceding segment to
support contextual continuity. Approximately 60 speaker turns are requested per
segment, producing target episode durations of 20, 40, or 60 minutes. This
segmented approach addresses the broader challenge of sustaining coherent,
extended multi-speaker interactions identified in recent podcast-generation
research (Ju et al. 2025)~\cite{ju2025mooncast}. Nevertheless, actual playback
duration depends on dialogue length, speaking rate, and inserted pauses, while
segment-level processing may omit contextual relationships spanning source
excerpts.

Voice assignment and synthesis are implemented through Microsoft Edge TTS, with
each speaker receiving a distinct neural voice selected according to
user-specified gender preferences. HikmaProf maintains a curated pool of four
male and four female voices for each supported language. To increase auditory
differentiation, the system applies speaker-specific speech-rate adjustments of
$-$8\%, $-$2\%, +3\%, and +8\%. The edge-tts library supports configurable voice
selection and prosodic rate adjustments, enabling these variations during
synthesis (rany2 n.d.)~\cite{rany2_edge_tts_nd}. Each dialogue turn is rendered
as a separate MP3 segment for subsequent assembly.

Audio assembly introduces speaker-transition pauses to approximate
conversational pacing: 300 milliseconds for host-to-guest transitions, 700
milliseconds for guest-to-host transitions, and 500 milliseconds between guest
speakers. Each audio segment additionally receives a 60-millisecond exponential
fade-out through FFmpeg's areverse--afade--areverse processing sequence to
reduce abrupt audio boundaries. The segments are subsequently assembled using
FFmpeg's concat demuxer and processed through its loudnorm filter. The
normalization configuration targets $-$16 LUFS integrated loudness, $-$1.5 dBTP
maximum true peak, and a loudness range of 11 LU, consistent with parameters
supported by FFmpeg's EBU R128 loudness-normalization implementation (FFmpeg
Developers n.d.-a; FFmpeg Developers
n.d.-b)~\cite{ffmpeg_filters_nd,ffmpeg_concat_nd}. These operations are intended
to improve audio continuity and maintain consistent perceived loudness across
the completed recording, although their effectiveness requires direct evaluation
of the generated audio.

The module provides five principal user-configurable controls, encompassing
speaker count, speaker identity and gender, target language, conversational
style, and intended episode duration. Users may select between two and four
speakers, assign individual names and gender preferences, choose from eleven
supported languages, specify a casual, academic, or debate-oriented format, and
request an episode duration of 20, 40, or 60 minutes. Podcast generation
operates asynchronously through a background-processing thread, with progress
information communicated to the frontend through the existing job-polling
mechanism. These updates include the status of individual dialogue-generation
segments and the progression of speech synthesis across speaker turns.

Overall, the podcast-generation module extends HikmaProf's instructional
capabilities by converting document-based knowledge into configurable,
multi-speaker educational discussions. Its principal contribution lies in
coordinating source-grounded dialogue generation, speaker differentiation,
conversational pacing, and automated audio production within a unified workflow.
The effectiveness of this approach should be assessed in terms of factual
accuracy, conversational coherence, speech naturalness, actual episode duration,
and the pedagogical value of presenting academic content through simulated
dialogue.

\subsection{AI-Based Slide Image Generation}
HikmaProf incorporates an optional AI-assisted image-generation module designed
to enhance the visual representation of instructional content within
automatically generated presentations. When enabled, the module uses DeepSeek to
analyze the textual and conceptual content of selected slides and generate
descriptive text-to-image prompts. These prompts are subsequently submitted to a
self-hosted ERNIE-based image-generation service, which produces visual assets
intended to complement the corresponding instructional
material~\cite{zhang2021ernievilg}. This approach builds on advances in
text-conditioned image synthesis, particularly research demonstrating the
importance of descriptive textual representations for improving alignment
between prompts and generated imagery (Betker et al.
2023)~\cite{betker2023betterCaptions}.

The image-generation process operates alongside presentation planning, allowing
generated visuals to reflect slide-specific subject matter, thematic
organization, and selected presentation styles. By deriving prompts from
individual slide content, HikmaProf seeks to improve correspondence between
instructional explanations and visual representations while reducing reliance on
generic or manually sourced imagery. The resulting images are incorporated into
designated layouts during PowerPoint rendering. However, semantic relevance and
visual coherence should be regarded as design objectives rather than guaranteed
outcomes, since generative image models may produce inaccurate, ambiguous, or
conceptually misleading representations.

Importantly, the image-generation service operates as an optional component,
separate from the core document-to-presentation workflow. This architectural
separation follows established principles of modular software design, in which
independently managed components can be modified or replaced without requiring
extensive changes to the wider system (Parnas 1972,
1053--1055)~\cite{parnas1972decomposing}. Users may therefore generate
presentations without activating image synthesis, reducing additional processing
requirements. The modular arrangement also enables independent updates to the
visual-generation service and provides flexibility when computational resources,
processing time, or instructional objectives do not warrant AI-generated
illustrations.

Although contextually generated images may improve the visual appeal and
explanatory potential of presentations, their educational value depends on more
than aesthetic quality. Visual assets should accurately represent the source
material, avoid misleading depictions, and contribute meaningfully to conceptual
understanding rather than introducing unnecessary cognitive complexity.
Accordingly, the module's effectiveness should be evaluated through measures of
semantic relevance, visual quality, factual appropriateness, and alignment with
instructional objectives.

Overall, the AI-based slide image-generation module provides an optional
mechanism for enriching HikmaProf's editable presentations with
context-sensitive visual content while preserving the modularity of the
underlying production architecture.

\subsection{User Interface and Workflow}

HikmaProf provides a browser-based interface designed to support educators and
researchers throughout the instructional content-generation process without
requiring specialized expertise in AI configuration, multimedia editing, or
software development. Served through Flask using the
\texttt{index\_desktop.html} template, the interface organizes the workflow into
document upload, presentation configuration, presenter personalization, job
submission, progress monitoring, optional human review, and artifact retrieval.
This approach reflects established principles of human--AI interaction
emphasizing user control, system transparency, and opportunities for
intervention during automated processes (Amershi et al.
2019)~\cite{10.1145/3290605.3300233}.

The workflow begins with the upload of a supported document, followed by
configuration of the presentation template, colour scheme, target language,
slide layout, and requested slide count. Users then select presenter and
narration settings, including options for personalized voice cloning through
reference audio or integration of a custom presenter video. These controls allow
instructional content and presenter identity to be configured before
computationally intensive processing begins.

Upon submission, the Flask backend validates the request, assigns a universally
unique identifier (UUID), and creates a corresponding \texttt{job\_meta.json}
file containing relevant configuration metadata. Processing is initiated through
a background daemon thread, while the application returns an HTTP 202 Accepted
response containing the Job~ID. This arrangement follows the asynchronous
request--reply pattern, in which long-running operations are initiated
independently of the original HTTP connection and their status is subsequently
retrieved through a dedicated endpoint (Microsoft n.d.; Fielding, Nottingham,
and Reschke 2022)~\cite{microsoft_async_reply_nd,fielding2022http}.

During execution, the frontend periodically polls the
\texttt{/api/job/<job\_id>} endpoint to retrieve updated processing information.
A progress bar and descriptive stage labels communicate the status of document
extraction, instructional content generation, presentation finalization,
AI-assisted image production, and audiovisual compositing. These indicators
provide visibility into ongoing operations and help users distinguish completed
tasks from those awaiting execution. Such feedback is consistent with human--AI
interaction guidelines emphasizing the importance of communicating system
activity and enabling users to understand the progression of automated processes
(Amershi et al. 2019)~\cite{10.1145/3290605.3300233}.

The interface additionally incorporates two optional human-in-the-loop review
checkpoints. The first presents a preliminary slide plan for inspection before
PowerPoint rendering, allowing users to evaluate instructional structure and
determine whether modifications are required. The second provides a visual
positioning interface displaying slide thumbnails, through which users can
adjust the presenter representation before final video composition. These
checkpoints are designed to preserve instructor control over content
organization and audiovisual presentation, consistent with recommendations that
AI-assisted systems enable user correction and refinement (Amershi et al.
2019)~\cite{10.1145/3290605.3300233}. Their effectiveness, however, depends on the
extent of editing and approval functionality actually available within the
interface.

Following successful processing, HikmaProf provides access to the generated
artifacts, including editable PPTX presentations, narrated MP4 lectures, and
associated assessment materials. The workflow therefore combines automated
instructional production with configurable presentation settings and
opportunities for user-directed review.

The interface also clears the visible file-upload controls for voice-cloning
samples and custom presenter videos when the page is refreshed. This behavior
reduces the likelihood of previously selected local files being unintentionally
reused in subsequent submissions. However, clearing browser input fields does
not remove files already transmitted to the backend. Uploaded voice recordings
and presenter videos consequently require appropriate server-side controls
governing access permissions, secure storage, retention periods, and deletion.
Established file-upload security guidance emphasizes restricted access,
controlled storage locations, file validation, and appropriate handling of
potentially sensitive uploaded content (OWASP Foundation
n.d.)~\cite{owasp_file_upload_nd}. These safeguards should be explicitly
documented and verified before the platform's uploaded-media handling can be
characterized as secure or privacy-preserving.

Overall, HikmaProf's user interface is designed to connect a technically
complex, multi-stage generation architecture with an accessible instructional
authoring experience. By integrating guided configuration, asynchronous job
monitoring, human-review checkpoints, customizable presenter placement, and
centralized artifact retrieval, the interface seeks to support efficient
educational content production while preserving meaningful opportunities for
user intervention. Its effectiveness should ultimately be evaluated through
usability testing, task-completion rates, user satisfaction, and the extent to
which instructors can identify and correct content or presentation errors before
publication.


\section{Evaluation Methodology}
\label{sec:evaluation}

\subsection{Research Questions}
The evaluation of HikmaProf is guided by five interrelated research questions
examining functional coverage, workflow integration, personalization,
instructional output quality, and operational performance. The framework
combines feature-based comparison with considerations of software quality,
human--AI interaction, and multimedia instructional design. This
multidimensional approach is consistent with established software-evaluation
frameworks that distinguish functional suitability from performance and other
quality characteristics (ISO/IEC 2023)~\cite{iso_iec_25010_2023}. It also draws
on research emphasizing user control in AI-assisted systems and the importance
of coherent multimedia representations for effective instruction (Amershi et al.
2019; Mayer 2020)~\cite{10.1145/3290605.3300233,mayer2020multimedia}.

\begin{itemize}
    \item \textbf{RQ1:} How does HikmaProf compare with existing AI-assisted educational
    content-generation platforms in terms of functional coverage across document
    ingestion, editable presentation creation, narrated video production, podcast
    generation, voice personalization, and automated assessment development?

    \item \textbf{RQ2:} To what extent do the evaluated platforms support an integrated
    document-to-video-lecture workflow, and which production stages require manual
    intervention, external applications, or additional processing?

    \item \textbf{RQ3:} How do the evaluated platforms differ in their support for personalized
    voice cloning, presenter-video integration, multilingual narration, and
    user-configurable instructional content production?

    \item \textbf{RQ4:} To what extent do HikmaProf's generated presentations, narration scripts,
    audiovisual materials, and assessments demonstrate source fidelity, conceptual
    coherence, editability, and pedagogical relevance?

    \item \textbf{RQ5:} What trade-offs exist between workflow automation, personalization, user
    control, output quality, and processing efficiency, and how are these reflected
    in HikmaProf's measured performance and comparative functional coverage?
\end{itemize}

Collectively, these research questions establish a framework for assessing both
technical integration and the instructional characteristics of generated
outputs. RQ1--RQ3 focus on comparative functionality, workflow completeness, and
personalization, while RQ4 examines the quality and instructional suitability of
HikmaProf's generated materials. RQ5 addresses operational efficiency and the
potential trade-offs associated with increasing automation and personalization.

Importantly, these dimensions require distinct forms of evidence. Functional
coverage can be examined through structured feature matrices and documented
workflow testing, whereas source fidelity and pedagogical relevance require
systematic review of generated outputs. Processing efficiency should be assessed
using recorded execution times and reproducible hardware configurations.
Consequently, the evaluation distinguishes demonstrated system capabilities from
claims concerning educational effectiveness, which would require additional
learner-based empirical investigation.

\subsection{Compared Platforms}
HikmaProf is evaluated against six established AI-assisted platforms selected
for their relevance to presentation authoring, document transformation,
multimedia content production, and educational knowledge synthesis. The
comparison includes Beautiful.ai, Gamma, Presentations.AI, Canva AI, Kimi
Slides, and NotebookLM. These platforms represent distinct approaches to
AI-supported content creation, ranging from automated slide design to
document-grounded conversational learning. Their inclusion enables an
examination of functional coverage, workflow integration, and the extent to
which individual systems support the broader document-to-lecture production
process.

\textbf{Beautiful.ai} is a cloud-based presentation platform emphasizing automated visual
design and layout consistency. Its Smart Slides functionality dynamically
adjusts content alignment, spacing, and formatting as presentation elements are
modified. The platform focuses on simplifying professional slide development
through predefined layouts, automated design adjustments, and collaborative
editing capabilities (Beautiful.ai n.d.)~\cite{beautifulai_smart_slides_nd}.

\textbf{Gamma} provides AI-assisted presentation, document, and web-content generation
through a flexible editing environment. The platform supports content generation
from prompts, document imports, theme customization, multimedia integration, and
PowerPoint export. Its approach combines AI-generated content organization with
adaptable visual presentation formats, making it relevant to the evaluation of
document-driven authoring and editable presentation outputs (Gamma
n.d.)~\cite{gamma_import_nd}.

\textbf{Presentations.AI} specializes in transforming prompts and uploaded documents into
structured, professionally formatted presentations. Its capabilities include
automated narrative organization, adaptive slide layouts, brand-consistent
design, and editable PowerPoint exports. The platform is particularly relevant
to the comparison because it emphasizes the integration of content generation
and visual presentation design within a coordinated authoring workflow
(Presentations.AI n.d.)~\cite{presentationsai_slide_creator_nd}.

\textbf{Canva AI} integrates generative content creation with Canva's broader
visual-design and multimedia-editing environment. Its tools support AI-assisted
presentations, image generation, document creation, and selected
video-production activities. Through Magic Design and related functionality,
users can generate initial presentation structures, customize visual elements,
and incorporate multimedia assets (Canva n.d.)~\cite{canva_magic_design_nd}. The
availability and degree of automation of individual functions may vary according
to subscription tier and product configuration.

\textbf{Kimi Slides}, developed within Moonshot AI's Kimi ecosystem, supports
presentation generation from text prompts, uploaded documents, reference images,
and existing presentation templates. Its functionality encompasses automated
slide organization, visual design, editable presentation elements, and
document-to-slide transformation. These capabilities make Kimi Slides
particularly relevant to evaluating the conversion of source materials into
structured, visually coherent presentations (Moonshot AI
2026)~\cite{moonshot2026kimislides}.

\textbf{NotebookLM}, developed by Google, emphasizes document-grounded knowledge
synthesis and educational content generation. Its capabilities include
source-based conversational question answering, summarization, audio
discussions, narrated video overviews, presentation-style outputs, flashcards,
and quizzes. Unlike conventional presentation-design platforms, NotebookLM
primarily organizes its functionality around user-provided source materials and
the generation of learning-oriented representations. Its inclusion therefore
enables comparison with HikmaProf's document-intelligence, podcast, and
instructional content-generation capabilities (Google
2025)~\cite{google2025notebooklm}.

Collectively, these six platforms constitute a heterogeneous comparison group
encompassing automated presentation design, generative multimedia authoring, and
document-grounded learning support. This diversity allows the study to identify
differences in functional coverage and workflow integration while recognizing
that the evaluated systems have distinct intended purposes, technical
architectures, and target users. Consequently, the analysis focuses on the
availability and coordination of specified educational production functions
rather than assuming that all platforms pursue identical instructional
objectives.

The evaluation considers publicly accessible free or standard subscription
configurations available during the study period. Equivalent source documents
and comparable task parameters are used wherever supported.

\subsection{Evaluation Dataset}
HikmaProf is evaluated using academic source materials selected to examine the
transformation of scholarly documents into structured presentations, multimedia
instructional resources, and associated learning activities. The primary
benchmark consists of a 15-page academic research paper in PDF format, providing
a standardized input for assessing functional coverage and selected output
characteristics across HikmaProf and six competing platforms. This approach is
consistent with established software-quality evaluation principles emphasizing
functional suitability, performance efficiency, and clearly specified assessment
conditions (ISO/IEC 2023)~\cite{iso_iec_25010_2023}.

To enhance comparability, the evaluation prioritizes PDF inputs and equivalent
generation parameters wherever supported by the respective platforms. Relevant
document characteristics include page length, textual complexity, section
structure, technical terminology, and the presence of tables or figures. These
characteristics may influence document extraction, slide organization, narration
development, and assessment generation. Documenting them alongside platform
configurations and generated outputs is therefore important for ensuring
methodological transparency and reproducibility.

Multilingual functionality is examined separately through the representative
case study presented in Section~\ref{sec:results}. This supplementary analysis
illustrates HikmaProf's ability to generate instructional materials across
selected linguistic contexts but does not constitute a systematic multilingual
benchmark across all evaluated platforms.

Overall, the dataset provides an initial basis for assessing functional
compatibility, workflow integration, and selected characteristics of generated
instructional materials. Nevertheless, the limited number of documents
constrains the generalizability of the findings. Methodological research in
empirical software engineering emphasizes the importance of carefully
interpreting evidence derived from small experimental samples (Kitchenham and
Madeyski 2024)~\cite{kitchenham2024smallsample}. Consequently, conclusions
distinguish between results obtained from the primary 15-page benchmark and the
separate multilingual demonstration. Broader validation will require a larger, more diverse dataset
representing multiple academic disciplines, document lengths, and levels of
instructional complexity.

\subsection{Experimental Procedure}
The study employs a structured, feature-based comparative methodology to
evaluate HikmaProf against six established AI-assisted educational
content-generation platforms. The experimental design combines hands-on platform
testing, standardized document inputs, and systematic classification of
functional capabilities. The evaluation follows the ten criteria established in
Section~\ref{sec:metrics}, encompassing automatic document-to-slide generation,
slide-template and colour customization, multilingual slide generation,
automated video generation without and with a presenter, personalized voice
cloning, personal presenter-video integration, integrated assessment generation,
document-grounded conversational tutoring, and educational podcast generation. This approach is informed by established
software-quality evaluation principles emphasizing functional suitability,
performance efficiency, and clearly defined assessment criteria (ISO/IEC
2023)~\cite{iso_iec_25010_2023}.

The comparison includes Beautiful.ai, Gamma, Presentations.AI, Canva AI, Kimi
Slides, NotebookLM, and HikmaProf. A common academic research document serves as
the primary benchmark, with equivalent source materials and comparable
configuration parameters applied wherever technically feasible. Because the
platforms differ in their intended
purposes and supported workflows, the evaluation distinguishes between directly
executable functions, capabilities requiring additional configuration or
external processing, and functions that cannot be demonstrated under the tested
conditions. Such explicit documentation of experimental procedures and
contextual constraints is consistent with established guidance for empirical
software-engineering research (Runeson and Höst
2009)~\cite{runeson2009guidelines}.

Each platform is assessed against ten predefined functional dimensions using a
three-category classification scheme. Fully supported (\checkmark) indicates
that the specified task can be completed within the evaluated platform and
workflow without substantial external processing. Partially supported ($\sim$)
indicates that the capability is available only in a restricted form or requires
substantial manual intervention, external tools, or additional processing. Not
supported (--) indicates that the capability could not be verified within the
tested configuration. This terminology deliberately avoids equating unsuccessful
demonstration with definitive technological absence. Each classification is
supported by an operational definition.

The assessment is conducted through direct interaction with the available
platform interfaces. For each applicable criterion, evaluators attempt to
complete the corresponding task using the common academic source document and
record the observed outcome. This procedure seeks to minimize unsupported inferences
and improve the transparency and reproducibility of comparative findings.
Established experimental software-engineering methodology similarly emphasizes
the importance of standardized procedures, explicit measurement criteria, and
identifying potential threats to validity (Wohlin et al.
2012)~\cite{wohlin2012experimentation}.

For HikmaProf, the evaluation examines the integrated document-to-video
workflow, including PDF ingestion, AI-assisted slide planning, editable
PowerPoint generation, speech synthesis, presenter-video compositing, and
automated assessment creation. The experimental procedure additionally records
processing times for individual pipeline stages and overall job completion.
These measurements provide the basis for the performance analysis presented in
Section~\ref{sec:timing}, with interpretation limited to the hardware
configuration, input characteristics, and execution conditions under which they
were obtained.

Beyond functional coverage, the evaluation considers the accuracy, coherence,
editability, and instructional relevance of generated outputs. These dimensions
are treated separately from feature availability because the presence of an
automated function does not necessarily establish the quality of its results.
Where systematic expert ratings, independent evaluations, or learner-based
assessments are unavailable, the study reports descriptive observations rather
than quantitative claims of pedagogical superiority. This distinction is
consistent with software-quality models that recognize functional completeness
and functional correctness as related but separate assessment dimensions
(ISO/IEC 2023)~\cite{iso_iec_25010_2023}.

Overall, the procedure provides a structured basis for examining differences in
functional breadth, workflow integration, and selected operational
characteristics across the evaluated platforms. It enables the study to identify
the extent to which HikmaProf coordinates presentation development, personalized
multimedia production, and educational assessment within a unified environment.
Nevertheless, the validity of broader comparative conclusions depends on
consistent testing conditions, complete documentation of platform
configurations, and independent evaluation of output quality. Accordingly, the
findings are interpreted as a comparative functional assessment supplemented by
implementation-specific performance measurements, rather than a comprehensive
demonstration of educational effectiveness or cross-platform performance
superiority.

\subsection{Feature-Based Evaluation Criteria}
\label{sec:metrics}
The feature-based evaluation examines HikmaProf and six comparison platforms
using ten criteria derived from the functional requirements of an integrated
document-to-lecture production workflow. The assessment focuses on automated
instructional content generation, multimedia production, presenter
personalization, document-grounded learning, and educational assessment. These
criteria provide a consistent basis for classifying functional capabilities and
distinguishing integrated workflows from those requiring additional manual
intervention or external applications. This approach aligns with established
software-quality evaluation principles emphasizing functional suitability and
completeness (ISO/IEC 2023)~\cite{iso_iec_25010_2023}.

The first criterion, automatic document-to-slide generation, assesses whether a
platform can transform an uploaded academic document or research paper into an
organized slide presentation without requiring manual extraction or
restructuring of its content. The evaluation considers document ingestion,
automated content organization, and presentation generation within the
platform's standard workflow. The second criterion, slide-template and colour
customization, examines the availability of configurable templates, visual
themes, layouts, and colour schemes supporting instructional preferences and
institutional branding.

The third criterion, multilingual slide generation, evaluates whether a platform
can generate instructional presentations in languages other than English. To
satisfy the study's operational definition, the system must demonstrate support
for Arabic and at least one additional language using a non-Latin writing
system. This requirement distinguishes multilingual presentation authoring from
the translation of isolated text elements and provides a defined basis for
assessing cross-language functionality.

The fourth criterion, automated video generation without a presenter, assesses
whether a platform can convert generated slides into narrated video lectures
without requiring separate audio-recording or video-editing applications. The
fifth criterion, automated video generation with a presenter, extends this
assessment to the integration of a visible presenter representation within the
completed lecture. Both criteria emphasize workflow integration rather than the
sophistication of any particular video-generation technique. Their inclusion is
informed by research on multimedia learning, which examines the instructional
relationship between spoken explanations, visual materials, and presenter
representations (Mayer 2020)~\cite{mayer2020multimedia}.

The sixth criterion, personalized voice cloning, evaluates whether users can
provide a reference recording and generate narration approximating the speaker's
vocal characteristics. This capability is distinguished from conventional
synthetic voice selection, which assigns predefined voices without reproducing
an individual speaker's identity. The seventh criterion, personal
presenter-video integration, examines whether users can upload their own
presenter footage and incorporate it into generated instructional videos. This
criterion is evaluated separately from predefined presenter selection because it
enables greater customization of instructor identity and audiovisual
presentation.

The eighth criterion, integrated assessment generation, examines whether
platforms can automatically generate instructional questions from uploaded
documents or presentation content. Relevant formats include multiple-choice
questions, true/false statements, flashcards, and other structured knowledge
checks. The assessment emphasizes whether question generation is incorporated
into the platform's instructional workflow rather than requiring a separate
interaction with an external AI service.

The ninth criterion, document-grounded conversational tutoring, evaluates
whether users can ask questions about uploaded instructional materials and
receive context-aware explanations informed by those sources. Relevant
considerations include multi-turn interaction, continuity across follow-up
questions, and the ability to distinguish source-supported information from
supplementary model-generated knowledge.

The tenth criterion, educational podcast generation, assesses whether a platform
can transform source documents into downloadable, dialogue-driven audio
discussions featuring multiple synthetic speakers. The evaluation considers
automated script generation, differentiated speaker voices, audio assembly, and
transcript availability. This criterion distinguishes complete
podcast-production functionality from basic text-to-speech conversion or
single-speaker narration.

Collectively, the ten criteria establish a framework for examining functional
completeness and workflow integration across heterogeneous educational
content-generation systems. However, functional availability should not be
equated with instructional quality, operational efficiency, or educational
effectiveness. Those dimensions require separate evaluation through
output-quality assessments, performance measurements, and user-centred testing.
Established human--AI interaction research similarly emphasizes that the
availability of automated capabilities must be considered alongside
opportunities for intervention (Amershi et al.
2019)~\cite{10.1145/3290605.3300233}. Accordingly, the feature matrix measures
demonstrated functional support within the tested configurations rather than
providing a comprehensive ranking of educational effectiveness.

\subsection{Feature-Scoring Framework}
The comparative evaluation employs a three-level ordinal classification
framework to assess the availability and degree of integration of individual
platform capabilities. Each feature is classified as fully supported
(\checkmark), partially supported ($\sim$), or not supported (--). This approach
provides a consistent basis for comparing heterogeneous AI-assisted educational
platforms while distinguishing independently available functions from
capabilities incorporated into a unified instructional production workflow. The
classification is informed by established software-quality principles
emphasizing functional suitability and completeness. As an ordinal measure, it
represents ordered categories of functional support rather than equal numerical
intervals between performance levels (Stevens 1946)~\cite{stevens1946scales}.

A feature is classified as fully supported (\checkmark) when the specified
functionality can be accessed and completed through the platform's standard
interface without requiring users to leave the application or independently
configure external services. This designation emphasizes demonstrated functional
availability and workflow integration rather than the accuracy, sophistication,
or pedagogical effectiveness of the generated output.

A feature is classified as partially supported ($\sim$) when the functionality
is available in a restricted form, requires substantial manual intervention, or
depends on an officially supported third-party integration. Examples include
narration requiring manual recording or presenter-video production dependent on
an external service formally integrated with the platform. Each partial
classification is accompanied by an explanation identifying the relevant
functional restriction, manual requirement, or external dependency.

A feature is classified as not supported (--) when the specified functionality
cannot be completed through the tested platform configuration or its officially
supported integrations. This designation is restricted to the evaluated software
version, subscription tier, and testing conditions and does not necessarily
indicate that the capability is absent from every configuration or subsequent
release.

Feature classifications are determined through hands-on examination of
accessible platform interfaces and cross-referenced with official product
documentation available during the evaluation period. Partial support is
recognized only when the relevant integration or workaround is formally
supported by the platform, rather than achievable through an independently
constructed technical solution. These procedures are consistent with established recommendations
for empirical software-engineering research emphasizing standardized
measurements, documented experimental conditions, and threats to validity
(Wohlin et al. 2012)~\cite{wohlin2012experimentation}.

The resulting feature matrix provides a descriptive comparison of functional
coverage and workflow integration. Because the classifications are ordinal and
individual features differ in complexity, instructional significance, and
implementation requirements, aggregate feature counts are interpreted
cautiously. They indicate the breadth of demonstrated functionality within the
specified evaluation framework rather than constituting direct measures of
educational effectiveness, output quality, or overall platform superiority. Such
conclusions require additional assessment of content accuracy, user experience,
processing performance, and learning outcomes.

\subsection{Performance Metrics}
\label{sec:timing}

HikmaProf's computational performance is evaluated by measuring execution times
across the principal stages of its presentation-generation, video-production,
and podcast-generation workflows. The primary video benchmark employs a 15-slide
presentation derived from a peer-reviewed academic research paper containing
26,454 characters organized into 32 sections. This standardized workload
provides a basis for examining the processing requirements of individual
pipeline components and comparing alternative multimedia-generation
configurations. The evaluation follows established principles of computer-system
performance analysis, emphasizing workload characterization, execution-time
measurement, and documentation of experimental conditions (Jain
1991)~\cite{jain1991art}.

Testing was conducted on a 64-bit Windows system equipped with an NVIDIA GeForce
RTX 4050 Laptop GPU with 6 GB of video memory, a 13th-generation Intel Core
i7-13620H processor operating at 2.40 GHz, and 16 GB of system RAM. The XTTS~v2
voice-cloning service operated on the same machine using CUDA acceleration. This
configuration establishes the hardware environment against which the reported
processing times should be interpreted, recognizing that GPU capacity, CPU
performance, memory availability, and concurrent system activity can influence
execution time.

Performance measurements cover document extraction, AI-assisted content
generation, editable PowerPoint rendering, speech synthesis, audiovisual
compositing, and final output assembly. Three video-production configurations
are examined: narration-only generation without a presenter, generation with a
predefined presenter video and Edge TTS narration, and personalized lecture
production incorporating XTTS~v2 voice cloning. This comparison is intended to
identify differences in processing requirements associated with increasing
levels of audiovisual personalization. Established benchmarking research
emphasizes the importance of clearly defined workloads, repeated measurements,
and appropriate statistical treatment of execution-time variability (Georges,
Buytaert, and Eeckhout 2007)~\cite{georges2007statistically}.

\begin{figure*}[t]
\centering
\includegraphics[width=0.85\textwidth]{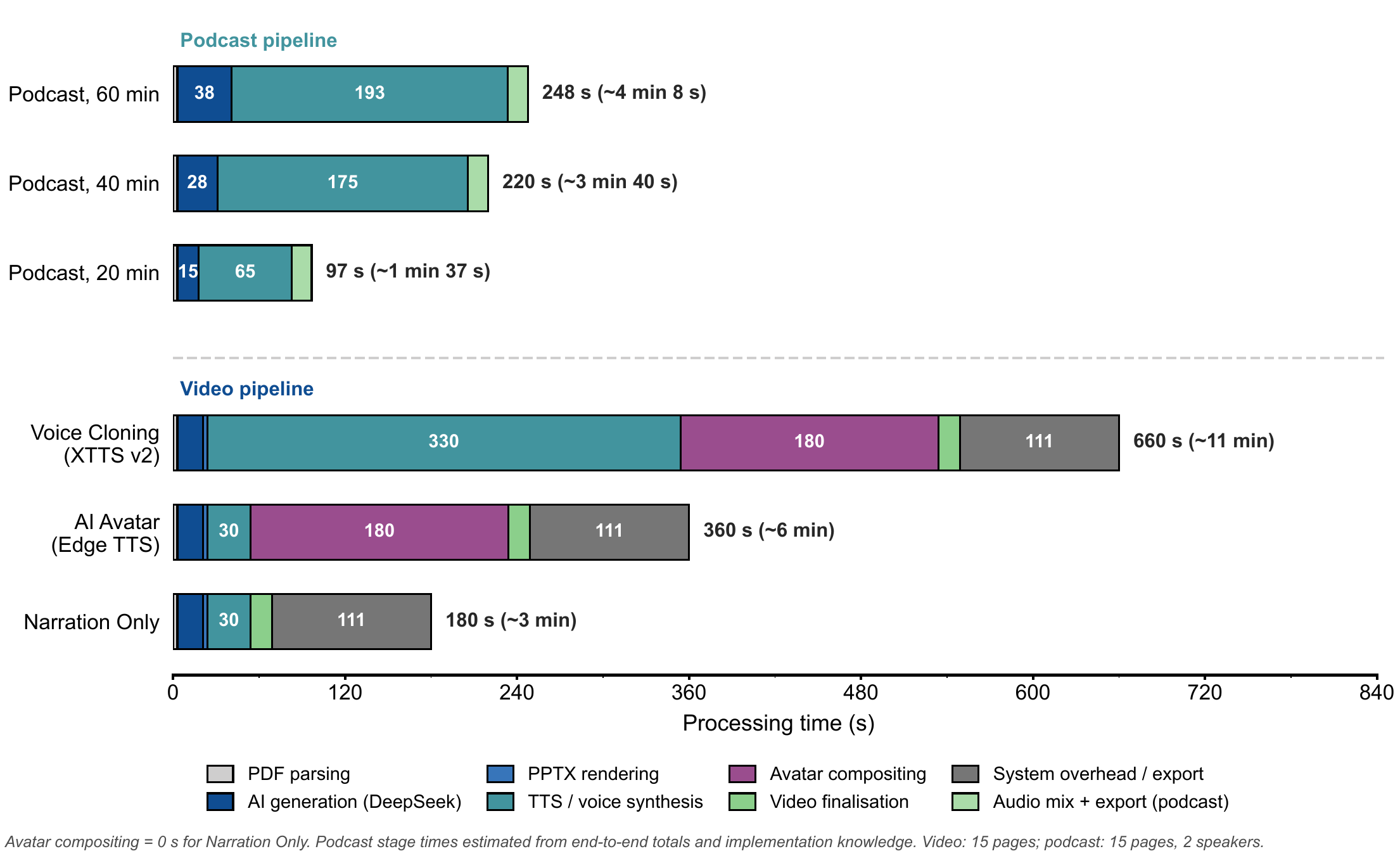}
\caption{Processing-time breakdown for three video-generation configurations and three
podcast-duration targets using a 15-page source document. Podcast tests use two
speakers. Avatar-compositing and system-overhead durations are derived from the
end-to-end totals in Table~\ref{tab:modes}, and podcast stage durations are
estimated from recorded end-to-end totals; avatar compositing is not applicable
to narration-only video generation.}
\label{fig:processing_time}
\end{figure*}

The observed processing times are summarized in Tables~\ref{tab:timing}
and~\ref{tab:modes}, while Figure~\ref{fig:processing_time} illustrates the
relative processing requirements of the evaluated video and podcast
configurations. These findings provide an implementation-specific assessment of
computational performance under the reported experimental conditions rather than
a generalized benchmark of production efficiency across different hardware
environments or competing platforms.

\begin{table}[h]
\caption{Observed Processing Time per Pipeline Stage (15-Slide Presentation)}
\label{tab:timing}
\centering
\begin{tabular}{lc}
\hline
\textbf{Pipeline Stage} & \textbf{Time} \\
\hline
PDF Parsing \& Content Extraction          & $\sim$3\,s   \\
AI Slide Content Generation (DeepSeek)    & $\sim$18\,s  \\
PPTX Rendering                             & $\sim$3\,s   \\
TTS Audio Synthesis (Edge TTS, 15 slides) & $\sim$30\,s  \\
Video Compositing (Avatar Overlay)$^{\ddagger}$ & $\sim$180\,s \\
Video Finalisation (Concatenation)        & $\sim$15\,s  \\
\hline
\textbf{Total Core Pipeline}              & \textbf{$\sim$249\,s} \\
\hline
AI Image Generation (ERNIE)$^{\dagger}$  & $\sim$51\,s/slide \\
\hline
\end{tabular}
\\[4pt]
\raggedright\footnotesize
$^{\dagger}$Optional stage, activated only when AI slide visuals are
enabled. Measured at $\sim$51\,s per image slide (153\,s for 3 slides;
410\,s for 8 slides); scales approximately linearly with the number of
image-designated slides.\\
$^{\ddagger}$Derived from the difference between the narration-only and
built-in avatar totals in Table~\ref{tab:modes}, rather than measured in
isolation.
\end{table}

\begin{table}[h]
\caption{End-to-End Video Generation Time by Mode (15-Slide Presentation)}
\label{tab:modes}
\centering
\begin{tabular}{lc}
\hline
\textbf{Video Generation Mode} & \textbf{Total Time} \\
\hline
Narration only (no avatar)                        & $\sim$3\,min  \\
Built-in AI avatar character (Edge TTS)           & $\sim$6\,min  \\
Personal avatar with voice cloning (XTTS v2)      & $\sim$11\,min \\
\hline
\end{tabular}
\end{table}

The performance measurements indicate that document extraction and PowerPoint
rendering impose comparatively modest processing demands, requiring
approximately three seconds each. DeepSeek-based instructional content
generation takes approximately 18 seconds, while Edge TTS narration synthesis
for a 15-slide presentation requires approximately 30 seconds. Avatar
compositing and final video assembly introduce additional processing overhead,
depending on the selected production configuration. Optional AI-assisted image
generation constitutes a separate stage, requiring approximately 51 seconds per
selected slide. These measurements identify the relative processing demands of
individual components under the specified benchmark conditions, consistent with
established approaches to workload characterization and computer-system
performance analysis (Jain 1991)~\cite{jain1991art}.

End-to-end execution time varies substantially across video-production modes.
Narration-only generation completes in approximately three minutes, increasing
to six minutes when prerecorded presenter footage is incorporated and
approximately eleven minutes when XTTS~v2 voice cloning is enabled. The
additional processing time reflects the computational requirements of
presenter-video compositing and personalized neural speech synthesis. XTTS~v2
employs neural voice generation conditioned on reference audio, introducing
processing requirements beyond conventional narration pathways (Coqui AI
n.d.)~\cite{coqui_xtts_nd}. Nevertheless, the measured differences represent
combined workflow overhead rather than isolated estimates of avatar compositing
or voice-cloning costs. Consequently, these findings demonstrate
configuration-dependent processing performance on the specified hardware,
without establishing equivalent results across other computing environments or
workloads.

Figure~\ref{fig:processing_time} illustrates the distribution of processing time
across HikmaProf's three video-generation configurations. Narration-only
production is characterized primarily by speech synthesis and final output
assembly, whereas the predefined-avatar configuration introduces additional
audiovisual compositing overhead. In the personalized voice-cloning
configuration, neural speech synthesis represents the largest
component, accounting for approximately 330 seconds, or 50\% of the 660-second
total. These findings indicate that narration technology and presenter-video
integration are significant contributors to overall processing latency. However,
the relative contribution of each component remains dependent on workload
characteristics and the selected generation configuration, consistent with
established principles of computer-system performance analysis (Jain
1991)~\cite{jain1991art}.

The podcast-generation benchmark examines three target episode durations---20,
40, and 60 minutes---using a 15-page source document and two synthesized
speakers. The corresponding recorded processing times are approximately 96.7,
219.8, and 247.5 seconds, respectively, as reported in
Table~\ref{tab:podcast_timing}. Podcast production employs a separate DeepSeek
API request for each nominal 20-minute dialogue segment, with the final five
speaker turns of the preceding segment supplied as contextual input to maintain
conversational continuity. Generated dialogue is synthesized using Microsoft
Edge TTS and assembled into a continuous MP3 recording. FFmpeg's EBU R128
loudness-normalization filter is subsequently applied with an integrated
loudness target of $-$16 LUFS and a true-peak ceiling of $-$1.5 dBTP, providing
a standardized approach to controlling perceived audio levels (FFmpeg Developers
n.d.)~\cite{ffmpeg_loudnorm_nd}.

\begin{table}[h]
\caption{Podcast Generation Time by Target Duration\\
         \small(2 Speakers, 15 Document Pages)}
\label{tab:podcast_timing}
\centering
\renewcommand{\arraystretch}{1.4}
\setlength{\tabcolsep}{10pt}
\begin{tabular}{lcc}
\hline
\textbf{Target}   & \textbf{Processing} & \textbf{Process-to-Output} \\
\textbf{Duration} & \textbf{Time}       & \textbf{Ratio}             \\
\hline
20\,min & 1\,min 36.7\,s & $\approx$1\,:\,12.5 \\
40\,min & 3\,min 39.8\,s & $\approx$1\,:\,10.9 \\
60\,min & 4\,min 7.5\,s  & $\approx$1\,:\,14.6 \\
\hline
\end{tabular}
\\[4pt]
\raggedright\footnotesize
One DeepSeek API call is issued per 20-minute block (1, 2, and 3 calls
for the 20-, 40-, and 60-minute targets, respectively); the final five dialogue turns are passed as context between segments.
TTS synthesis uses Microsoft Edge TTS with per-speaker voice
assignment; EBU\,R128 loudness normalisation ($I=-16$\,LUFS,
$\mathrm{TP}=-1.5$\,dBTP) is applied to the final mix.
\end{table}

Collectively, these measurements provide an initial characterization of
HikmaProf's computational requirements across different multimedia-generation
configurations. Nevertheless, the reported processing times represent
observations under the specified experimental conditions rather than generalized
performance guarantees. Execution time may vary with document complexity,
narration length, slide count, GPU utilization, network latency, external API
responsiveness, and rendering requirements. Established benchmarking research
emphasizes the importance of repeated measurements and statistical analysis when
interpreting execution-time variability (Georges, Buytaert, and Eeckhout
2007)~\cite{georges2007statistically}. Accordingly, broader conclusions
concerning scalability, computational efficiency, and reproducibility require additional evaluation under varied hardware and workloads.


\section{Results}
\label{sec:results}

\subsection{Feature-Based Comparative Results}
HikmaProf was evaluated against six established AI-assisted presentation and
educational content-generation platforms: Beautiful.ai, Gamma, Presentations.AI,
Canva AI, Kimi Slides, and NotebookLM. The comparison examined ten functional
dimensions encompassing automated presentation development, multimedia
production, personalization, assessment generation, and document-grounded
learning support. Each capability was classified as fully supported
(\checkmark), partially supported ($\sim$), or not supported (--) according to
its availability and degree of integration within the tested configuration. This
approach aligns with established software-quality evaluation principles that
distinguish functional coverage from other dimensions of system performance and
quality (ISO/IEC 2023)~\cite{iso_iec_25010_2023}.

\begin{figure*}[t]
\centering
\includegraphics[width=0.85\textwidth]{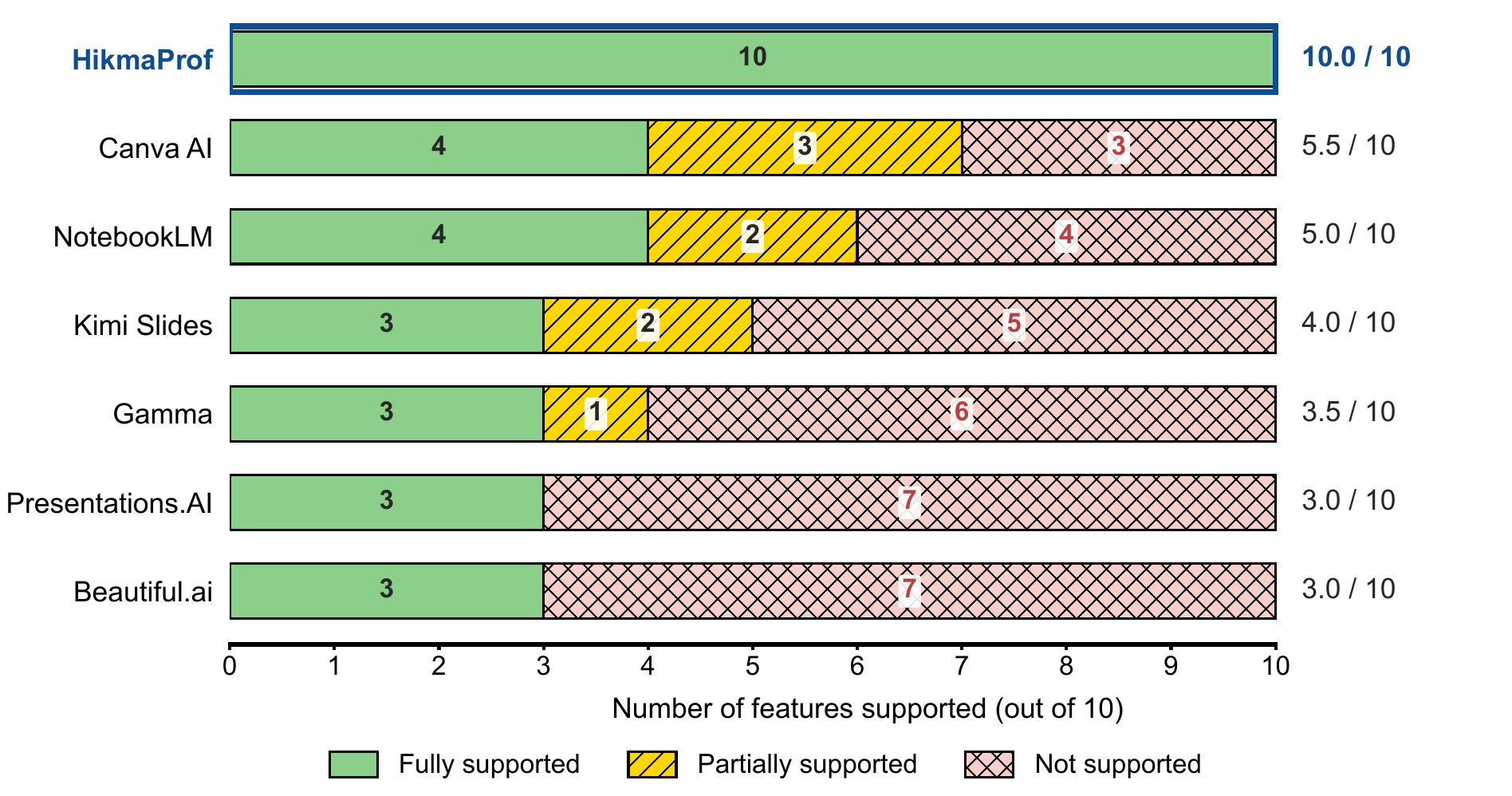}
\caption{Platform capability scores derived from Table~\ref{tab:comparison}.
HikmaProf achieves full coverage across all ten feature dimensions,
while competing platforms support at most four features natively.}
\label{fig:capability_score}
\end{figure*}

The comparative results, presented in Table~\ref{tab:comparison} and
Figure~\ref{fig:capability_score}, indicate that HikmaProf achieved full support
across all ten evaluated dimensions under the study's classification criteria.
The competing platforms demonstrated varying degrees of functional coverage
corresponding to their primary technological orientations. Within the evaluated
configurations, no competing platform received an equivalent classification
across the complete combination of automated slide development, narrated video
production, personalized voice cloning, presenter-video integration, assessment
generation, conversational tutoring, and configurable educational podcasts.
These findings suggest that HikmaProf's principal contribution lies in
coordinating established AI capabilities within a unified instructional
production environment rather than introducing functions unavailable elsewhere.

\begin{table*}[h]
\caption{Feature Comparison of AI-Powered Presentation and Lecture Generation Tools}
\label{tab:comparison}
\centering
\resizebox{\textwidth}{!}{%
\begin{tabular}{lccccccc}
\hline
\textbf{Feature} & \textbf{Beautiful.ai} & \textbf{Gamma} &
\textbf{Presentations.AI} & \textbf{Canva AI} & \textbf{Kimi Slides} &
\textbf{NotebookLM} & \textbf{HikmaProf} \\
\hline
Automated slide generation from document
  & \checkmark & \checkmark & \checkmark & \checkmark & \checkmark & \checkmark & \checkmark \\
Slide template and color customization
  & \checkmark & \checkmark & \checkmark & \checkmark & \checkmark & \textbf{--} & \checkmark \\
Multilingual slide generation
  & \checkmark & \checkmark & \checkmark & \checkmark & \checkmark & \checkmark & \checkmark \\
One-click slide-to-video (without avatar)
  & \textbf{--} & \textbf{--} & \textbf{--} & $\sim^{\dagger}$ & \textbf{--} & $\sim^{\dagger\dagger}$ & \checkmark \\
One-click slide-to-video (with presenter avatar)
  & \textbf{--} & \textbf{--} & \textbf{--} & $\sim^{\ddagger}$ & \textbf{--} & \textbf{--} & \checkmark \\
Voice cloning for video narration
  & \textbf{--} & \textbf{--} & \textbf{--} & \textbf{--}$^{\S}$ & \textbf{--} & \textbf{--} & \checkmark \\
Personal avatar presenter in video
  & \textbf{--} & \textbf{--} & \textbf{--} & $\sim^{\P}$ & \textbf{--} & \textbf{--} & \checkmark \\
Built-in assessment and quiz generation
  & \textbf{--} & $\sim^{*}$ & \textbf{--} & \checkmark & $\sim^{*}$ & \checkmark & \checkmark \\
Document Q\&A / AI tutor chat
  & \textbf{--} & \textbf{--} & \textbf{--} & \textbf{--} & $\sim^{**}$ & \checkmark & \checkmark \\
Multi-speaker podcast from document ($\leq$4 speakers)
  & \textbf{--} & \textbf{--} & \textbf{--} & \textbf{--} & \textbf{--} & $\sim^{\|}$ & \checkmark \\
\hline
\multicolumn{8}{l}{\footnotesize $^{\dagger}$Requires manual audio recording; no automated narration is provided.} \\
\multicolumn{8}{l}{\footnotesize $^{\ddagger}$Avatar video is not natively supported; requires third-party integration via HeyGen.} \\
\multicolumn{8}{l}{\footnotesize $^{\S}$Voice cloning is available only as a separate, non-native third-party service.} \\
\multicolumn{8}{l}{\footnotesize $^{\P}$Personal avatar presenter requires HeyGen; not natively available within the platform.} \\
\multicolumn{8}{l}{\footnotesize $^{**}$Document chat/Q\&A is available through the broader Kimi AI assistant, not natively} \\
\multicolumn{8}{l}{\footnotesize \phantom{$^{**}$}integrated into the Kimi Slides presentation-generation feature itself.} \\
\multicolumn{8}{l}{\footnotesize $^{\|}$Generates a two-host audio overview from uploaded documents; speaker count, names, and genders} \\
\multicolumn{8}{l}{\footnotesize \phantom{$^{\|}$}are not user-configurable.} \\
\multicolumn{8}{l}{\footnotesize $^{\dagger\dagger}$Generates a narrated Video Overview with AI-generated visuals from uploaded sources; existing slides} \\
\multicolumn{8}{l}{\footnotesize \phantom{$^{\dagger\dagger}$}are not narrated slide by slide.} \\
\multicolumn{8}{l}{\footnotesize $^{*}$Available via general prompt only; no dedicated assessment feature.} \\
\multicolumn{8}{l}{\footnotesize \checkmark~=~fully supported;\quad \textbf{--}~=~not supported;\quad $\sim$~=~partially supported.} \\
\hline
\end{tabular}%
}
\end{table*}

Differences were particularly evident in the integration of presentation and
multimedia-generation workflows. Beautiful.ai, Gamma, Presentations.AI, Canva
AI, and Kimi Slides provide varying combinations of automated slide creation,
visual customization, and editable presentation outputs. Kimi Slides, for
example, supports document-based presentation generation, direct editing, and
PowerPoint export (Moonshot AI 2026)~\cite{moonshot2026kimislides}. However, the
extent to which presentation development is connected to narrated video
production, personalized voice cloning, and presenter-video compositing differs
across systems. HikmaProf integrates these operations within a coordinated
workflow, allowing source documents to be transformed into editable
presentations and personalized multimedia lectures without requiring users to
independently assemble the principal production components.

Differences also emerge in the organization of educational assessment and
document-grounded learning services. While general-purpose presentation
platforms may facilitate question generation through AI-assisted content
creation, dedicated assessment interfaces must be distinguished from manually
prompted question generation. NotebookLM provides a particularly relevant
comparison because it offers document-grounded conversational assistance,
source-based quizzes and flashcards, and other learning-oriented outputs (Google
2025)~\cite{google2025notebooklm}. HikmaProf's contribution in this area is
therefore not the introduction of previously unavailable tutoring or assessment
functionality, but its integration with editable presentation authoring,
narration, presenter-video production, and additional document-intelligence
services.

Podcast generation represents a further dimension of functional differentiation.
HikmaProf provides a dedicated module supporting two to four configurable
speakers, user-defined speaker identities and gender preferences, eleven
languages, and three conversational styles: casual, academic, and
debate-oriented. It also offers nominal episode durations of 20, 40, and 60
minutes. NotebookLM similarly supports source-grounded conversational Audio
Overviews, including debate-oriented and other configurable discussion formats
(Google 2025)~\cite{google2025notebooklm}. The relevant comparative distinction
therefore concerns the degree of user control over speaker configuration,
dialogue structure, duration settings, and audio production rather than the
basic availability of AI-generated audio discussions.

The comparison additionally highlights the importance of distinguishing
conventional presentation-video integration from generative avatar animation.
HikmaProf incorporates predefined or user-uploaded presenter recordings through
audiovisual compositing rather than real-time facial animation or automated lip
synchronization. This capability provides control over the visual identity and
positioning of prerecorded presenters but should not be interpreted as
equivalent to generative talking-avatar technology. Accordingly, comparative
classifications must reflect the operational definitions of the evaluated
features rather than treating technically distinct implementations as
interchangeable.

Collectively, the findings characterize HikmaProf as a functionally
comprehensive educational content-generation platform within the evaluated
sample. Its reported coverage across all ten criteria illustrates the potential
value of integrating presentation authoring, personalized multimedia production,
podcasts, assessments, and conversational learning support within a common
workflow. Nevertheless, these findings remain specific to the evaluated
configurations and assessment period. Feature availability does not
independently establish superior instructional accuracy, pedagogical
effectiveness, usability, or computational efficiency. Moreover, commercial
platforms evolve through software updates, subscription changes, and newly
introduced functionality. The results should therefore be interpreted as a
time-specific comparison of functional integration, with broader claims of
educational effectiveness and technological superiority requiring additional
empirical investigation.

\subsection{Representative Case Study}


\subsubsection{Landing Page}
\begin{figure}[h!]
  \centering
  \includegraphics[width=\columnwidth]{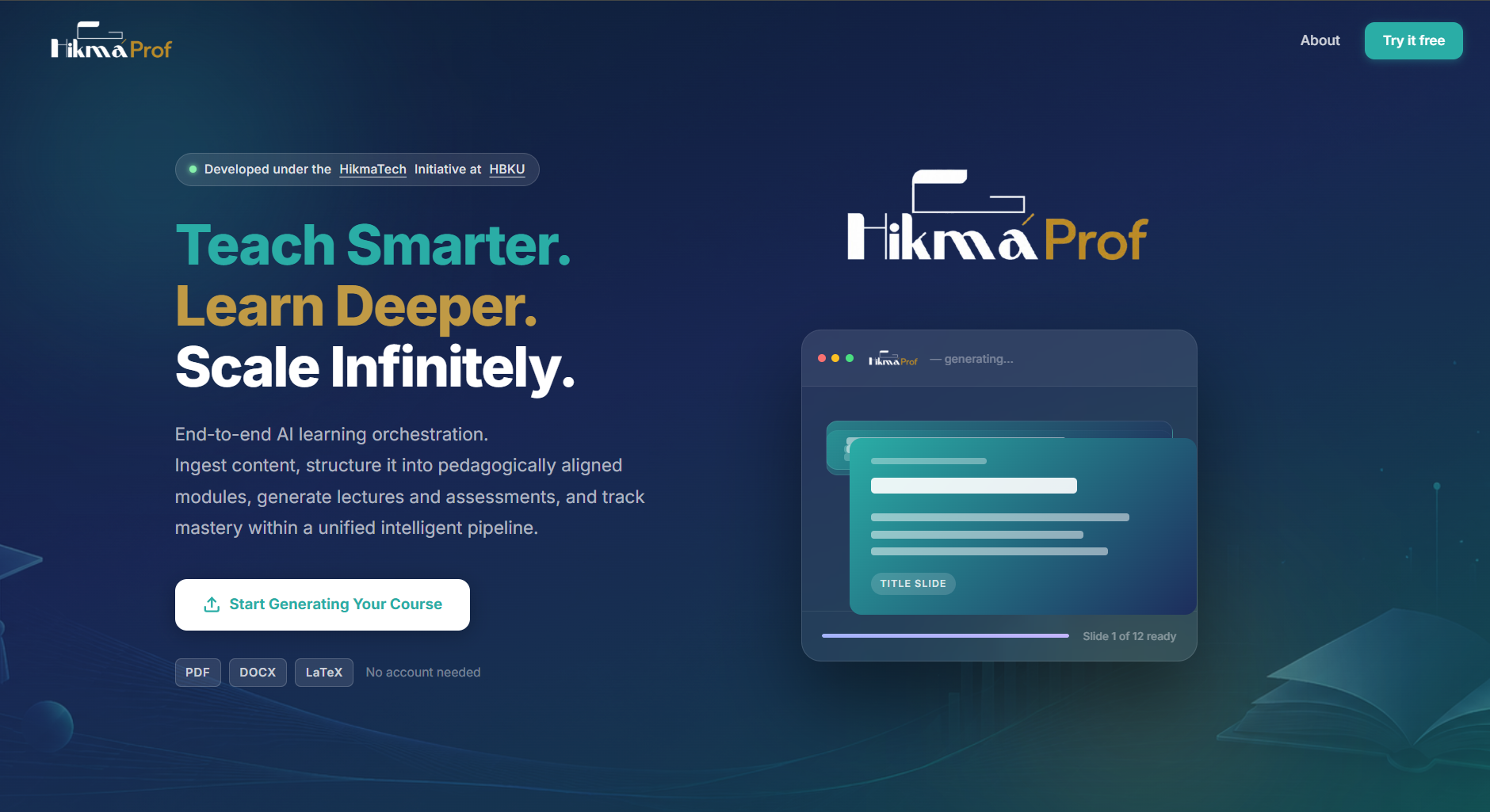}
  \caption{HikmaProf landing page. The hero section highlights the three-phase
           value proposition (teach, learn, scale) alongside a live slide-generation
           mockup. Navigation links to the About page and the application interface.}
  \label{fig:landing}
\end{figure}

The HikmaProf landing page (Fig.~\ref{fig:landing}) provides the primary entry point to the
platform, introducing its central objective of transforming academic documents
into structured, AI-generated instructional materials through an integrated
content-production environment. Designed to minimize barriers to entry, the
interface allows users to initiate content generation without mandatory account
creation or registration. It supports multiple source-document formats,
including PDF, DOCX, and LaTeX, accommodating diverse academic and instructional
materials. A prominent call-to-action directs users to the AI Course Studio,
where they can configure presentation settings, select multimedia-generation
options, and initiate the automated workflow. This streamlined design reflects
established usability principles emphasizing clear navigation, visible actions,
and the reduction of unnecessary interaction complexity (Nielsen
1994)~\cite{nielsen1994ten}. By simplifying initial access and organizing
available functions around a recognizable workflow, the interface seeks to
accommodate educators and researchers with varying levels of technical
expertise, consistent with human--AI interaction guidelines emphasizing
usability and user control (Amershi et al. 2019)~\cite{10.1145/3290605.3300233}.

\subsubsection{Mode Selector}
\begin{figure}[h!]
  \centering
  \includegraphics[width=\columnwidth]{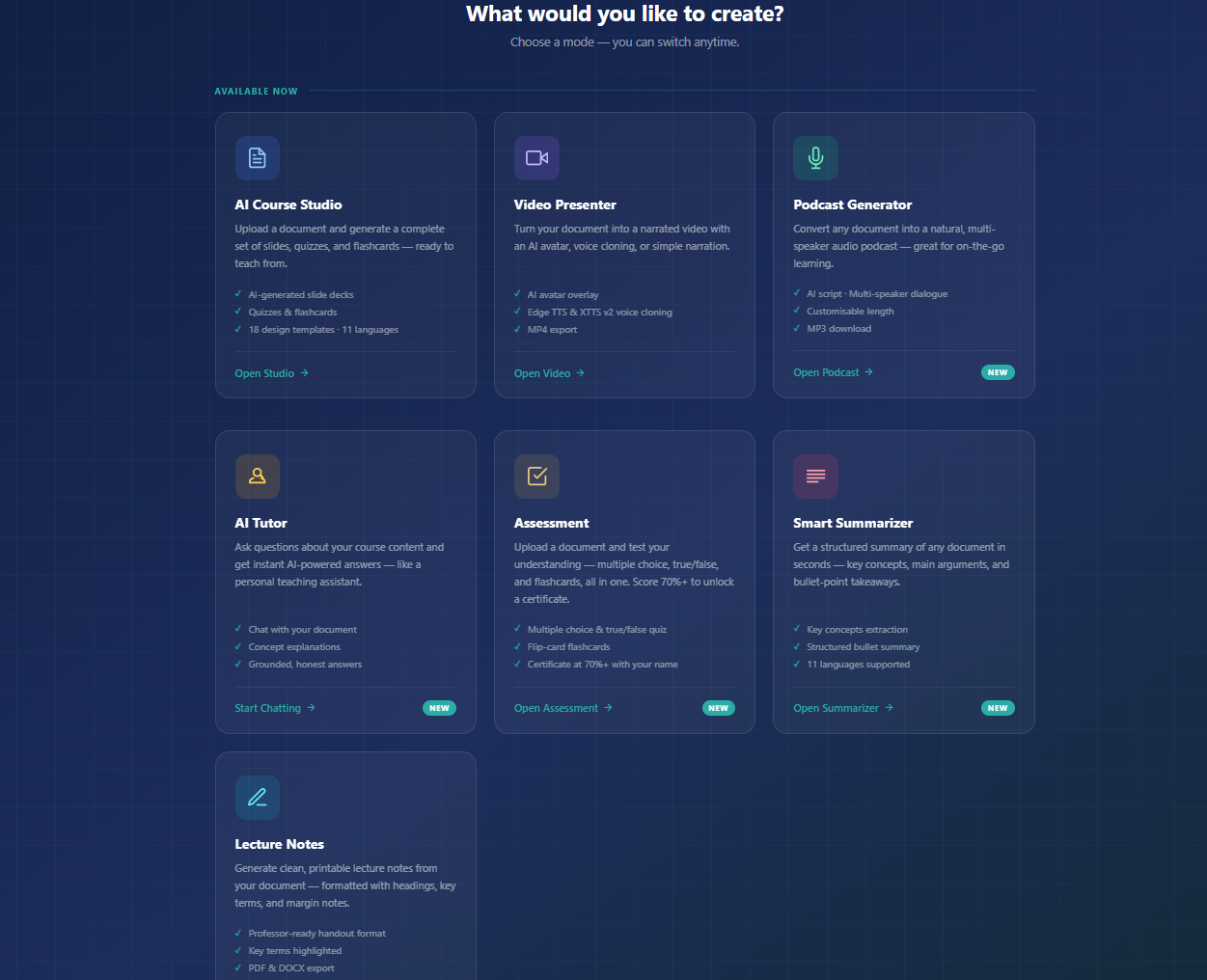}
  \caption{Mode Selector page. Users choose a single workspace before
           entering the application; each card routes to an interface
           scoped exclusively to that capability.}
  \label{fig:mode_selector}
\end{figure}

Following the landing page, users access the Mode Selector (Fig.~\ref{fig:mode_selector}), a
card-based navigation interface that organizes HikmaProf's principal
capabilities into seven dedicated workspaces: AI Course Studio, Video Presenter,
Podcast Generator, Assessment, Smart Summarizer, Lecture Notes, and AI Tutor.
Each card directs users to a task-specific environment containing the controls
and functions relevant to the selected activity. Upon activation, unrelated
navigation elements are hidden, reducing interface complexity and allowing users
to concentrate on their immediate instructional objectives. This design reflects
the principle of progressive disclosure, whereby advanced or unrelated
functionality is deferred to reduce cognitive demands and simplify interaction
(Nielsen 2006)~\cite{nielsen2006progressive}. By separating distinct educational
tasks at the interface level while preserving their integration within a common
platform, the Mode Selector seeks to improve usability, navigation clarity, and
accessibility for users with varying levels of technical expertise. This
approach is also consistent with established human--AI interaction guidelines
emphasizing user control, predictable system behaviour, and effective
communication of available actions (Amershi et al.
2019)~\cite{10.1145/3290605.3300233}.

\subsubsection{About Page}
\begin{figure}[t!]
  \centering
  \includegraphics[width=\columnwidth]{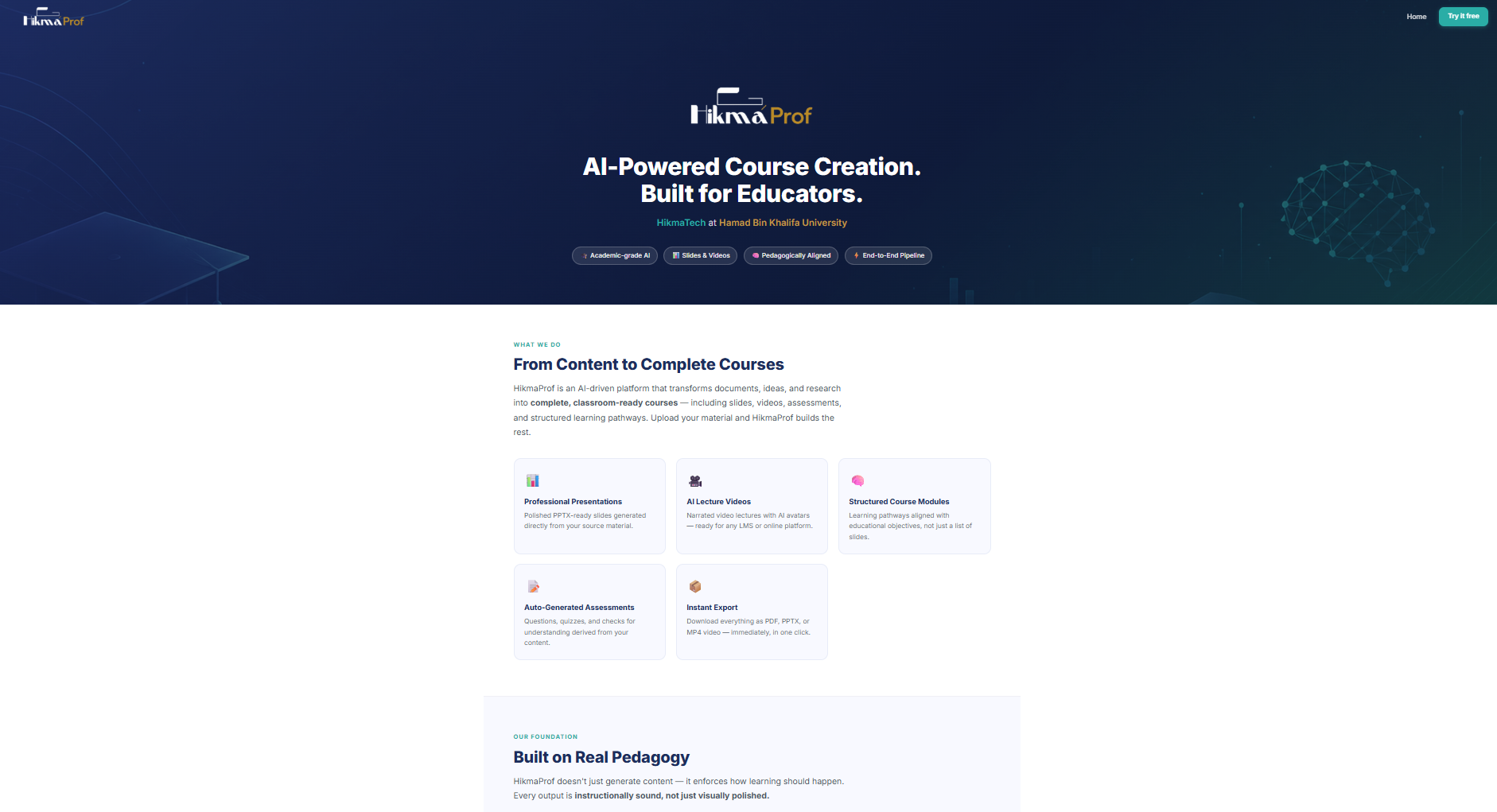}
  \caption{About page summarising HikmaProf's capability set across five
           feature cards, with institutional attribution to HikmaTech at HBKU.}
  \label{fig:about}
\end{figure}

The About page (Fig.~\ref{fig:about}) provides an overview of HikmaProf's educational
capabilities and institutional context, situating the platform within the
broader HikmaTech initiative at Hamad Bin Khalifa University. It presents five
principal functions: automated generation of professionally formatted
presentations, AI-assisted video lectures incorporating presenter footage and
synthesized narration, development of structured instructional modules aligned
with learning objectives, automated assessment generation, and export of
educational materials in PDF, PPTX, and MP4 formats. By organizing these
capabilities within a unified informational interface, the page communicates
HikmaProf's intended role in streamlining instructional content production. This
approach reflects established human--AI interaction principles emphasizing clear
communication of system capabilities and user expectations (Amershi et al.
2019)~\cite{10.1145/3290605.3300233}. The page also provides educators and
researchers with an introductory resource for understanding the platform's
intended applications and institutional context before initiating content
generation.

\subsubsection{AI Course Studio}
\begin{figure}[h!]
  \centering
  \includegraphics[width=\columnwidth]{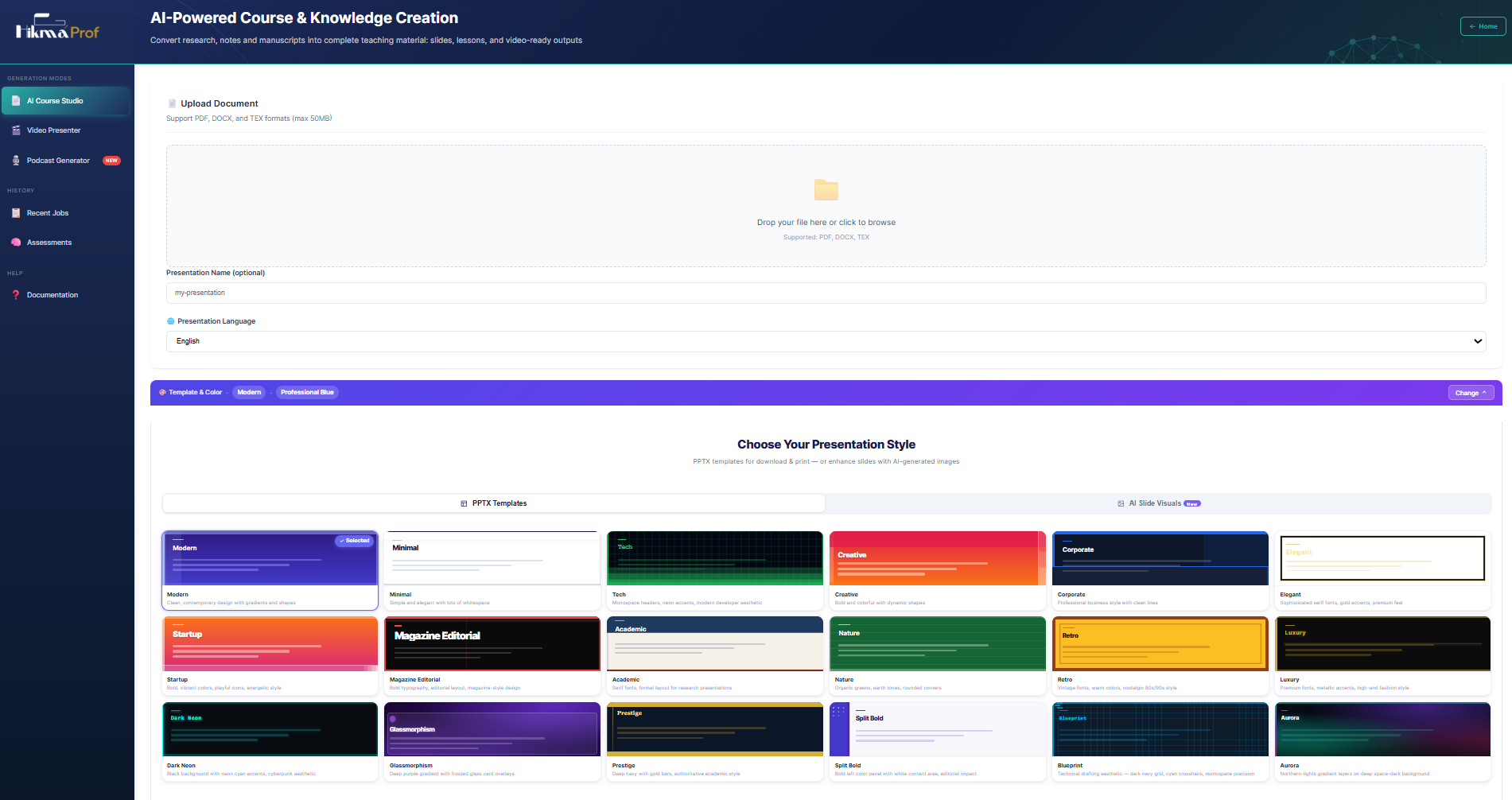}
  \caption{AI Course Studio: document upload panel and 18-template gallery.
           The user selects a visual style before generation; templates span
           academic, corporate, and creative aesthetics.}
  \label{fig:studio_upload}
\end{figure}

\begin{figure}[h!]
  \centering
  \includegraphics[width=\columnwidth]{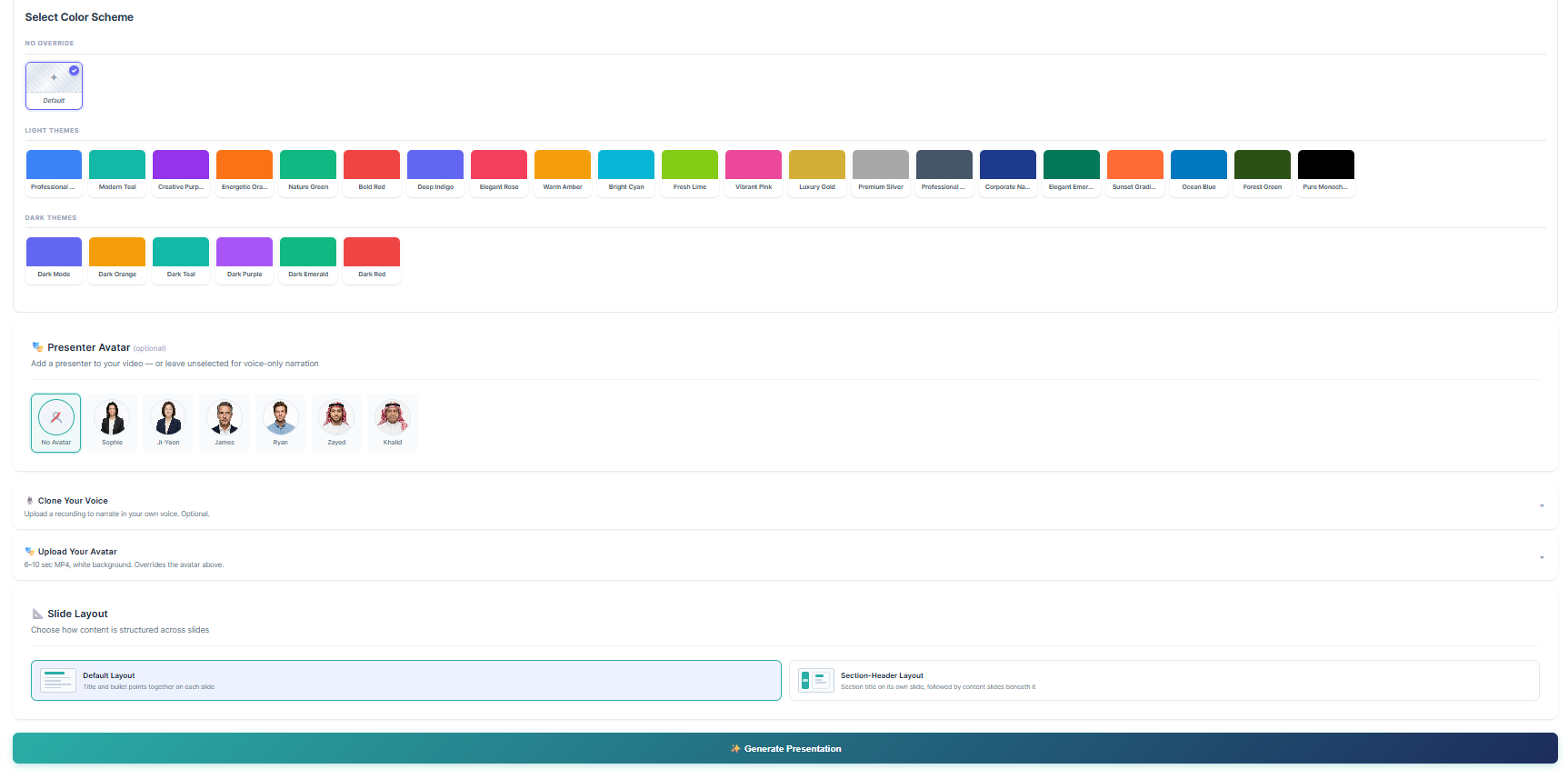}
  \caption{AI Course Studio configuration panel: colour-scheme picker,
           avatar selection with voice-cloning and personal avatar upload,
           and slide-layout toggle. The \textit{Generate Presentation}
           button at the bottom launches the pipeline.}
  \label{fig:studio_config}
\end{figure}

The AI Course Studio (Figs.~\ref{fig:studio_upload} and~\ref{fig:studio_config}) constitutes HikmaProf's principal workspace for
automated instructional presentation development. Users begin by uploading
source documents in PDF, DOCX, or LaTeX (TEX) format, subject to a maximum file
size of 50 MB. The interface also allows users to specify a presentation title
and target language, supporting the adaptation of instructional materials to
different academic disciplines and linguistic contexts.

Following document submission, users can select from 18 customizable PowerPoint
templates representing visual styles such as Modern, Academic, Glassmorphism,
and Blueprint. These templates provide predefined design configurations while
allowing users to select presentation aesthetics appropriate to their
instructional objectives or institutional preferences. Presenting available
designs through a visible template gallery reflects established usability
principles favouring recognition over recall and enabling users to make informed
selections without memorizing available options (Nielsen
1994)~\cite{nielsen1994ten}.

The workspace additionally incorporates an optional AI Slide Visuals function
that generates contextual illustrations based on slide-specific instructional
content. This capability is intended to complement textual explanations and
improve the relationship between visual and verbal representations. Its design
is informed by multimedia learning theory, which emphasizes the importance of
coordinating instructional words and images to support meaningful learning
(Mayer 2020)~\cite{mayer2020multimedia}. Nevertheless, the relevance and
pedagogical accuracy of generated illustrations require independent evaluation.

By integrating document ingestion, multilingual configuration, template
selection, and optional visual generation within a common interface, the AI
Course Studio provides educators with control over key presentation parameters
while automating content organization, slide construction, and visual
formatting. Its design illustrates HikmaProf's emphasis on combining automated
instructional production with user-directed customization, consistent with
human--AI interaction guidelines emphasizing controllability and opportunities
for user intervention (Amershi et al. 2019)~\cite{10.1145/3290605.3300233}.

Below the template gallery, the AI Course Studio provides three additional
customization options (Fig.~\ref{fig:studio_config}). First, users can select from 26 colour schemes,
including 20 light and six dark themes, to personalize their presentations.
Second, the platform offers six predefined presenter avatars---Sophie, Ji-Yeon,
James, Ryan, Zayed, and Khalid---alongside a voice-only option. Users can also
upload personal presenter videos or audio samples for voice cloning. Third,
users can choose between the Default Layout, which combines titles and bullet
points, and the Section-Header Layout, which places section titles on separate
slides. Once these settings are selected, clicking `Generate Presentation'
launches the automated production pipeline. Together, these features provide
flexibility in presentation design, presenter personalization, and instructional
organization.

\subsubsection{Video Presenter}
\begin{figure}[h!]
  \centering
  \includegraphics[width=\columnwidth]{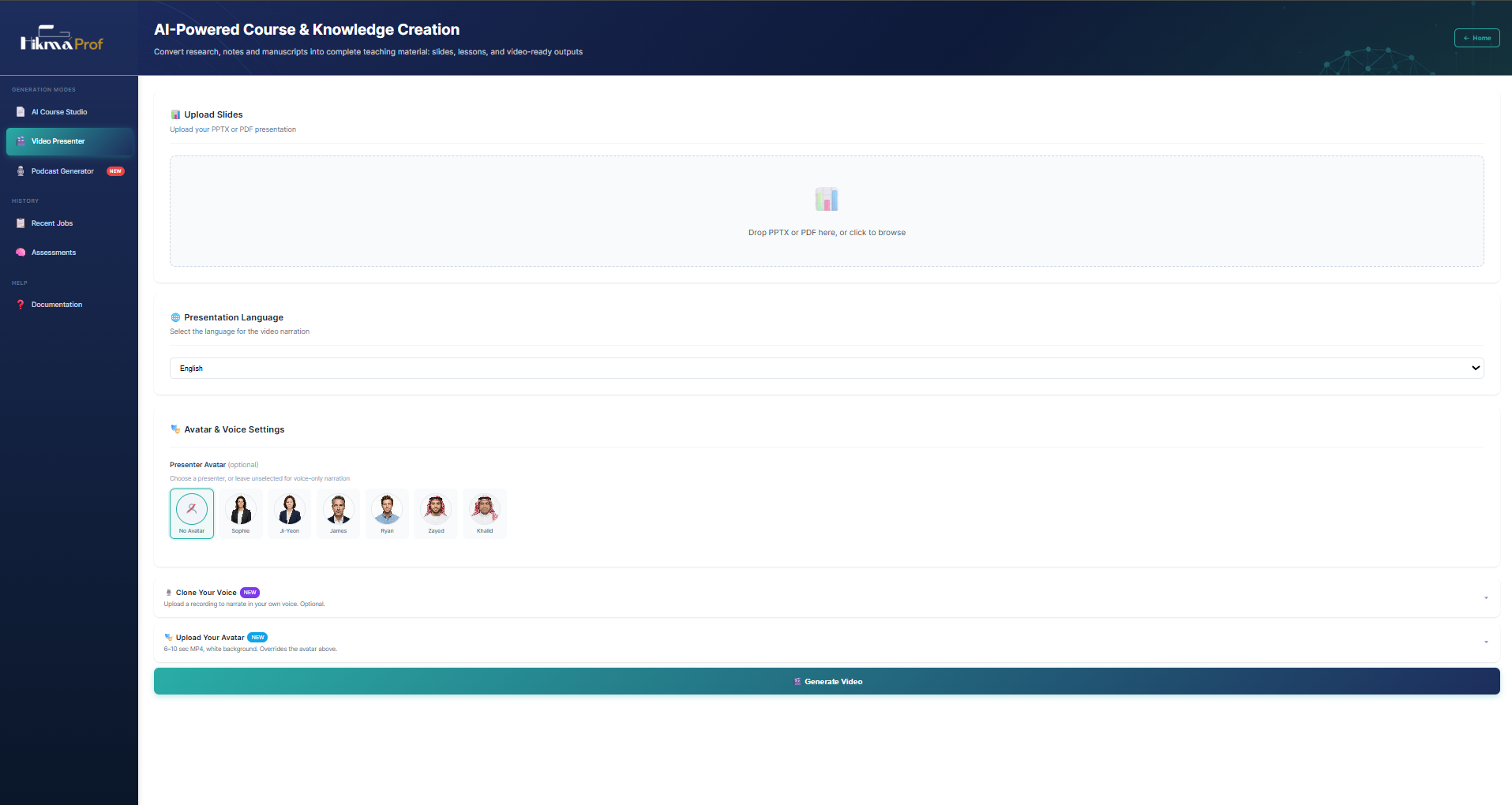}
  \caption{Video Presenter tab. Users upload an existing PPTX or PDF, choose
           a narration language, and select a presenter avatar (or opt for
           voice-only narration). Voice cloning and personal avatar upload
           are available as optional overrides before triggering video
           generation.}
  \label{fig:video_presenter}
\end{figure}

The Video Presenter tab (Fig.~\ref{fig:video_presenter}) enables users to generate AI-narrated videos
from existing PPTX or PDF presentations without repeating the slide-generation
process. Users upload their presentation, select a narration language, and
configure presenter-avatar and voice settings. Optional features include
personalized voice cloning using an uploaded audio sample, custom
presenter-video uploads, and voice-only narration without an avatar. This
standalone workflow allows educators to transform previously prepared slides,
whether generated by HikmaProf or created externally, into narrated video
lectures without running the complete document-processing pipeline.

\subsubsection{Podcast Generator}
\begin{figure*}[t!]
  \centering
  \begin{minipage}[t]{0.54\linewidth}
    \includegraphics[width=\linewidth]{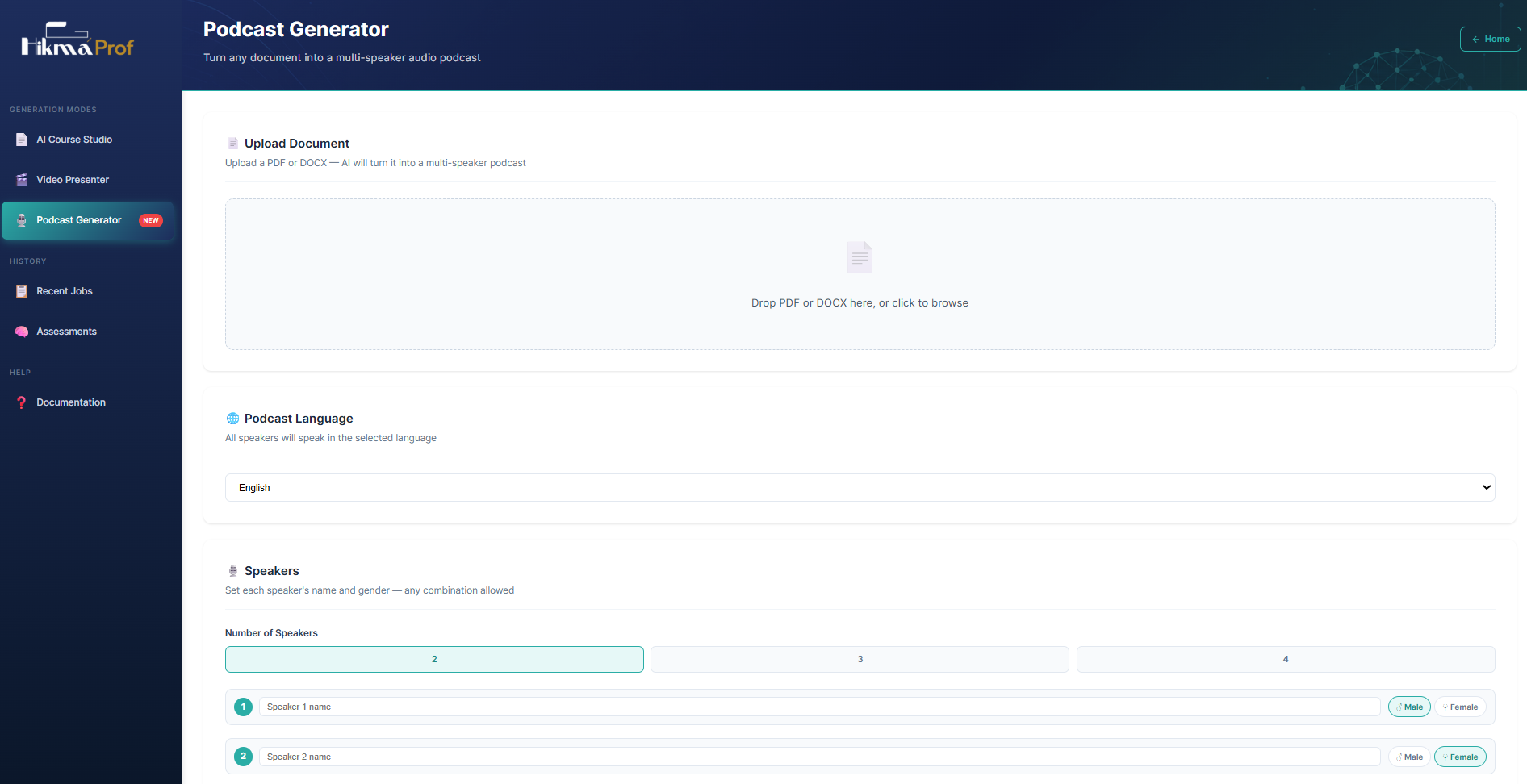}
  \end{minipage}
  \hfill
  \begin{minipage}[t]{0.44\linewidth}
    \includegraphics[width=\linewidth]{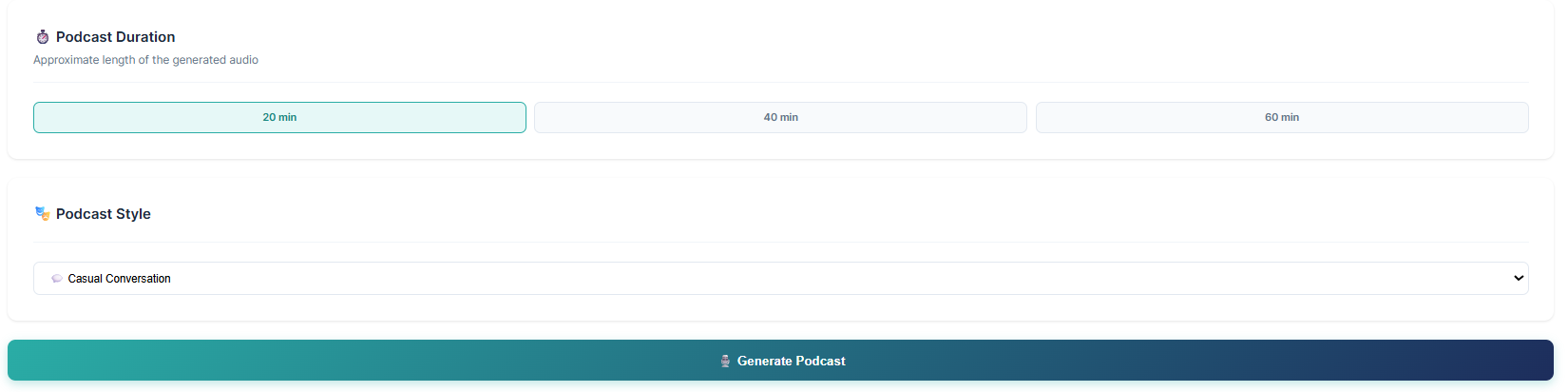}
  \end{minipage}
  \caption{Podcast Generator tab. \textit{Left:} document upload, language
           selection, and speaker configuration (2--4 speakers with name
           and gender per speaker). \textit{Right:} target duration (20, 40,
           or 60~min), podcast style, and the \textit{Generate Podcast}
           trigger. Both panels form a single scrollable configuration page.}
  \label{fig:podcast}
\end{figure*}

The Podcast Generator (Fig.~\ref{fig:podcast}) enables users to transform uploaded PDF or DOCX
documents into dialogue-based educational podcasts without generating
presentation slides. Users select the output language, configure two to four
speakers with individual names and gender-based voice assignments, and specify a
target episode duration of 20, 40, or 60 minutes. Three conversational
styles---casual, academic, and debate---allow the dialogue structure and
presentation style to be adapted to different instructional objectives. These
configurations guide automated script generation, speaker differentiation, and
speech synthesis. Recent research on long-form podcast generation highlights the
importance of conversational coherence and natural transitions in multi-speaker
audio production (Ju et al. 2025)~\cite{ju2025mooncast}. HikmaProf integrates
these processes into a unified workflow that produces downloadable MP3
recordings and corresponding transcripts, supporting content review,
accessibility, and instructional reuse. The specified durations represent
generation targets rather than guaranteed playback lengths.

\subsubsection{Quiz and Flashcard Assessment}
\begin{figure}[h!]
  \centering
  \includegraphics[width=\columnwidth]{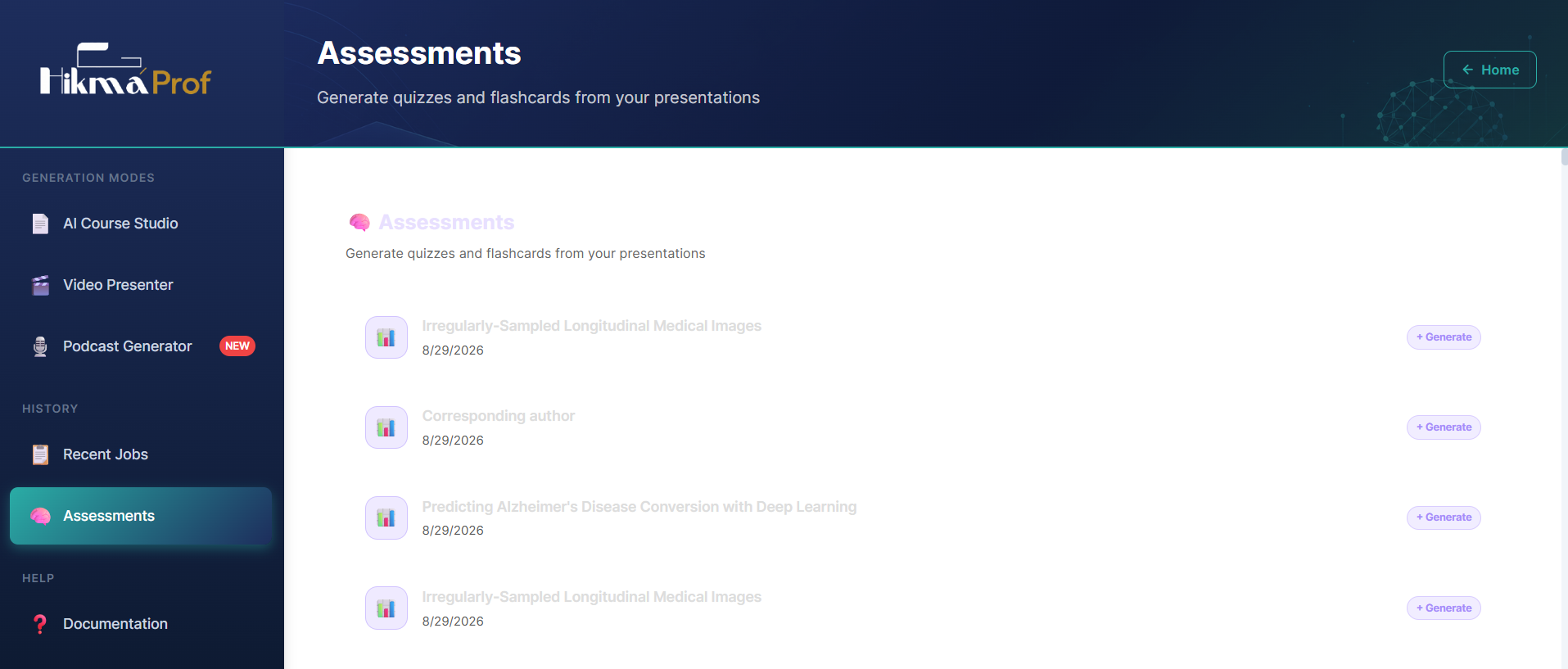}
  \caption{Assessments dashboard listing previously generated sessions.
           Each entry links to the corresponding quiz and flashcard set.}
  \label{fig:assess_list}
\end{figure}

\begin{figure}[h!]
  \centering
  \includegraphics[width=\columnwidth]{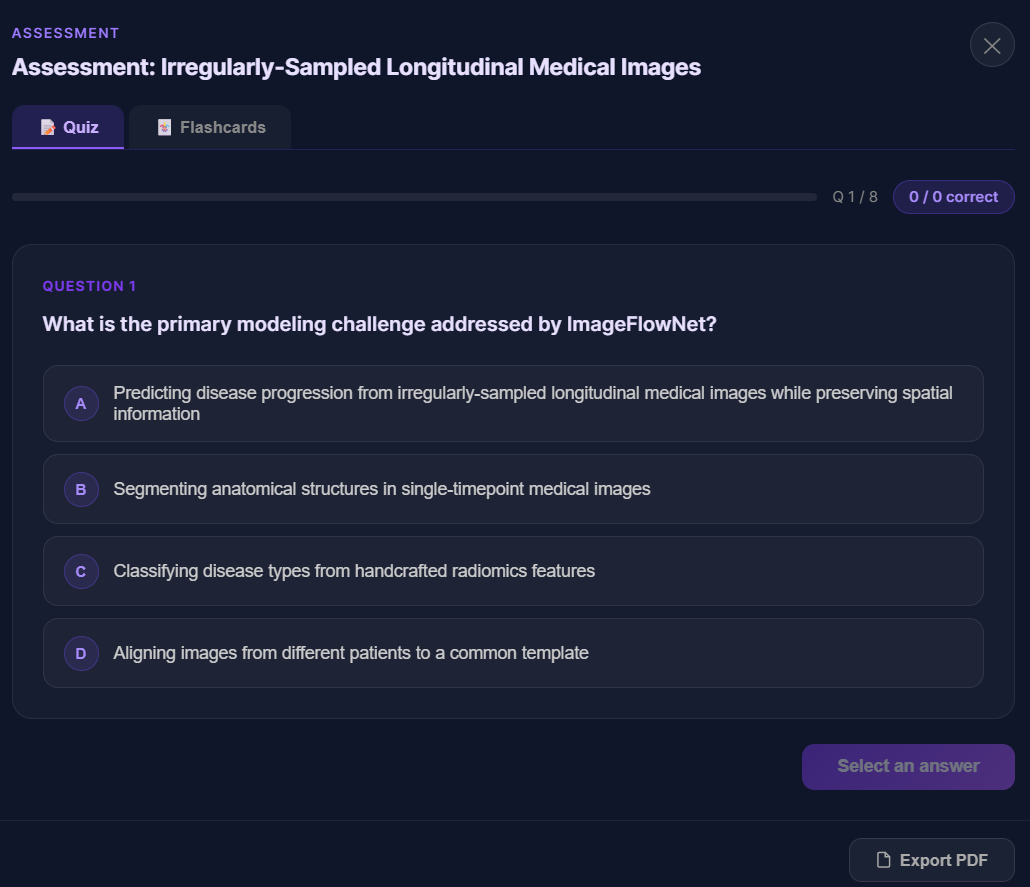}
  \caption{Quiz view: automatically generated multiple-choice question
           with four options. The header shows progress (Q\,1\,/\,8)
           and a running score.}
  \label{fig:quiz_question}
\end{figure}

\begin{figure}[h!]
  \centering
  \includegraphics[width=\columnwidth]{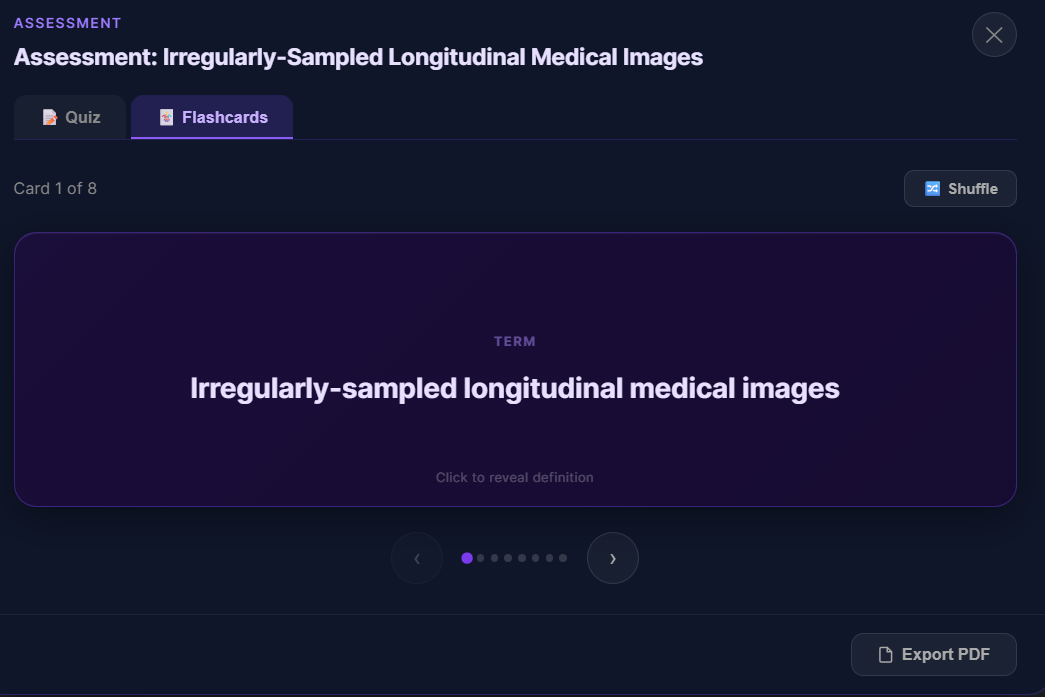}
  \caption{Flashcard view for the same session. Terms extracted from the
           slides are presented one at a time; the learner clicks to reveal
           the definition.}
  \label{fig:flashcard}
\end{figure}

HikmaProf's Assessment module generates interactive quizzes and flashcards from
presentation content. The Assessments dashboard (Fig.~\ref{fig:assess_list}) organizes previously
generated assessment sessions, enabling users to retrieve learning activities
through a centralized interface. The Quiz tab (Fig.~\ref{fig:quiz_question}) presents eight
multiple-choice questions derived from the instructional material, accompanied
by a progress bar and correct-answer counter that provide immediate performance
feedback. The Flashcards interface (Fig.~\ref{fig:flashcard}) allows learners to reveal
definitions interactively, shuffle card order, and export the complete set as a
PDF for offline revision. These capabilities are consistent with research
demonstrating the educational value of retrieval practice and repeated testing
for long-term knowledge retention (Roediger and Karpicke 2006; Dunlosky et al.
2013)~\cite{roediger2006test,dunlosky2013improving}. By combining assessment
generation, learner feedback, and reusable revision materials within the same
instructional workflow, HikmaProf provides opportunities for formative
assessment and independent study. However, the pedagogical effectiveness of its
AI-generated questions and flashcards requires direct evaluation of their
accuracy, difficulty, and alignment with learning objectives.

\subsubsection{AI Tutor}
\begin{figure}[h!]
  \centering
  \includegraphics[width=\columnwidth]{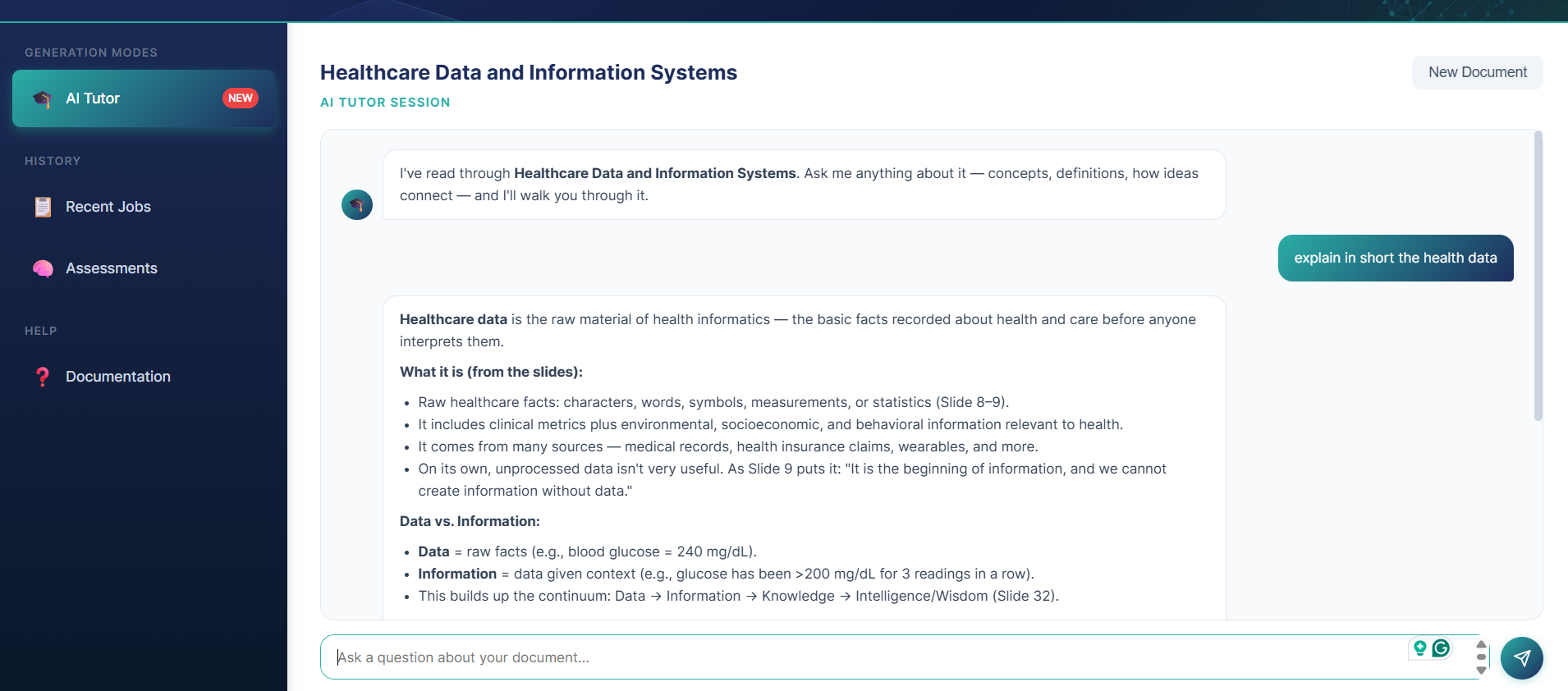}
  \caption{AI Tutor chat interface. The learner asks a follow-up question
           that refers back to a term introduced in a previous answer; the
           response remains grounded in the uploaded document.}
  \label{fig:ai_tutor}
\end{figure}

The AI Tutor module (Fig.~\ref{fig:ai_tutor}) provides a document-grounded conversational
learning environment that operates independently of slide generation. After
uploading a document, learners receive AI-generated starter questions and can
ask additional questions through an interactive chat interface. Responses are
generated using the uploaded material as their primary source, while the system
maintains conversational context to support follow-up questions and references
to previously discussed concepts. This functionality enables personalized,
interactive learning and facilitates deeper engagement with instructional
content.

\subsubsection{Smart Summarizer}
\begin{figure*}[t!]
  \centering
  \begin{minipage}[t]{0.485\textwidth}
    \centering
    \includegraphics[width=\linewidth]{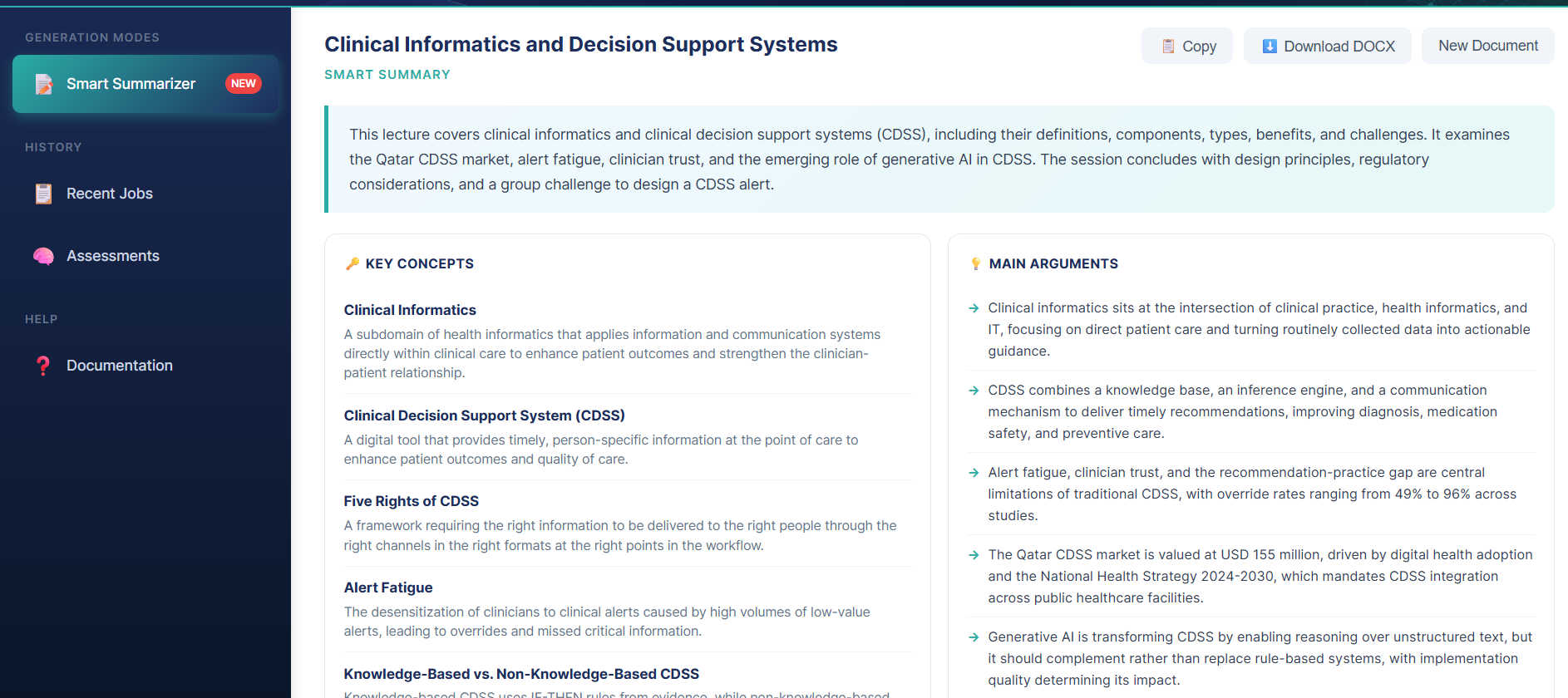}
    \caption{Smart Summarizer results view, showing the structured overview,
             key concepts, main arguments, and takeaways generated from an
             uploaded document.}
    \label{fig:summarizer}
  \end{minipage}\hfill
  \begin{minipage}[t]{0.485\textwidth}
    \centering
    \includegraphics[width=\linewidth]{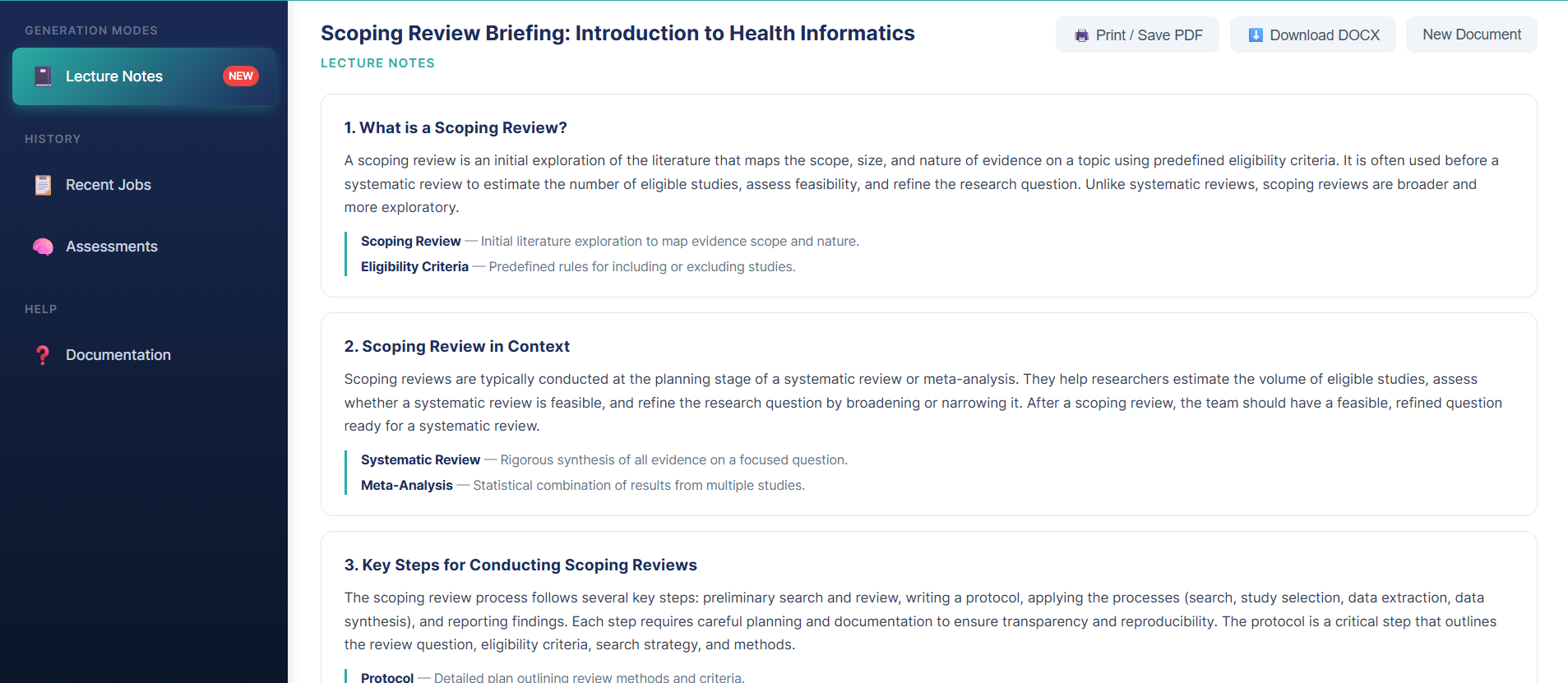}
    \caption{Lecture Notes results view, showing numbered sections with
             key-term margin notes, and a summary points section.}
    \label{fig:lecture_notes}
  \end{minipage}
\end{figure*}

The Smart Summarizer module (Fig.~\ref{fig:summarizer}) transforms uploaded documents into
concise, structured summaries containing an overview, key concepts with brief
explanations, main arguments, and essential takeaways. Users can copy the
generated content to the clipboard or download it as a formatted DOCX file. This
feature supports efficient information review, comprehension, and preparation of
instructional materials.

\subsubsection{Lecture Notes}
The Lecture Notes module (Fig.~\ref{fig:lecture_notes}) automatically generates structured, printable
study materials from uploaded documents. Content is organized into numbered
sections with headings, explanatory paragraphs, key terms presented as margin
notes, and summary points for examination revision. Users can download the notes
as a DOCX file or save them as a PDF through the browser's print function. This
module supports independent study, classroom preparation, and systematic review
of instructional content.

\subsubsection{Generated PPTX Template Slides}
\begin{figure*}[t!]
  \centering
  \begin{minipage}[t]{0.32\linewidth}
    \includegraphics[width=\linewidth]{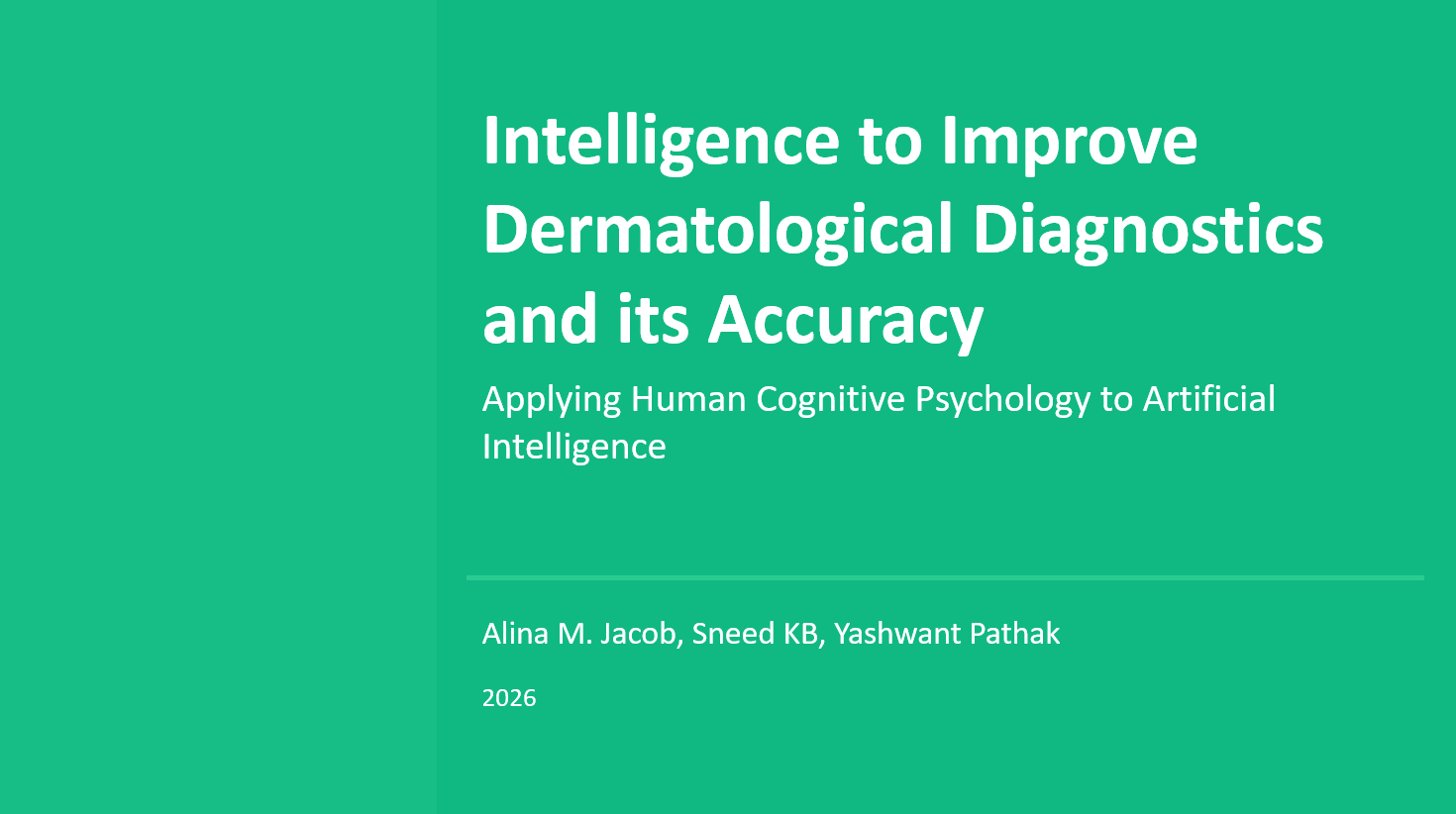}
  \end{minipage}
  \hfill
  \begin{minipage}[t]{0.32\linewidth}
    \includegraphics[width=\linewidth]{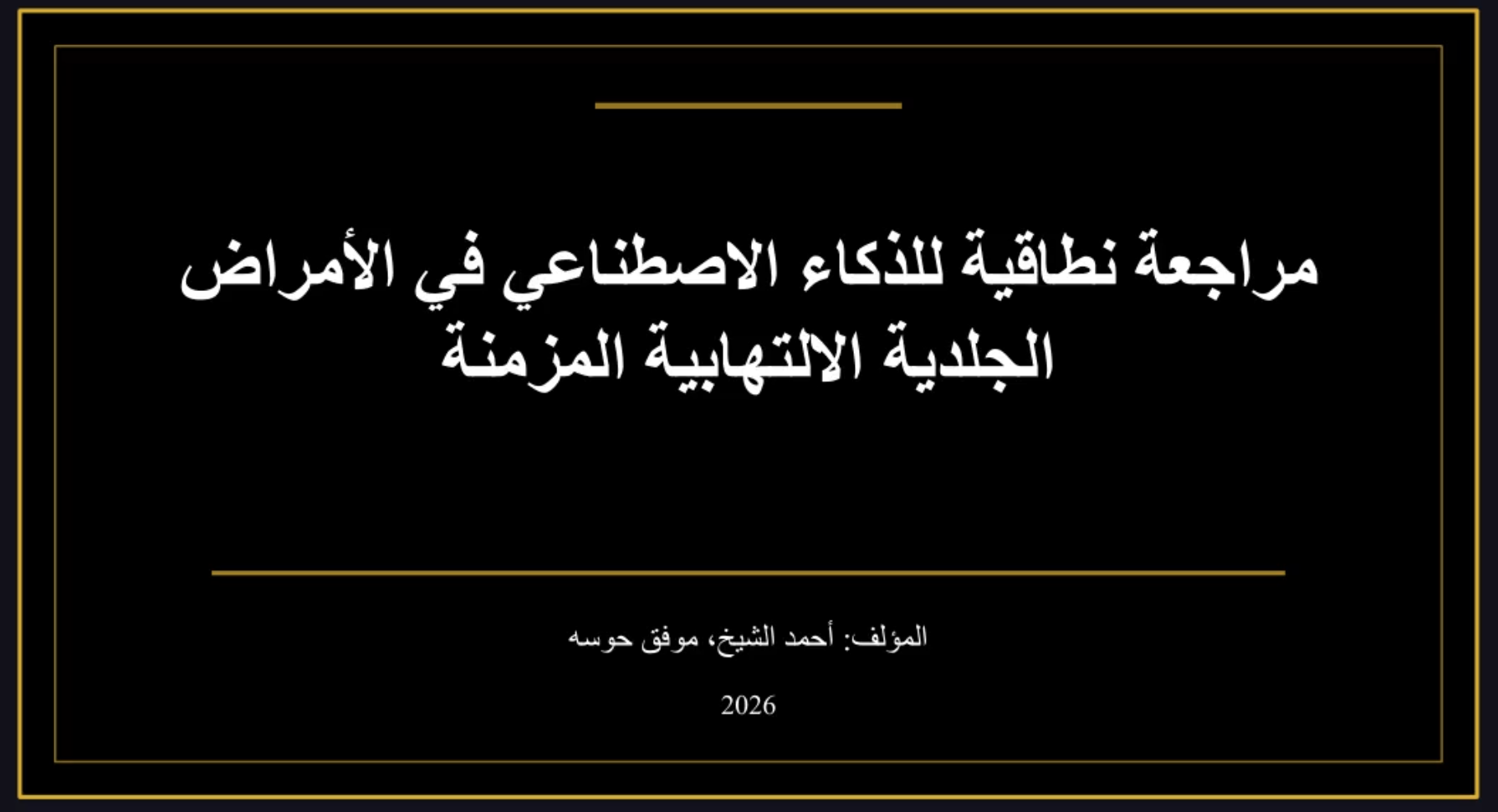}
  \end{minipage}
  \hfill
  \begin{minipage}[t]{0.32\linewidth}
    \includegraphics[width=\linewidth]{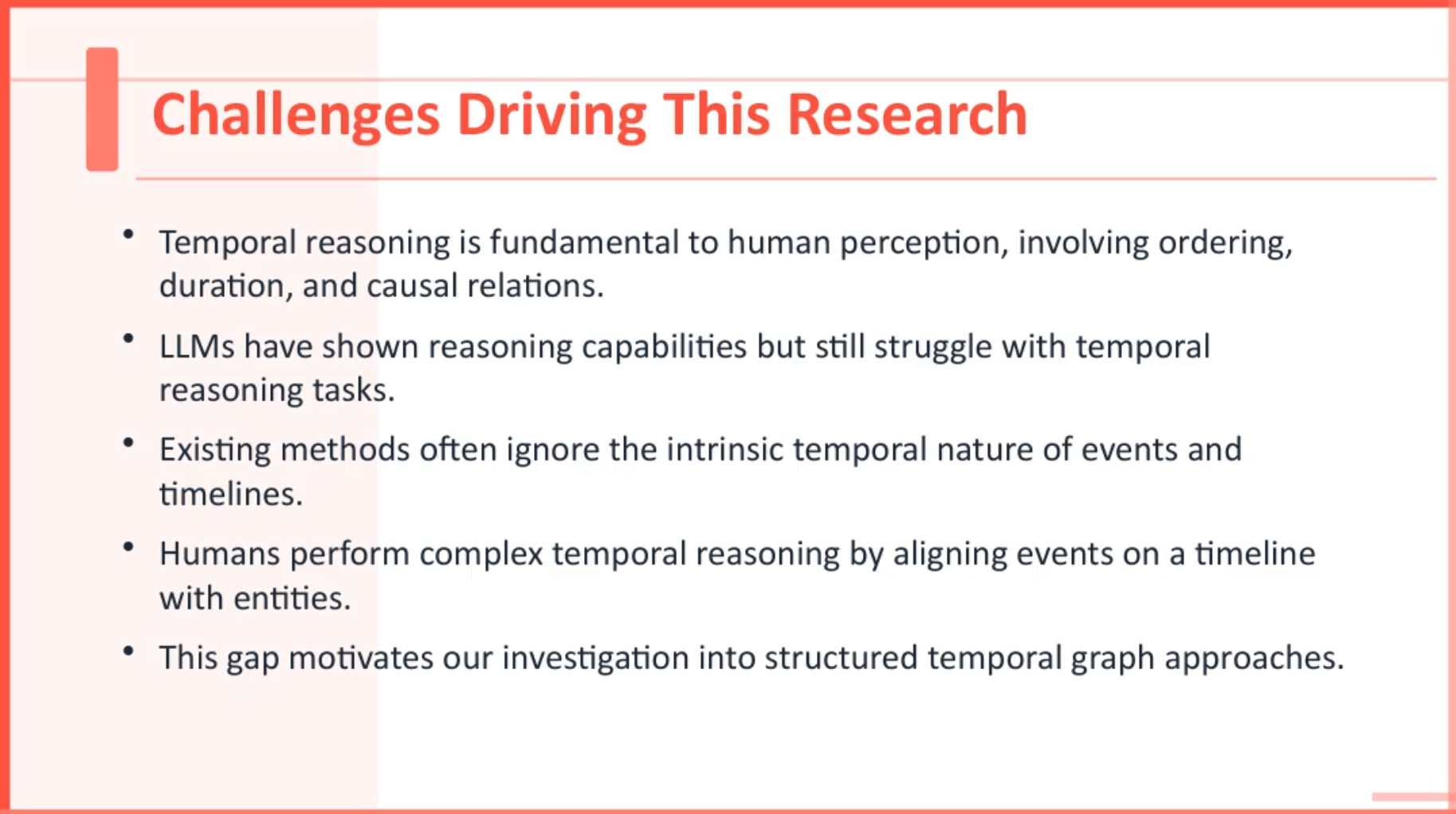}
  \end{minipage}
  \caption{Sample PPTX slides generated by HikmaProf across three templates:
           (a) Nature theme --- English title slide; (b) Luxury theme ---
           Arabic right-to-left title slide, demonstrating multilingual support;
           (c) Creative theme --- English content slide with auto-extracted
           bullet points.}
  \label{fig:slides_pptx}
\end{figure*}

Figure~\ref{fig:slides_pptx} presents three sample slides generated by HikmaProf using different
PowerPoint templates, illustrating the platform's visual flexibility and
multilingual capabilities. The Arabic example (Fig.~\ref{fig:slides_pptx}b) demonstrates support
for right-to-left text formatting, enabling presentations in languages with
different writing conventions.

\subsubsection{AI-Generated Slides Using the ERNIE Model}
\begin{figure*}[t!]
  \centering
  \begin{minipage}[t]{0.32\linewidth}
    \includegraphics[width=\linewidth]{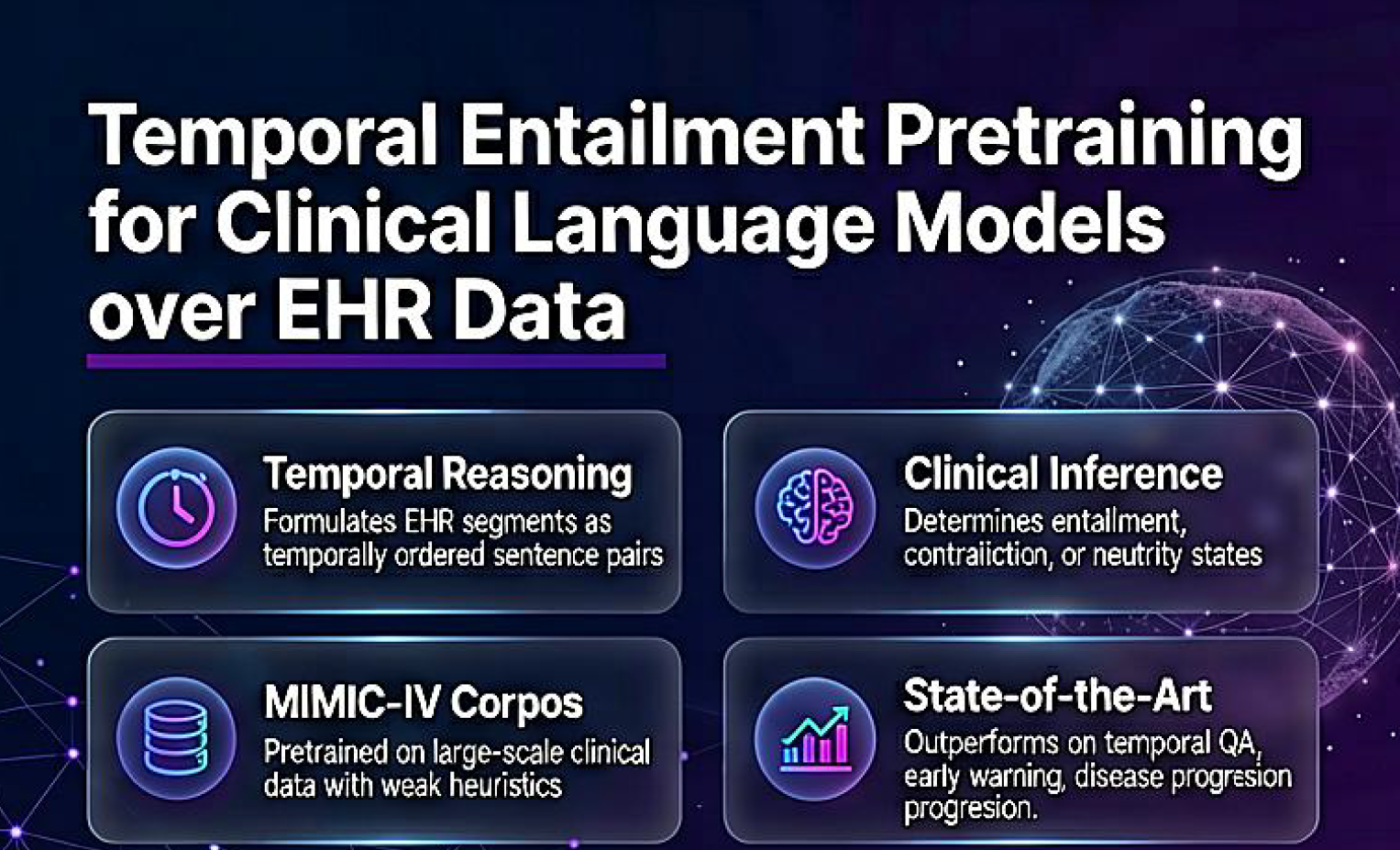}
  \end{minipage}
  \hfill
  \begin{minipage}[t]{0.32\linewidth}
    \includegraphics[width=\linewidth]{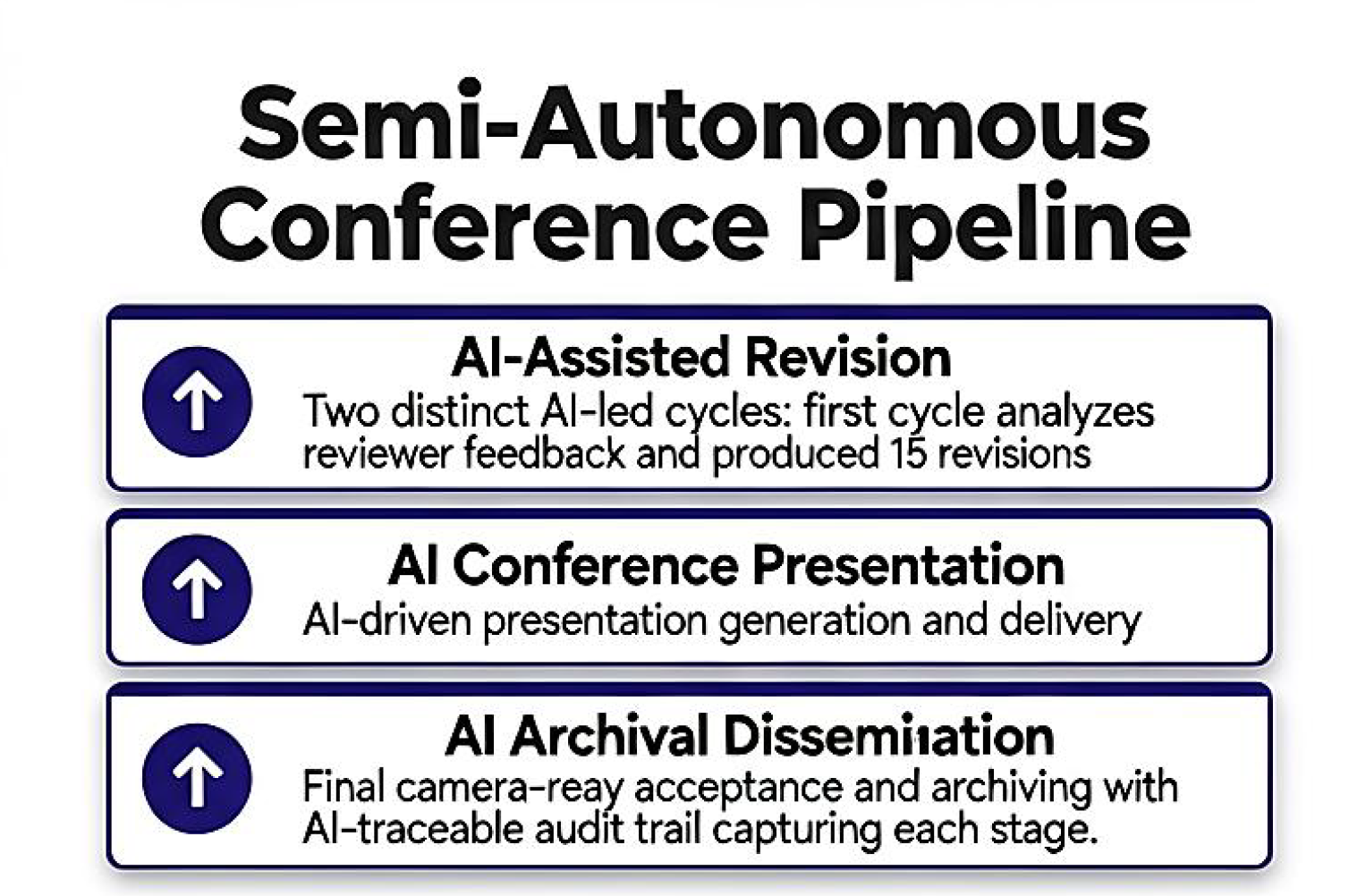}
  \end{minipage}
  \hfill
  \begin{minipage}[t]{0.32\linewidth}
    \includegraphics[width=\linewidth]{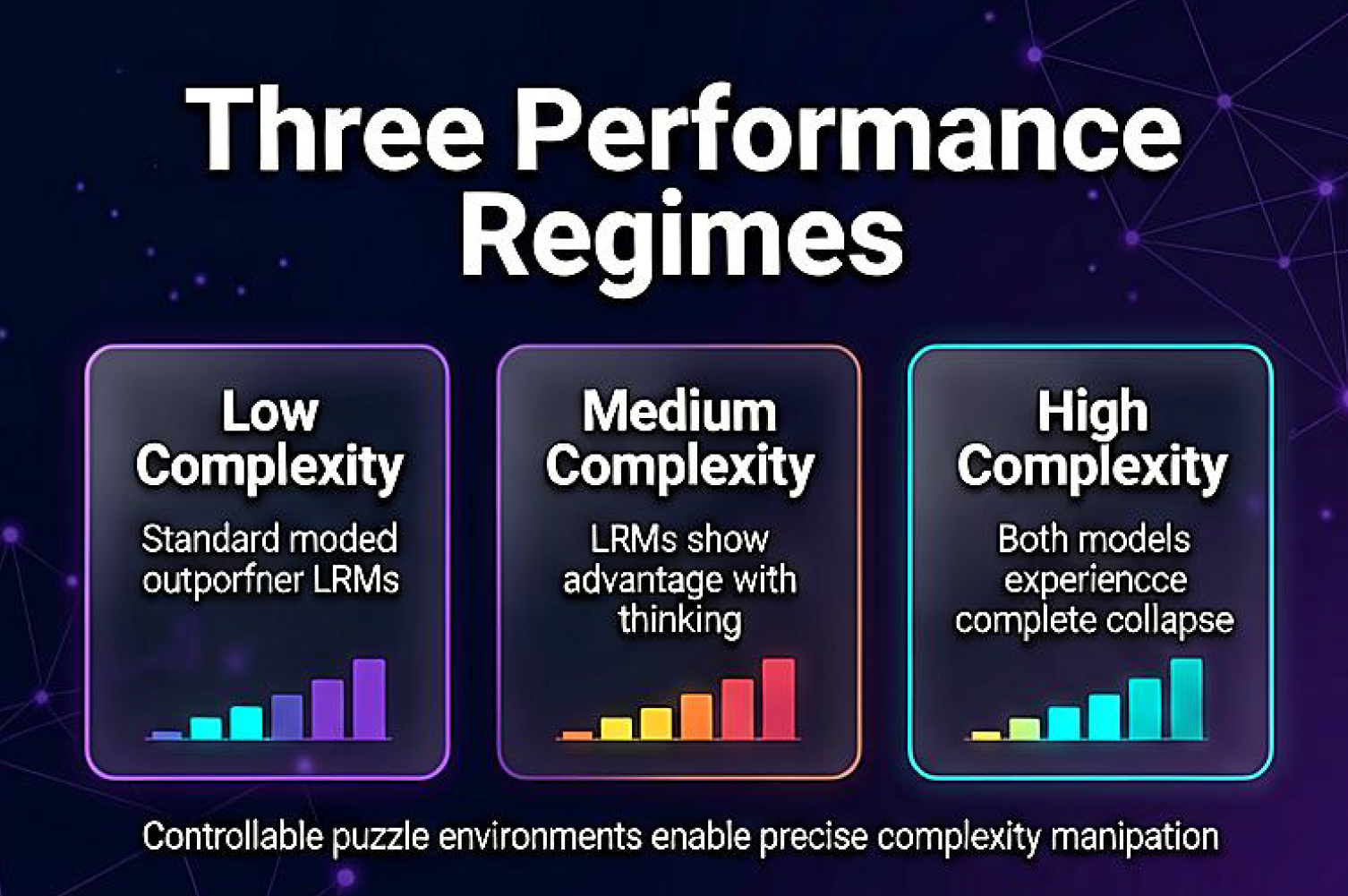}
  \end{minipage}
  \caption{Sample slides generated by HikmaProf using the ERNIE model,
           shown across three different structural layouts.}
  \label{fig:slides_generated}
\end{figure*}

Figure~\ref{fig:slides_generated} illustrates three sample slides produced by HikmaProf using the ERNIE AI
model and content extracted from a research paper. The examples demonstrate the
integration of AI-generated visuals with structured instructional content across
different slide layouts and themes, highlighting the platform's ability to produce visually varied presentations.

\subsubsection{Video Without Avatar}
Figure~\ref{fig:video_no_avatar} presents two voice-only narrated videos generated by HikmaProf in Arabic
and French. Both examples combine presentation slides with AI-generated
narration scripts and text-to-speech audio in the selected language,
demonstrating multilingual video production without a visible presenter.

\subsubsection{Video With Avatar}
\begin{figure*}[t!]
  \centering
  \begin{minipage}[t]{0.49\linewidth}
    \includegraphics[width=\linewidth]{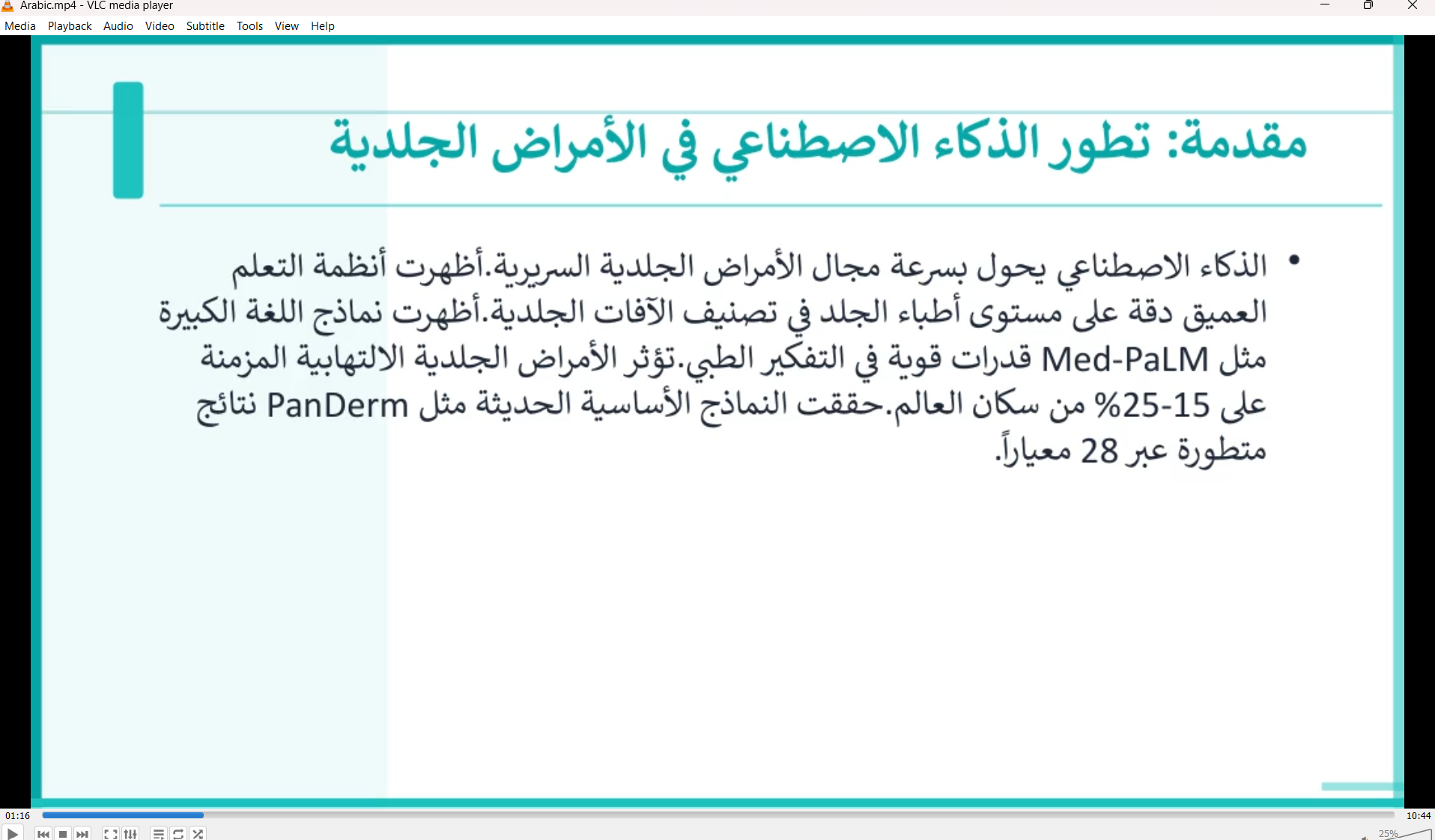}
  \end{minipage}
  \hfill
  \begin{minipage}[t]{0.49\linewidth}
    \includegraphics[width=\linewidth]{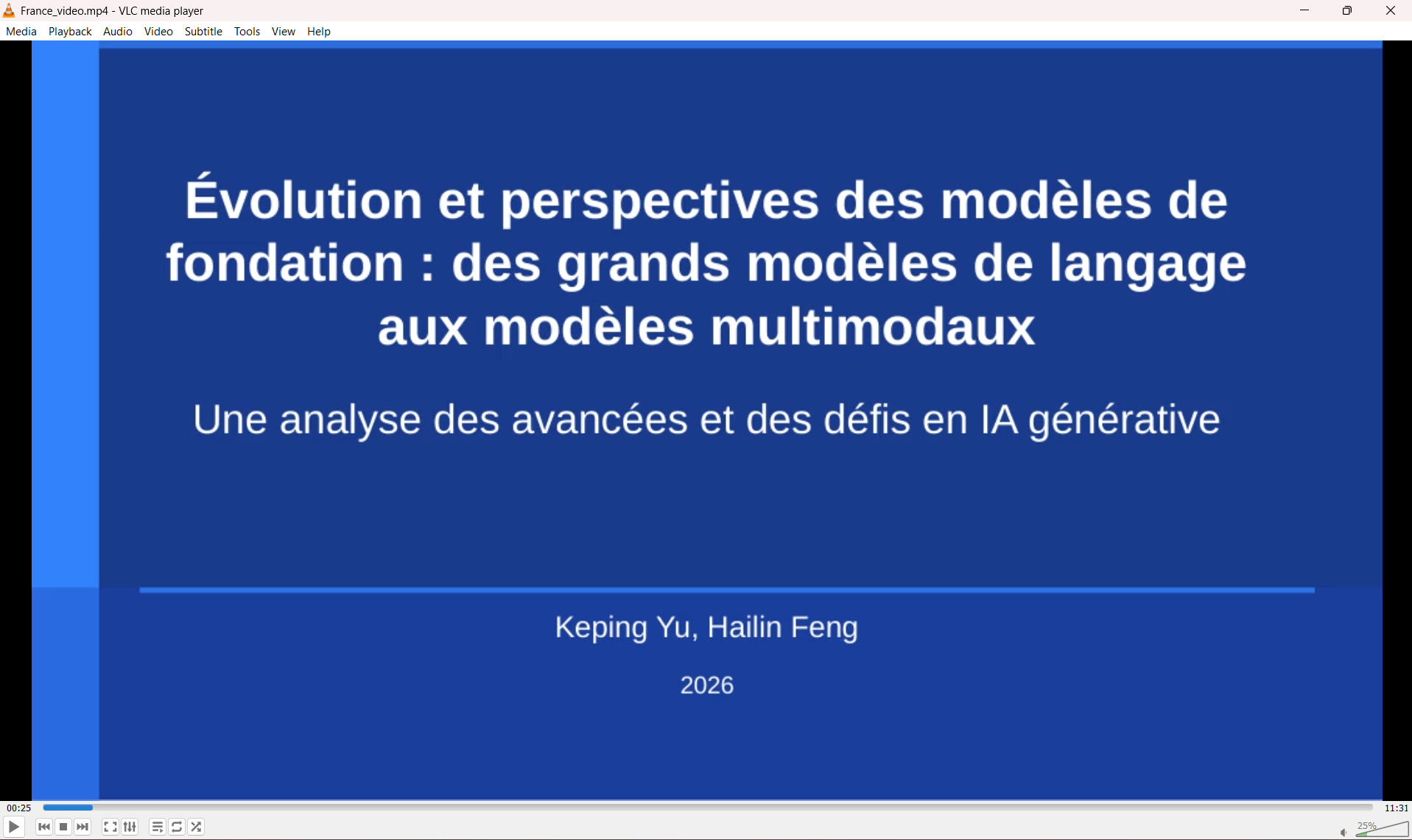}
  \end{minipage}
  \caption{Voice-only narrated video output played in VLC media player.
           \textit{Left:} Arabic-language lecture video with right-to-left
           slide layout. \textit{Right:} French-language lecture video,
           demonstrating multilingual narration without an avatar presenter.}
  \label{fig:video_no_avatar}

  \vspace{4mm}

  \centering
  \begin{minipage}[t]{0.32\linewidth}
    \includegraphics[width=\linewidth]{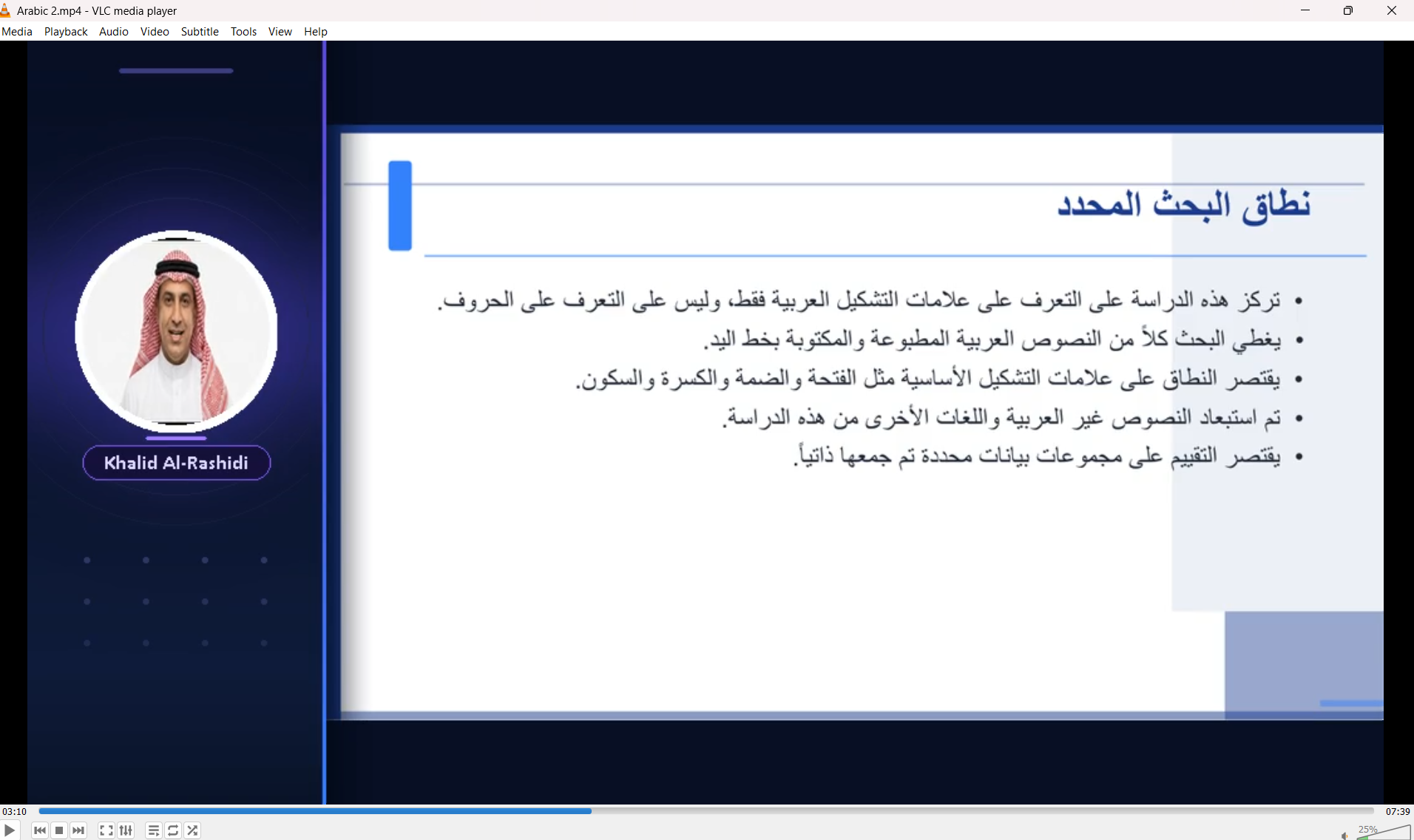}
  \end{minipage}
  \hfill
  \begin{minipage}[t]{0.32\linewidth}
    \includegraphics[width=\linewidth]{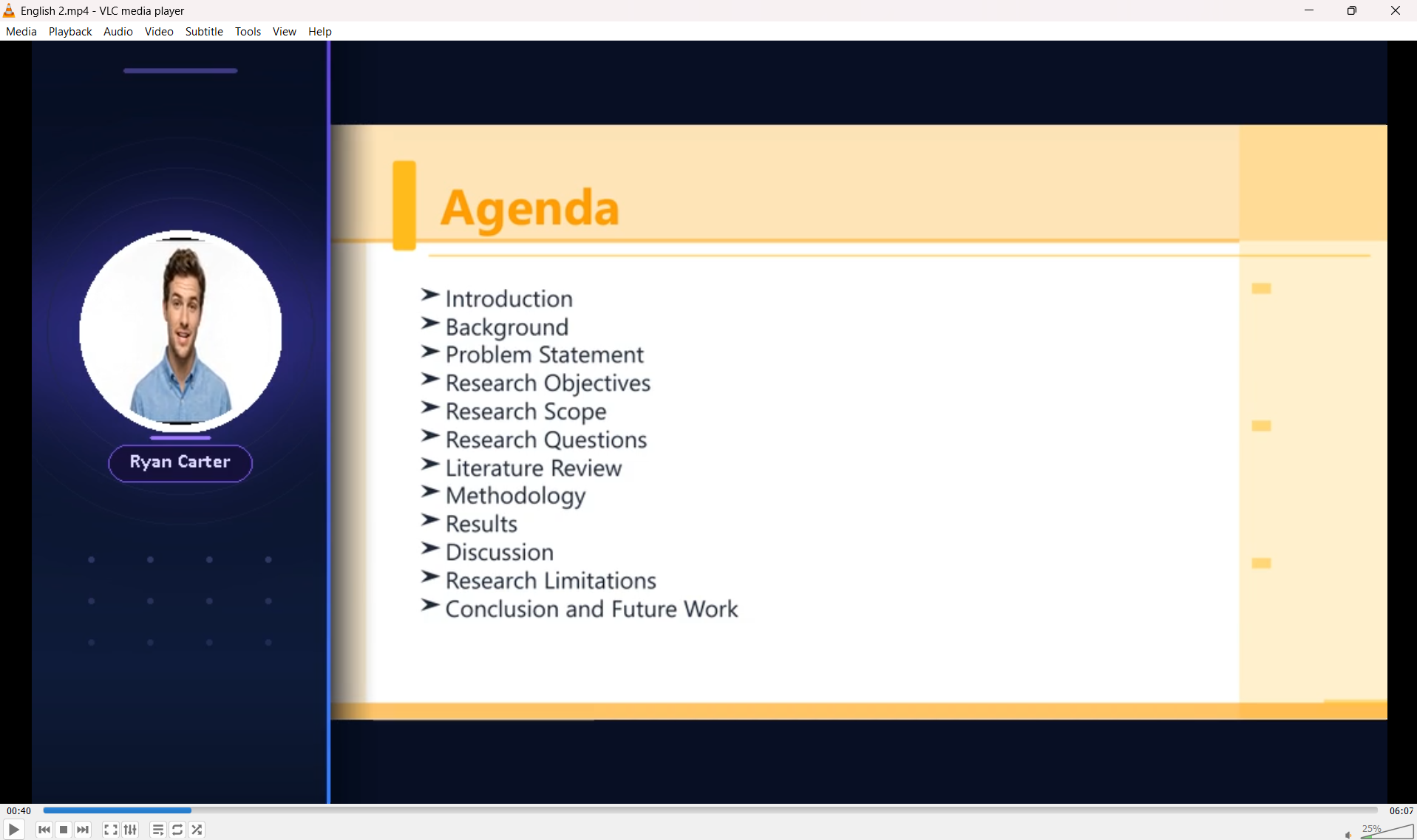}
  \end{minipage}
  \hfill
  \begin{minipage}[t]{0.32\linewidth}
    \includegraphics[width=\linewidth]{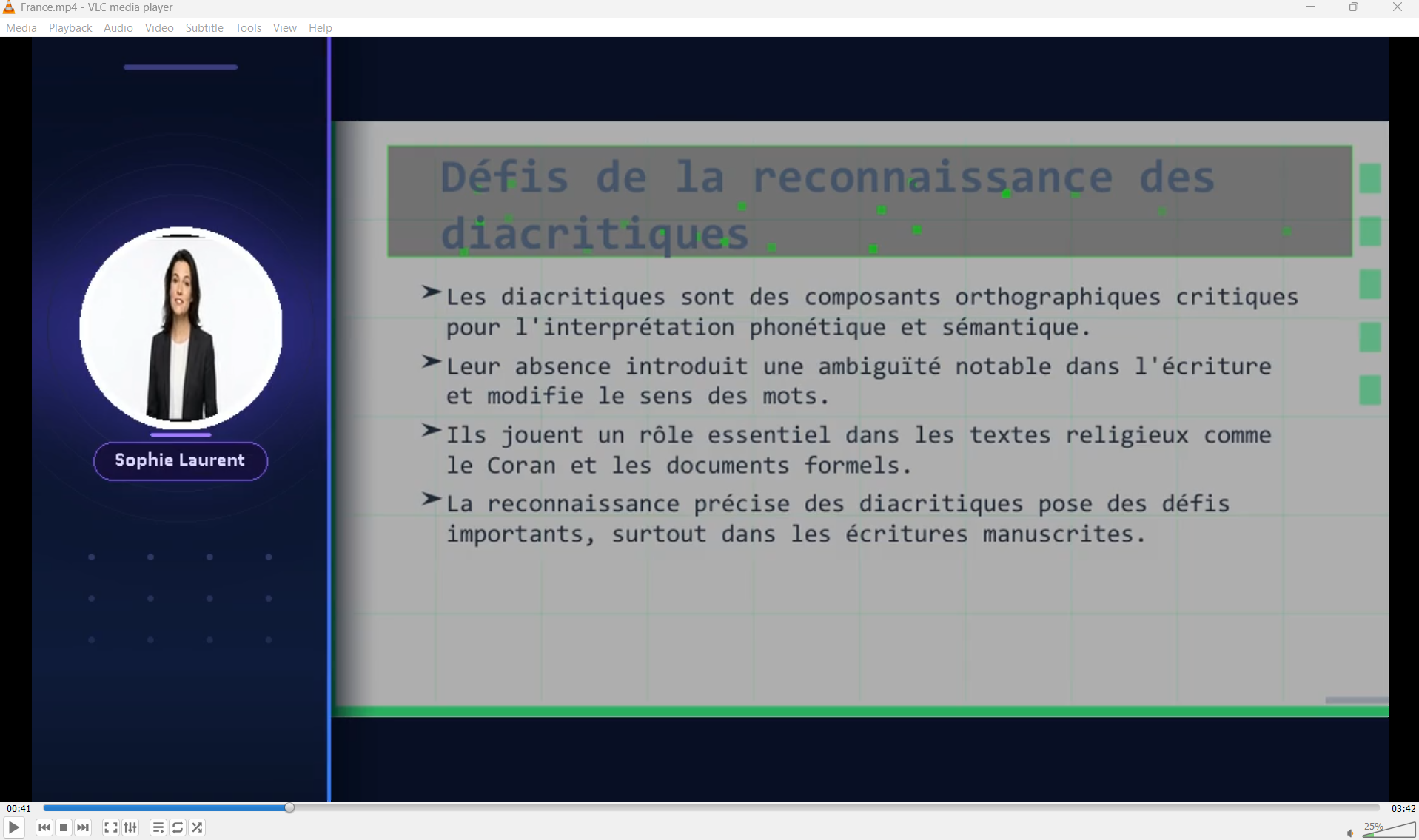}
  \end{minipage}
  \caption{Avatar-narrated video output across three languages. \textit{Left:}
           Arabic lecture with the Khalid Al-Rashidi presenter. \textit{Centre:}
           English lecture with the Ryan Carter presenter. \textit{Right:}
           French lecture with the Sophie Laurent presenter. The avatar panel
           appears alongside the slide content in all output videos.}
  \label{fig:video_avatar}
\end{figure*}

Figure~\ref{fig:video_avatar} presents three avatar-narrated videos generated by HikmaProf in Arabic,
English, and French. Each video displays a predefined presenter alongside the
slide content, with the presenter's name shown beneath the avatar. The examples
feature Khalid Al-Rashidi (Arabic), Ryan Carter (English), and Sophie Laurent
(French), demonstrating the platform's ability to combine multilingual narration
with presenter-video integration.

\clearpage\makeatletter\global\@colroom\@colht\global\vsize\@colroom\makeatother
\section{Discussion}
\label{sec:discussion}

\subsection{Summary of Principal Findings}

The comparative evaluation indicates that HikmaProf offers broader functional
integration than the six AI-driven platforms examined in this study. Its
principal contribution lies not merely in the number of supported features but
in their integration within a unified educational content-generation workflow,
reducing the need to switch between separate tools. While platforms such as
Beautiful.ai, Gamma, and Canva AI provide established slide-generation
capabilities, and NotebookLM supports document-grounded learning and audio
generation, HikmaProf combines document ingestion, presentation development,
narrated video production, presenter-avatar integration, voice cloning, podcast
generation, and automated assessments within a single system. Achieving full
coverage across the ten evaluated feature dimensions, HikmaProf demonstrates the
potential of an integrated approach that extends beyond conventional AI-assisted
presentation tools.

\subsection{Benefits of an End-to-End Pipeline}

Integrating educational content production within a single platform offers three
principal advantages: workflow efficiency, instructional consistency, and
personalization. First, HikmaProf reduces the need for manual transitions
between applications by transforming source documents into editable slides,
narrated lectures, podcasts, and assessments through coordinated processing
pathways. This integration has the potential to reduce production effort,
particularly in university teaching, online education, flipped classrooms, and
professional training.

Second, generating multiple instructional outputs from shared source material
provides a foundation for consistency across presentations, narration, and
assessments. However, common source material does not automatically guarantee
factual accuracy or pedagogical coherence; human verification remains essential.
Effective multimedia instruction depends on the meaningful alignment of visual
and verbal information with learning objectives, as emphasized by Mayer
(2020)~\cite{mayer2020multimedia}. Third, HikmaProf expands opportunities for
personalization through multilingual narration, voice cloning, presenter
selection, and configurable assessments. Together, these capabilities offer
educators greater flexibility in adapting instructional materials to diverse
learning contexts, although their effects on preparation time and learning
outcomes require further empirical validation.

\subsection{Ethical Considerations and Recommended Safeguards}

Despite these potential benefits, HikmaProf's integration of voice cloning,
presenter-video technology, and generative AI introduces significant ethical
responsibilities. Unauthorized reproduction of an individual's voice or likeness
may facilitate impersonation and misleading communication. Accordingly,
personalized media production should require documented consent and appropriate
identity verification. AI-generated instructional materials should also be
transparently identified, particularly when synthetic voices or presenter
representations could be mistaken for authentic recordings. Research on
synthetic-media transparency emphasizes the importance of provenance tracking,
labeling, and watermarking in reducing these risks (Chandra et al.
2024)~\cite{chandra2024nistai1004,mittal2025pitchaiassistedtaggingdeepfake}.

Data protection and instructional integrity present additional challenges.
Uploaded documents, voice recordings, and presenter videos must be handled in
accordance with applicable privacy, copyright, and institutional requirements.
Equally important, AI-generated slides, narration, and assessments may contain
factual inaccuracies, omissions, or misleading explanations. UNESCO's guidance
on generative AI in education emphasizes human-centred oversight, privacy
protection, and pedagogical validation (Miao and Holmes
2023)~\cite{miao2023unesco}. HikmaProf should therefore incorporate documented
consent, synthetic-content disclosure, appropriate data-retention controls,
generation audit logs, and human review before public distribution, particularly
for sensitive academic or medical materials. These measures represent
recommended safeguards whose implementation and effectiveness require
independent verification.

\subsection{Limitations and Future Research}

Several limitations qualify the findings and identify priorities for future
research. First, HikmaProf relies on DeepSeek for instructional content
generation, making output accuracy dependent on model capabilities, prompting
strategies, and source-document quality. The current document-intelligence
pipeline also restricts the amount of source text processed in certain workflows
to approximately 7,000--8,000 words, potentially excluding relevant information
from longer academic materials. Even when extensive textual contexts are
available, language models may struggle to identify and consistently utilize
information distributed throughout lengthy documents (Liu et al.
2024)~\cite{liu2024lostinthemiddle}. Future development should therefore
investigate document chunking, retrieval-based source selection, and verifiable
source attribution to strengthen the completeness and factual reliability of
generated presentations, summaries, assessments, and tutoring responses.

Second, multimedia production introduces computational and technical
constraints. Multilingual text-to-speech synthesis may mispronounce specialized
terminology, while personalized voice cloning and presenter-video compositing
increase processing requirements. The reported generation times reflect a
limited hardware configuration and should not be generalized to larger
deployments. Furthermore, the accuracy of slide-to-narration synchronization,
the correspondence between requested and actual podcast durations, and the
factual appropriateness of AI-generated illustrations require additional
validation. Future performance evaluations should include repeated trials,
workload variation, and systematic measurement of processing-time variability.

Third, the experimental dataset is limited in size and disciplinary diversity.
The principal benchmarks employ a restricted selection of academic source
materials, limiting generalizability across different instructional disciplines,
document formats, languages, and presentation lengths. The comparative
assessment also emphasizes feature availability and integration rather than
independently measured output quality or educational outcomes. Because the
three-level classification framework involves some evaluator judgment and
commercial AI platforms undergo frequent updates, the resulting feature
comparisons should be interpreted as configuration-specific findings rather than
definitive evidence of technological superiority.

Fourth, the absence of systematic educator-centred usability evaluation
represents a significant limitation of the present study. Although HikmaProf
integrates multiple instructional production functions within a common
interface, its practical usefulness for university instructors has not yet been
established through structured user testing. Functional completeness does not
necessarily translate into ease of use, reduced preparation time, improved
instructional quality, or educator satisfaction. Established research on
technology acceptance identifies perceived usefulness and perceived ease of use
as important factors influencing technology adoption (Davis
1989)~\cite{davis1989perceived}. Future research should therefore recruit
university instructors from different academic disciplines to evaluate HikmaProf
through authentic teaching-material preparation tasks.

Such an evaluation should examine task-completion time, navigation efficiency,
perceived workload, instructional-content quality, usability, and instructor
satisfaction. Participants could be asked to generate equivalent teaching
materials using HikmaProf and one or more competing platforms, with task order
and source documents appropriately controlled. Standardized usability
instruments, including the System Usability Scale (SUS), could provide
quantitative measures of perceived usability (Brooke 1996)~\cite{brooke1996sus},
while instructor interviews and observations could identify workflow
limitations, unexpected difficulties, and opportunities for improvement.
Independent subject specialists should additionally assess the factual accuracy,
pedagogical organization, and alignment of generated materials with intended
learning objectives. This combination of quantitative and qualitative evidence
would provide a stronger basis for evaluating whether HikmaProf offers
meaningful practical advantages beyond functional integration.

Fifth, the reliability and security of the system require further investigation.
The current in-memory job-management approach does not inherently provide
durable task persistence or recovery following application restarts. Similarly,
voice cloning and the processing of user-uploaded documents and presenter
recordings raise questions concerning consent, data retention, authorization,
and secure file handling. Future development should evaluate persistent
task-management mechanisms, document server-side data lifecycle policies, and
verify that consent and disclosure procedures are enforced within the
implemented system.

Finally, the platform's educational effectiveness remains unverified through
controlled learner-based studies. Although HikmaProf incorporates quizzes,
flashcards, document-grounded tutoring, and multimedia instructional materials,
their availability does not independently establish improved comprehension,
knowledge retention, or student engagement. Retrieval-practice research provides
a theoretical rationale for assessment-based learning activities (Roediger and
Karpicke 2006)~\cite{roediger2006test}, but the educational benefits of
HikmaProf's automatically generated materials require direct empirical
validation. Future investigations should examine student learning outcomes using
instructor-reviewed instructional content, pre- and post-intervention
assessments, and appropriate comparison conditions.

Collectively, these limitations highlight the distinction between demonstrating
the technical feasibility of an integrated educational content-generation system
and establishing its practical and pedagogical value. The most immediate
research priority is a structured evaluation involving university educators to
determine whether HikmaProf meaningfully improves instructional preparation
workflows, produces pedagogically useful materials, and meets the usability
expectations of its intended users. Such evidence would substantially strengthen
the platform's educational relevance and provide a foundation for subsequent
classroom-based investigations of student learning outcomes.


\section{Conclusion}
\label{sec:conclusion}

This study presented HikmaProf, an integrated AI-assisted educational
content-generation platform that transforms uploaded documents into editable
presentations, narrated video lectures, multi-speaker podcasts, and interactive
assessments. The system combines DeepSeek-based instructional content
generation, TypeScript-based PowerPoint rendering, multilingual speech
synthesis, XTTS~v2 voice cloning, and FFmpeg-based audiovisual production within
a modular architecture. Complementary document-intelligence services provide
conversational tutoring, summarization, and lecture-note generation without
requiring the full multimedia pipeline.

A feature-based comparison with six platforms---Beautiful.ai, Gamma,
Presentations.AI, Canva AI, Kimi Slides, and NotebookLM---identified HikmaProf
as the only evaluated system classified as fully supporting all ten assessed
functional dimensions under the study's testing criteria. Although competing
platforms offer established capabilities in presentation generation, multimedia
production, and document-grounded learning, HikmaProf distinguishes itself
through the integration of these functions within a common educational authoring
environment.

The principal contribution of this research is therefore not the development of
a new generative AI model, but the coordinated implementation of existing
technologies into a comprehensive instructional production system. The results
demonstrate the technical feasibility of generating multiple educational outputs
through an integrated architecture while preserving editable presentations and
configurable multimedia workflows.

Nevertheless, broader claims concerning time savings, educational effectiveness,
scalability, and output quality require further investigation. Future research
should incorporate larger interdisciplinary datasets, systematic comparisons of
production efficiency, expert evaluations of instructional accuracy, and user
studies examining usability, learner engagement, and knowledge retention. Such
evaluation will be essential to determining whether HikmaProf's functional
integration translates into measurable improvements in educational practice.


\section{Future Work}
\label{sec:futurework}

Building on the capabilities presented in this paper, future work will
shift emphasis from breadth of features toward the quality of the content
and interactions HikmaProf produces. This includes improving the factual
accuracy and pedagogical alignment of AI-generated slides, narration,
quizzes, and tutor responses through stronger grounding techniques and
domain-specific fine-tuning, particularly for technical and scientific
material where current large language models are most prone to error. The
quality of synthesized narration will also be examined further, addressing
the mispronunciation of technical vocabulary and the naturalness of avatar
presentation identified as limitations in Section~\ref{sec:discussion}. On
the assessment side, the current client-reported certificate-scoring
mechanism will be replaced with server-side verification, so that a
certificate can only be issued after independently recomputing the
learner's score from securely stored quiz responses. Future work will also
pursue real-time avatar synthesis to reduce end-to-end video generation
time, and user studies with instructors and students to evaluate the
pedagogical effectiveness, trustworthiness, and perceived content quality
of HikmaProf's outputs relative to human-authored material.

\section{Acknowledgments}
We acknowledge the use of large language and multimodal models to assist with drafting, analysis, and editing. All outputs were verified and integrated by the authors to ensure accuracy and integrity.

\section{Prototype Demonstration and Proceedings} 

The semi-autonomous platform for knowledge generation, verification, and dissemination can be accessed at \href{https://hikma.hbku.edu.qa/}{HikmaTech} \cite{hikmatech_2026}. The HikmaProf source code is publicly available at \href{https://github.com/Ah93/HikmaProf}{github.com/Ah93/HikmaProf}.

\bibliographystyle{IEEEtran}
\bibliography{refs}

\begin{thebibliography}{100}
\providecommand{\url}[1]{#1}
\csname url@samestyle\endcsname
\providecommand{\newblock}{\relax}
\providecommand{\bibinfo}[2]{#2}
\providecommand{\BIBentrySTDinterwordspacing}{\spaceskip=0pt\relax}
\providecommand{\BIBentryALTinterwordstretchfactor}{4}
\providecommand{\BIBentryALTinterwordspacing}{\spaceskip=\fontdimen2\font plus
\BIBentryALTinterwordstretchfactor\fontdimen3\font minus
  \fontdimen4\font\relax}
\providecommand{\BIBforeignlanguage}[2]{{%
\expandafter\ifx\csname l@#1\endcsname\relax
\typeout{** WARNING: IEEEtran.bst: No hyphenation pattern has been}%
\typeout{** loaded for the language `#1'. Using the pattern for}%
\typeout{** the default language instead.}%
\else
\language=\csname l@#1\endcsname
\fi
#2}}
\providecommand{\BIBdecl}{\relax}
\BIBdecl

\bibitem{fu_doc2ppt_2022}
\BIBentryALTinterwordspacing
T.-J. Fu, W.~Y. Wang, D.~McDuff, and Y.~Song,
  ``\BIBforeignlanguage{en}{{DOC2PPT}: {Automatic} {Presentation} {Slides}
  {Generation} from {Scientific} {Documents}},''
  \emph{\BIBforeignlanguage{en}{AAAI}}, vol.~36, no.~1, pp. 634--642, Jun.
  2022. [Online]. Available:
  \url{https://ojs.aaai.org/index.php/AAAI/article/view/19943}
\BIBentrySTDinterwordspacing

\bibitem{cordova-esparza_ai-powered_2025}
\BIBentryALTinterwordspacing
D.-M. Córdova-Esparza, ``\BIBforeignlanguage{en}{{AI}-{Powered} {Educational}
  {Agents}: {Opportunities}, {Innovations}, and {Ethical} {Challenges}},''
  \emph{\BIBforeignlanguage{en}{Information}}, vol.~16, no.~6, p. 469, May
  2025. [Online]. Available: \url{https://www.mdpi.com/2078-2489/16/6/469}
\BIBentrySTDinterwordspacing

\bibitem{almuhanna_teachers_2025}
\BIBentryALTinterwordspacing
M.~A. Almuhanna, ``\BIBforeignlanguage{en}{Teachers' perspectives of
  integrating {AI}-powered technologies in {K}-12 education for creating
  customized learning materials and resources},''
  \emph{\BIBforeignlanguage{en}{Educ Inf Technol}}, vol.~30, no.~8, pp.
  10\,343--10\,371, Jun. 2025. [Online]. Available:
  \url{https://link.springer.com/10.1007/s10639-024-13257-y}
\BIBentrySTDinterwordspacing

\bibitem{sun_d2s_2021}
\BIBentryALTinterwordspacing
E.~Sun, Y.~Hou, D.~Wang, Y.~Zhang, and N.~X.~R. Wang,
  ``\BIBforeignlanguage{en}{{D2S}: {Document}-to-{Slide} {Generation} {Via}
  {Query}-{Based} {Text} {Summarization}},'' in
  \emph{\BIBforeignlanguage{en}{Proceedings of the 2021 {Conference} of the
  {North} {American} {Chapter} of the {Association} for {Computational}
  {Linguistics}: {Human} {Language} {Technologies}}}.\hskip 1em plus 0.5em
  minus 0.4em\relax Online: Association for Computational Linguistics, 2021,
  pp. 1405--1418. [Online]. Available:
  \url{https://aclanthology.org/2021.naacl-main.111}
\BIBentrySTDinterwordspacing

\bibitem{kumar_slidespawn_2024}
\BIBentryALTinterwordspacing
K.~Kumar and R.~Chowdary, ``\BIBforeignlanguage{en}{{SlideSpawn}: {An}
  {Automatic} {Slides} {Generation} {System} for {Research} {Publications}},''
  Nov. 2024, arXiv:2411.17719 [cs.CL]. [Online]. Available:
  \url{http://arxiv.org/abs/2411.17719}
\BIBentrySTDinterwordspacing

\bibitem{aggarwal_pass_2025}
\BIBentryALTinterwordspacing
T.~Aggarwal and A.~Bhand, ``\BIBforeignlanguage{en}{{PASS}: {Presentation}
  {Automation} for {Slide} {Generation} and {Speech}},'' Jan. 2025,
  arXiv:2501.06497 [cs.CL]. [Online]. Available:
  \url{http://arxiv.org/abs/2501.06497}
\BIBentrySTDinterwordspacing

\bibitem{liang_slidegen_2025}
\BIBentryALTinterwordspacing
X.~Liang, X.~Zhang, Y.~Xu, S.~Sun, and C.~You,
  ``\BIBforeignlanguage{en}{{SlideGen}: {Collaborative} {Multimodal} {Agents}
  for {Scientific} {Slide} {Generation}},'' Dec. 2025, arXiv:2512.04529
  [cs.AI]. [Online]. Available: \url{http://arxiv.org/abs/2512.04529}
\BIBentrySTDinterwordspacing

\bibitem{zhu_paper2video_2025}
\BIBentryALTinterwordspacing
Z.~Zhu, K.~Q. Lin, and M.~Z. Shou, ``\BIBforeignlanguage{en}{{Paper2Video}:
  {Automatic} {Video} {Generation} from {Scientific} {Papers}},'' Oct. 2025,
  arXiv:2510.05096 [cs.CV]. [Online]. Available:
  \url{http://arxiv.org/abs/2510.05096}
\BIBentrySTDinterwordspacing

\bibitem{mondal_presentations_nodate}
I.~Mondal, S.~Somasundaram, A.~Natarajan, A.~Garimella, S.~Bandyopadhyay, and
  J.~Boyd-Graber, ``Presentations by the {Humans} and for the {Humans}:
  Harnessing {LLMs} for generating persona-aware slides from documents,'' in
  \emph{Proceedings of the 18th Conference of the European Chapter of the
  Association for Computational Linguistics (Volume 1: Long Papers)}.\hskip 1em
  plus 0.5em minus 0.4em\relax St. Julian's, Malta: Association for
  Computational Linguistics, 2024, pp. 2664--2684.

\bibitem{hikmatech_2026}
{HikmaTech}, ``{HikmaTech -- Hamad Bin Khalifa University},''
  \url{https://hikma.hbku.edu.qa/index.html}, 2026, accessed: 2026-10-08.

\bibitem{tariq2025hikmahumaninspiredknowledgemachine}
\BIBentryALTinterwordspacing
Z.~U.~A. Tariq, M.~Al-Zubaidi, U.~Shah, M.~Agus, and M.~Househ, ``Hikma:
  Human-inspired knowledge by machine agents through a multi-agent framework
  for semi-autonomous scientific conferences,'' 2025. [Online]. Available:
  \url{https://arxiv.org/abs/2510.21370}
\BIBentrySTDinterwordspacing

\bibitem{sefid_automatic_2019}
\BIBentryALTinterwordspacing
A.~Sefid, J.~Wu, P.~Mitra, and C.~L. Giles, ``Automatic slide generation for
  scientific papers,'' in \emph{Proceedings of the Third International Workshop
  on Capturing Scientific Knowledge (SciKnow 2019), co-located with the 10th
  International Conference on Knowledge Capture (K-CAP 2019)}, ser. CEUR
  Workshop Proceedings, vol. 2526, Marina del Rey, CA, USA, 2019, pp. 11--16.
  [Online]. Available: \url{https://ceur-ws.org/Vol-2526/paper2.pdf}
\BIBentrySTDinterwordspacing

\bibitem{bandyopadhyay_enhancing_nodate}
S.~Bandyopadhyay, H.~Maheshwari, A.~Natarajan, and A.~Saxena, ``Enhancing
  presentation slide generation by {LLMs} with a multi-staged end-to-end
  approach,'' in \emph{Proceedings of the 17th International Natural Language
  Generation Conference}.\hskip 1em plus 0.5em minus 0.4em\relax Association
  for Computational Linguistics, 2024, pp. 222--229.

\bibitem{xie_slidebot_nodate}
E.~Xie, D.~Waterfield, M.~Kennedy, and A.~Zhang, ``{SlideBot}: A multi-agent
  framework for generating informative, reliable, multi-modal presentations,''
  arXiv preprint arXiv:2511.09804, 2025.

\bibitem{yang_auto-slides_2026}
\BIBentryALTinterwordspacing
Y.~Yang, W.~Jiang, Y.~Wang, Y.~Song, Y.~Wang, and C.~Zhang,
  ``\BIBforeignlanguage{en}{Auto-{Slides}: {An} {Interactive} {Multi}-{Agent}
  {System} for {Creating} and {Customizing} {Research} {Presentations}},'' Apr.
  2026, arXiv:2509.11062 [cs.HC]. [Online]. Available:
  \url{http://arxiv.org/abs/2509.11062}
\BIBentrySTDinterwordspacing

\bibitem{ge_autopresent_nodate}
J.~Ge, Z.~Z. Wang, X.~Zhou, Y.-H. Peng, S.~Subramanian, Q.~Tan, M.~Sap,
  A.~Suhr, D.~Fried, G.~Neubig, and T.~Darrell, ``{AutoPresent}: Designing
  structured visuals from scratch,'' in \emph{Proceedings of the IEEE/CVF
  Conference on Computer Vision and Pattern Recognition (CVPR)}, 2025, pp.
  2902--2911.

\bibitem{zheng_pptagent_nodate}
H.~Zheng, X.~Guan, H.~Kong, J.~Zheng, W.~Zhou, H.~Lin, Y.~Lu, B.~He, X.~Han,
  and L.~Sun, ``{PPTAgent}: Generating and evaluating presentations beyond
  text-to-slides,'' arXiv preprint arXiv:2501.03936, 2025.

\bibitem{xu_recorded_2025}
\BIBentryALTinterwordspacing
T.~Xu, Y.~Liu, Y.~Jin, Y.~Qu, J.~Bai, W.~Zhang, and Y.~Zhou,
  ``\BIBforeignlanguage{en}{From recorded to {AI}-generated instructional
  videos: {A} comparison of learning performance and experience},''
  \emph{\BIBforeignlanguage{en}{Brit J Educational Tech}}, vol.~56, no.~4, pp.
  1463--1487, Jul. 2025. [Online]. Available:
  \url{https://bera-journals.onlinelibrary.wiley.com/doi/10.1111/bjet.13530}
\BIBentrySTDinterwordspacing

\bibitem{netland_comparing_2025}
\BIBentryALTinterwordspacing
T.~Netland, O.~Von~Dzengelevski, K.~Tesch, and D.~Kwasnitschka,
  ``\BIBforeignlanguage{en}{Comparing human-made and {AI}-generated teaching
  videos: {An} experimental study on learning effects},''
  \emph{\BIBforeignlanguage{en}{Computers \& Education}}, vol. 224, p. 105164,
  Jan. 2025. [Online]. Available:
  \url{https://linkinghub.elsevier.com/retrieve/pii/S0360131524001787}
\BIBentrySTDinterwordspacing

\bibitem{pellas_impact_2025}
\BIBentryALTinterwordspacing
N.~Pellas, ``\BIBforeignlanguage{en}{The {Impact} of {AI}-{Generated}
  {Instructional} {Videos} on {Problem}-{Based} {Learning} in {Science}
  {Teacher} {Education}},'' \emph{\BIBforeignlanguage{en}{Education Sciences}},
  vol.~15, no.~1, p. 102, Jan. 2025. [Online]. Available:
  \url{https://www.mdpi.com/2227-7102/15/1/102}
\BIBentrySTDinterwordspacing

\bibitem{huang_evaluating_2025}
\BIBentryALTinterwordspacing
Q.~Huang, C.~Lv, L.~Lu, and S.~Tu, ``\BIBforeignlanguage{en}{Evaluating the
  {Quality} of {AI}-{Generated} {Digital} {Educational} {Resources} for
  {University} {Teaching} and {Learning}},''
  \emph{\BIBforeignlanguage{en}{Systems}}, vol.~13, no.~3, p. 174, Mar. 2025.
  [Online]. Available: \url{https://www.mdpi.com/2079-8954/13/3/174}
\BIBentrySTDinterwordspacing

\bibitem{azzuni_voice_2025}
\BIBentryALTinterwordspacing
H.~Azzuni and A.~E. Saddik, ``\BIBforeignlanguage{en}{Voice {Cloning}:
  {Comprehensive} {Survey}},'' May 2025, arXiv:2505.00579 [cs.SD]. [Online].
  Available: \url{http://arxiv.org/abs/2505.00579}
\BIBentrySTDinterwordspacing

\bibitem{guo_fireredtts_2025}
\BIBentryALTinterwordspacing
H.-H. Guo, Y.~Hu, K.~Liu, F.-Y. Shen, X.~Tang, Y.-C. Wu, F.-L. Xie, K.~Xie, and
  K.-T. Xu, ``\BIBforeignlanguage{en}{{FireRedTTS}: {A} {Foundation}
  {Text}-{To}-{Speech} {Framework} for {Industry}-{Level} {Generative} {Speech}
  {Applications}},'' Apr. 2025, arXiv:2409.03283 [cs.SD]. [Online]. Available:
  \url{http://arxiv.org/abs/2409.03283}
\BIBentrySTDinterwordspacing

\bibitem{liao_fish-speech_2024}
\BIBentryALTinterwordspacing
S.~Liao, Y.~Wang, T.~Li, Y.~Cheng, R.~Zhang, R.~Zhou, and Y.~Xing,
  ``\BIBforeignlanguage{en}{Fish-{Speech}: {Leveraging} {Large} {Language}
  {Models} for {Advanced} {Multilingual} {Text}-to-{Speech} {Synthesis}},''
  Nov. 2024, arXiv:2411.01156 [cs.SD]. [Online]. Available:
  \url{http://arxiv.org/abs/2411.01156}
\BIBentrySTDinterwordspacing

\bibitem{zhang_minimax-speech_2025}
\BIBentryALTinterwordspacing
B.~Zhang, C.~Guo, G.~Yang, H.~Yu, H.~Zhang, H.~Lei, J.~Mai, J.~Yan, K.~Yang,
  M.~Yang, P.~Huang, R.~Jin, S.~Jiang, W.~Cheng, Y.~Li, Y.~Xiao, Y.~Zhou,
  Y.~Zhang, Y.~Lu, and Y.~He, ``\BIBforeignlanguage{en}{{MiniMax}-{Speech}:
  {Intrinsic} {Zero}-{Shot} {Text}-to-{Speech} with a {Learnable} {Speaker}
  {Encoder}},'' May 2025, arXiv:2505.07916 [eess.AS]. [Online]. Available:
  \url{https://arxiv.org/abs/2505.07916}
\BIBentrySTDinterwordspacing

\bibitem{cooke_human_nodate}
\BIBentryALTinterwordspacing
D.~Cooke, A.~Edwards, S.~Barkoff, and K.~Kelly, ``\BIBforeignlanguage{en}{As
  {Good} as a {Coin} {Toss}: {Human} {Detection} of {AI}-{Generated} {Images},
  {Video}, {Audio}, and {Audiovisual} {Stimuli}},''
  \emph{\BIBforeignlanguage{en}{arXiv preprint arXiv:2403.16760}}, 2024.
  [Online]. Available: \url{https://arxiv.org/abs/2403.16760}
\BIBentrySTDinterwordspacing

\bibitem{bulathwela2023scalable}
\BIBentryALTinterwordspacing
S.~Bulathwela, H.~Muse, and E.~Yilmaz, ``Scalable educational question
  generation with pre-trained language models,'' in \emph{Artificial
  Intelligence in Education}.\hskip 1em plus 0.5em minus 0.4em\relax Cham:
  Springer, 2023, pp. 327--339. [Online]. Available:
  \url{https://arxiv.org/abs/2305.07871}
\BIBentrySTDinterwordspacing

\bibitem{ling2024automatic}
\BIBentryALTinterwordspacing
J.~Ling and M.~Afzaal, ``Automatic question-answer pairs generation using
  pre-trained large language models in higher education,'' \emph{Computers and
  Education: Artificial Intelligence}, vol.~6, p. 100252, 2024. [Online].
  Available:
  \url{https://www.sciencedirect.com/science/article/pii/S2666920X24000559}
\BIBentrySTDinterwordspacing

\bibitem{elkins2024bloom}
S.~Elkins, E.~Kochmar, J.~C.~K. Cheung, and I.~Serban, ``How teachers can use
  large language models and {Bloom's} taxonomy to create educational quizzes,''
  in \emph{Proceedings of the AAAI Conference on Artificial Intelligence},
  vol.~38, no.~21, 2024, pp. 23\,084--23\,091.

\bibitem{biancini2025mcq}
\BIBentryALTinterwordspacing
G.~Biancini, A.~Ferrato, and C.~Limongelli, ``Multiple-choice question
  generation using large language models: Methodology and educator insights,''
  in \emph{Adjunct Proceedings of the 32nd ACM Conference on User Modeling,
  Adaptation and Personalization (UMAP Adjunct '24)}.\hskip 1em plus 0.5em
  minus 0.4em\relax Association for Computing Machinery, Jun. 2024, pp.
  584--590. [Online]. Available: \url{https://doi.org/10.1145/3631700.3665233}
\BIBentrySTDinterwordspacing

\bibitem{sefid_slidegen_2021}
\BIBentryALTinterwordspacing
A.~Sefid, P.~Mitra, and L.~Giles, ``\BIBforeignlanguage{en}{{SlideGen}: an
  abstractive section-based slide generator for scholarly documents},'' in
  \emph{\BIBforeignlanguage{en}{Proceedings of the 21st {ACM} {Symposium} on
  {Document} {Engineering}}}.\hskip 1em plus 0.5em minus 0.4em\relax Limerick
  Ireland: ACM, Aug. 2021, pp. 1--4. [Online]. Available:
  \url{https://dl.acm.org/doi/10.1145/3469096.3474939}
\BIBentrySTDinterwordspacing

\bibitem{wang_slide4n_2023}
\BIBentryALTinterwordspacing
F.~Wang, X.~Liu, O.~Liu, A.~Neshati, T.~Ma, M.~Zhu, and J.~Zhao,
  ``\BIBforeignlanguage{en}{{Slide4N}: {Creating} {Presentation} {Slides} from
  {Computational} {Notebooks} with {Human}-{AI} {Collaboration}},'' in
  \emph{\BIBforeignlanguage{en}{Proceedings of the 2023 {CHI} {Conference} on
  {Human} {Factors} in {Computing} {Systems}}}.\hskip 1em plus 0.5em minus
  0.4em\relax Hamburg Germany: ACM, Apr. 2023, pp. 1--18. [Online]. Available:
  \url{https://dl.acm.org/doi/10.1145/3544548.3580753}
\BIBentrySTDinterwordspacing

\bibitem{zeng_slidetailor_nodate}
W.~Zeng, M.~Ouyang, L.~Cui, and H.~T. Ng,
  ``\BIBforeignlanguage{en}{{SlideTailor}: {Personalized} {Presentation}
  {Slide} {Generation} for {Scientific} {Papers}},''
  \emph{\BIBforeignlanguage{en}{arXiv preprint arXiv:2512.20292}}, 2025.

\bibitem{iso_iec_25010_2023}
{International Organization for Standardization and International
  Electrotechnical Commission}, ``{ISO/IEC 25010:2023 --- Systems and Software
  Engineering --- Systems and Software Quality Requirements and Evaluation
  ({SQuaRE}) --- Product Quality Model},''
  \url{https://www.iso.org/standard/78176.html}, Geneva, 2023.

\bibitem{10.1145/3290605.3300233}
\BIBentryALTinterwordspacing
S.~Amershi, D.~Weld, M.~Vorvoreanu, A.~Fourney, B.~Nushi, P.~Collisson, J.~Suh,
  S.~Iqbal, P.~N. Bennett, K.~Inkpen, J.~Teevan, R.~Kikin-Gil, and E.~Horvitz,
  ``Guidelines for human-ai interaction,'' in \emph{Proceedings of the 2019 CHI
  Conference on Human Factors in Computing Systems}, ser. CHI '19.\hskip 1em
  plus 0.5em minus 0.4em\relax New York, NY, USA: Association for Computing
  Machinery, 2019, p. 1–13. [Online]. Available:
  \url{https://doi.org/10.1145/3290605.3300233}
\BIBentrySTDinterwordspacing

\bibitem{ulrich2016cascading}
\BIBentryALTinterwordspacing
M.~Ulrich, ``{Addressing Cascading Failures},'' in \emph{Site Reliability
  Engineering: How Google Runs Production Systems}, B.~Beyer, C.~Jones,
  J.~Petoff, and N.~R. Murphy, Eds.\hskip 1em plus 0.5em minus 0.4em\relax
  Sebastopol, CA, USA: O'Reilly Media, 2016, pp. 259--284. [Online]. Available:
  \url{https://sre.google/sre-book/addressing-cascading-failures/}
\BIBentrySTDinterwordspacing

\bibitem{autio2024nistai6001}
C.~Autio, R.~Schwartz, J.~Dunietz, S.~Jain, M.~Stanley, E.~Tabassi, P.~Hall,
  and K.~Roberts, ``{Artificial Intelligence Risk Management Framework:
  Generative Artificial Intelligence Profile},'' National Institute of
  Standards and Technology, Gaithersburg, MD, USA, {NIST AI} 600-1, Jul. 2024.

\bibitem{chandra2024nistai1004}
B.~Chandra, J.~Dunietz, K.~Roberts, Y.~Lee, P.~Fontana, and G.~Awad,
  ``{Reducing Risks Posed by Synthetic Content: An Overview of Technical
  Approaches to Digital Content Transparency},'' National Institute of
  Standards and Technology, Gaithersburg, MD, USA, {NIST AI} 100-4, 2024.

\bibitem{casanova2022yourtts}
\BIBentryALTinterwordspacing
E.~Casanova, J.~Weber, C.~D. Shulby, A.~Candido~Junior, E.~G{\"o}lge, and M.~A.
  Ponti, ``{YourTTS}: Towards zero-shot multi-speaker {TTS} and zero-shot voice
  conversion for everyone,'' in \emph{Proceedings of the 39th International
  Conference on Machine Learning}, ser. Proceedings of Machine Learning
  Research, vol. 162, 2022, pp. 2709--2720. [Online]. Available:
  \url{https://arxiv.org/abs/2112.02418}
\BIBentrySTDinterwordspacing

\bibitem{mayer2020multimedia}
R.~E. Mayer, \emph{{Multimedia Learning}}, 3rd~ed.\hskip 1em plus 0.5em minus
  0.4em\relax Cambridge, U.K.: Cambridge University Press, 2020.

\bibitem{miao2023unesco}
F.~Miao and W.~Holmes, ``{Guidance for Generative AI in Education and
  Research},'' UNESCO, Paris, France, Tech. Rep., 2023.

\bibitem{pallets_celery_nd}
{Pallets Projects}, ``Background tasks with {Celery},''
  \url{https://flask.palletsprojects.com/en/stable/patterns/celery/}, flask
  Documentation.

\bibitem{deepseek_chat_api_nd}
{DeepSeek}, ``Chat completions {API},''
  \url{https://api-docs.deepseek.com/api/create-chat-completion/}, deepSeek API
  Documentation.

\bibitem{parnas1972decomposing}
D.~L. Parnas, ``On the criteria to be used in decomposing systems into
  modules,'' \emph{Communications of the ACM}, vol.~15, no.~12, pp. 1053--1058,
  1972.

\bibitem{scanny_pptx_slides_nd}
S.~Scanny, ``Working with slides,''
  \url{https://python-pptx.readthedocs.io/en/latest/user/slides.html},
  python-pptx Documentation.

\bibitem{rany2_edge_tts_nd}
{rany2}, ``edge-tts: Use {Microsoft Edge}'s online text-to-speech service from
  {Python},'' \url{https://github.com/rany2/edge-tts}, gitHub repository.

\bibitem{coqui_xtts_nd}
{Coqui AI}, ``{XTTS}: Multilingual text-to-speech and voice cloning,''
  \url{https://docs.coqui.ai/en/latest/models/xtts.html}, coqui TTS
  Documentation.

\bibitem{microsoft_async_reply_nd}
{Microsoft}, ``Asynchronous request-reply pattern,''
  \url{https://learn.microsoft.com/en-us/azure/architecture/patterns/asynchronous-request-reply},
  azure Architecture Center.

\bibitem{microsoft_background_jobs_nd}
------, ``Best practices for background jobs,''
  \url{https://learn.microsoft.com/en-us/azure/architecture/best-practices/background-jobs},
  azure Architecture Center.

\bibitem{artifex_pymupdf_extraction_nd}
{Artifex Software}, ``Appendix 1: Details on text extraction,''
  \url{https://pymupdf.readthedocs.io/en/latest/app1.html}, pyMuPDF
  Documentation.

\bibitem{bray2017json}
T.~Bray, ``The {JavaScript} {Object} {Notation} ({JSON}) data interchange
  format,'' Internet Engineering Task Force, {RFC} 8259, 2017.

\bibitem{hu2022planet}
Z.~Hu, H.~P. Chan, J.~Liu, X.~Xiao, H.~Wu, and L.~Huang, ``{PLANET}: Dynamic
  content planning in autoregressive transformers for long-form text
  generation,'' in \emph{Proceedings of the 60th Annual Meeting of the
  Association for Computational Linguistics (Volume 1: Long Papers)}.\hskip 1em
  plus 0.5em minus 0.4em\relax Dublin, Ireland: Association for Computational
  Linguistics, 2022, pp. 2288--2305.

\bibitem{ju2025mooncast}
Z.~Ju, D.~Yang, K.~Shen, Y.~Leng, Z.~Wang, S.~Liu, X.~Zhou, T.~Qin, X.~Li,
  J.~Yu, and X.~Tan, ``{MoonCast}: High-quality zero-shot podcast generation,''
  in \emph{Advances in Neural Information Processing Systems}, vol.~38, 2025.

\bibitem{deepseek_api_upgrade_2024}
{DeepSeek}, ``{DeepSeek} {API} upgrade: Now supporting chat prefix completion,
  {FIM}, function calling and {JSON} output,''
  \url{https://www.deepseek.com/en/news/api-upgrade/}, Jul. 2024, published
  July 25, 2024.

\bibitem{pptxgenjs_nd}
{PptxGenJS Contributors}, ``{PptxGenJS}: Build {PowerPoint} presentations with
  {JavaScript},'' \url{https://github.com/gitbrent/PptxGenJS}, gitHub
  repository.

\bibitem{mayer2021multimediaprinciple}
R.~E. Mayer, ``The multimedia principle,'' in \emph{The Cambridge Handbook of
  Multimedia Learning}, R.~E. Mayer and L.~Fiorella, Eds.\hskip 1em plus 0.5em
  minus 0.4em\relax Cambridge, U.K.: Cambridge University Press, 2021.

\bibitem{artifex_pymupdf_basics_nd}
{Artifex Software}, ``The basics,''
  \url{https://pymupdf.readthedocs.io/en/latest/the-basics.html}, pyMuPDF
  Documentation.

\bibitem{scanny_pptx_text_nd}
S.~Scanny, ``Working with text,''
  \url{https://python-pptx.readthedocs.io/en/stable/user/text.html},
  python-pptx Documentation.

\bibitem{liu2024lostinthemiddle}
N.~F. Liu, K.~Lin, J.~Hewitt, A.~Paranjape, M.~Bevilacqua, F.~Petroni, and
  P.~Liang, ``Lost in the middle: How language models use long contexts,''
  \emph{Transactions of the Association for Computational Linguistics},
  vol.~12, pp. 157--173, 2024.

\bibitem{zhang2020pegasus}
\BIBentryALTinterwordspacing
J.~Zhang, Y.~Zhao, M.~Saleh, and P.~Liu, ``{PEGASUS}: Pre-training with
  extracted gap-sentences for abstractive summarization,'' in \emph{Proceedings
  of the 37th International Conference on Machine Learning}, ser. Proceedings
  of Machine Learning Research, vol. 119, 2020, pp. 11\,328--11\,339. [Online].
  Available: \url{https://proceedings.mlr.press/v119/zhang20ae.html}
\BIBentrySTDinterwordspacing

\bibitem{deepseek_json_output_nd}
{DeepSeek}, ``{JSON} output,''
  \url{https://api-docs.deepseek.com/guides/json_mode/}, deepSeek API
  Documentation.

\bibitem{ffmpeg_filters_nd}
{FFmpeg Developers}, ``{FFmpeg} filters documentation,''
  \url{https://ffmpeg.org/ffmpeg-filters.html}.

\bibitem{moviepy_compositing_nd}
{MoviePy Contributors}, ``Compositing multiple clips,''
  \url{https://zulko.github.io/moviepy/user_guide/compositing.html}, moviePy
  Documentation.

\bibitem{reportlab_pdfgen_nd}
{ReportLab Software}, ``Graphics and text with pdfgen,''
  \url{https://docs.reportlab.com/reportlab/userguide/ch2_graphics/}, reportLab
  Documentation.

\bibitem{pallets_proxyfix_nd}
{Pallets Projects}, ``Tell {Werkzeug} it is behind a proxy,''
  \url{https://werkzeug.palletsprojects.com/en/stable/deployment/proxy_fix/},
  werkzeug Documentation.

\bibitem{python_threading_nd}
{Python Software Foundation}, ``threading --- thread-based parallelism,''
  \url{https://docs.python.org/3/library/threading.html}, python Documentation.

\bibitem{tesseract_manual_nd}
{Tesseract OCR Developers}, ``Tesseract user manual,''
  \url{https://tesseract-ocr.github.io/tessdoc/}, tesseract OCR Documentation.

\bibitem{ffmpeg_docs_nd}
{FFmpeg Developers}, ``{FFmpeg} documentation,''
  \url{https://ffmpeg.org/ffmpeg.html}.

\bibitem{betker2023betterCaptions}
J.~Betker, G.~Goh, L.~Jing, and T.~Brooks, ``Improving image generation with
  better captions,'' \url{https://cdn.openai.com/papers/dall-e-3.pdf}, 2023,
  technical report.

\bibitem{ffmpeg_loudnorm_nd}
{FFmpeg Developers}, ``{FFmpeg} filters documentation: loudnorm,''
  \url{https://ffmpeg.org/ffmpeg-filters.html#loudnorm}.

\bibitem{pillow_imagedraw_nd}
{Pillow Contributors}, ``{ImageDraw} module,''
  \url{https://pillow.readthedocs.io/en/stable/reference/ImageDraw.html},
  pillow Documentation.

\bibitem{polat2023instructors}
H.~Polat, ``Instructors' presence in instructional videos: A systematic
  review,'' \emph{Education and Information Technologies}, vol.~28, pp.
  8537--8569, 2023.

\bibitem{belval_pdf2image_nd}
E.~Belval, ``Overview,''
  \url{https://pdf2image.readthedocs.io/en/latest/overview.html}, pdf2image
  Documentation.

\bibitem{poppler_pdftoppm_nd}
{Poppler Developers}, ``pdftoppm --- {PDF} to image converter,''
  \url{https://poppler.freedesktop.org/}, poppler Utilities Documentation.

\bibitem{ffmpeg_concat_nd}
{FFmpeg Developers}, ``{FFmpeg} formats documentation: Concat,''
  \url{https://ffmpeg.org/ffmpeg-formats.html#concat}.

\bibitem{roediger2006test}
H.~L. Roediger, III and J.~D. Karpicke, ``Test-enhanced learning: Taking memory
  tests improves long-term retention,'' \emph{Psychological Science}, vol.~17,
  no.~3, pp. 249--255, 2006.

\bibitem{dunlosky2013improving}
J.~Dunlosky, K.~A. Rawson, E.~J. Marsh, M.~J. Nathan, and D.~T. Willingham,
  ``Improving students' learning with effective learning techniques: Promising
  directions from cognitive and educational psychology,'' \emph{Psychological
  Science in the Public Interest}, vol.~14, no.~1, pp. 4--58, 2013.

\bibitem{lewis2020retrieval}
P.~Lewis, E.~Perez, A.~Piktus, F.~Petroni, V.~Karpukhin, N.~Goyal,
  H.~K{\"u}ttler, M.~Lewis, W.-t. Yih, T.~Rockt{\"a}schel \emph{et~al.},
  ``{Retrieval-Augmented Generation for Knowledge-intensive NLP tasks},''
  \emph{Advances in neural information processing systems}, vol.~33, pp.
  9459--9474, 2020.

\bibitem{owasp_xss_nd}
{OWASP Foundation}, ``Cross site scripting prevention cheat sheet,''
  \url{https://cheatsheetseries.owasp.org/cheatsheets/Cross_Site_Scripting_Prevention_Cheat_Sheet.html},
  oWASP Cheat Sheet Series.

\bibitem{python_docx_nd}
{python-docx Contributors}, ``python-docx documentation,''
  \url{https://python-docx.readthedocs.io/en/latest/}.

\bibitem{zhang2021ernievilg}
H.~Zhang, W.~Yin, Y.~Fang, L.~Li, B.~Duan, Z.~Wu, Y.~Sun, H.~Tian, H.~Wu, and
  H.~Wang, ``{ERNIE-ViLG}: Unified generative pre-training for bidirectional
  vision-language generation,'' arXiv preprint arXiv:2112.15283, 2021.

\bibitem{fielding2022http}
R.~T. Fielding, M.~Nottingham, and J.~Reschke, ``{HTTP} semantics,'' Internet
  Engineering Task Force, {RFC} 9110, 2022.

\bibitem{owasp_file_upload_nd}
{OWASP Foundation}, ``File upload cheat sheet,''
  \url{https://cheatsheetseries.owasp.org/cheatsheets/File_Upload_Cheat_Sheet.html},
  oWASP Cheat Sheet Series.

\bibitem{beautifulai_smart_slides_nd}
{Beautiful.ai}, ``Smart slides,'' \url{https://www.beautiful.ai/smart-slides}.

\bibitem{gamma_import_nd}
{Gamma}, ``How can {I} import slides or content into {Gamma}?''
  \url{https://help.gamma.app/en/articles/11047840-how-can-i-import-slides-or-content-into-gamma},
  gamma Help Center.

\bibitem{presentationsai_slide_creator_nd}
{Presentations.AI}, ``{AI} slide creator,''
  \url{https://www.presentations.ai/ai-slide-creator}.

\bibitem{canva_magic_design_nd}
{Canva}, ``Magic design: Free online {AI} design tool,''
  \url{https://www.canva.com/magic-design/}.

\bibitem{moonshot2026kimislides}
{Moonshot AI}, ``Kimi slides user guide,''
  \url{https://www.kimi.ai/academy/slides-intro}, Sep. 2026, updated September
  18, 2026.

\bibitem{google2025notebooklm}
{Google}, ``6 ways to use {NotebookLM} to master any subject,''
  \url{https://blog.google/innovation-and-ai/models-and-research/google-labs/notebooklm-student-features/},
  Sep. 2025, google Blog, September 8, 2025.

\bibitem{kitchenham2024smallsample}
B.~Kitchenham and L.~Madeyski, ``Recommendations for analysing and
  meta-analysing small sample size software engineering experiments,''
  \emph{Empirical Software Engineering}, vol.~29, no.~6, p. 137, 2024.

\bibitem{runeson2009guidelines}
P.~Runeson and M.~H{\"o}st, ``Guidelines for conducting and reporting case
  study research in software engineering,'' \emph{Empirical Software
  Engineering}, vol.~14, pp. 131--164, 2009.

\bibitem{wohlin2012experimentation}
C.~Wohlin, P.~Runeson, M.~H{\"o}st, M.~C. Ohlsson, B.~Regnell, and
  A.~Wessl{\'e}n, \emph{Experimentation in Software Engineering}.\hskip 1em
  plus 0.5em minus 0.4em\relax Berlin, Germany: Springer, 2012.

\bibitem{stevens1946scales}
S.~S. Stevens, ``On the theory of scales of measurement,'' \emph{Science}, vol.
  103, no. 2684, pp. 677--680, 1946.

\bibitem{jain1991art}
R.~Jain, \emph{The Art of Computer Systems Performance Analysis: Techniques for
  Experimental Design, Measurement, Simulation, and Modeling}.\hskip 1em plus
  0.5em minus 0.4em\relax New York, NY, USA: John Wiley \& Sons, 1991.

\bibitem{georges2007statistically}
A.~Georges, D.~Buytaert, and L.~Eeckhout, ``Statistically rigorous {Java}
  performance evaluation,'' in \emph{Proceedings of the 22nd Annual ACM SIGPLAN
  Conference on Object-Oriented Programming Systems and Applications}.\hskip
  1em plus 0.5em minus 0.4em\relax New York, NY, USA: Association for Computing
  Machinery, 2007, pp. 57--76.

\bibitem{nielsen1994ten}
J.~Nielsen, ``10 usability heuristics for user interface design,'' Nielsen
  Norman Group, 1994, last reviewed Jan. 30, 2024. [Online]. Available:
  \url{https://www.nngroup.com/articles/ten-usability-heuristics/}.

\bibitem{nielsen2006progressive}
------, ``Progressive disclosure,'' Nielsen Norman Group, 2006, [Online].
  Available: \url{https://www.nngroup.com/articles/progressive-disclosure/}.

\bibitem{mittal2025pitchaiassistedtaggingdeepfake}
\BIBentryALTinterwordspacing
G.~Mittal, A.~Jakobsson, K.~O. Marshall, C.~Hegde, and N.~Memon, ``Pitch:
  Ai-assisted tagging of deepfake audio calls using challenge-response,'' 2025.
  [Online]. Available: \url{https://arxiv.org/abs/2402.18085}
\BIBentrySTDinterwordspacing

\bibitem{davis1989perceived}
F.~D. Davis, ``Perceived usefulness, perceived ease of use, and user acceptance
  of information technology,'' \emph{MIS Quarterly}, vol.~13, no.~3, pp.
  319--340, 1989.

\bibitem{brooke1996sus}
J.~Brooke, ``{SUS}: A ``quick and dirty'' usability scale,'' in \emph{Usability
  Evaluation in Industry}, P.~W. Jordan, B.~Thomas, B.~A. Weerdmeester, and
  I.~L. McClelland, Eds.\hskip 1em plus 0.5em minus 0.4em\relax London, U.K.:
  Taylor \& Francis, 1996, pp. 189--194.

\end{thebibliography}

\EOD

\end{document}